\documentclass[sigconf, nonacm]{acmart}

\usepackage{pvldb}
\AtBeginDocument{%
  }

\setcopyright{acmlicensed}
\copyrightyear{2027}
\acmYear{2027}
\acmDOI{XXXXXXX.XXXXXXX}

\acmConference[SIGMOD '27]{Proceedings of the 2027 ACM SIGMOD International
  Conference on Management of Data}{June 2027}{Location TBD}
\acmISBN{978-1-4503-XXXX-X/2027/06}

\usepackage{tabularx}

\usepackage{enumitem}
\setlist{leftmargin=*}

\usepackage[normalem]{ulem}

\usepackage{subcaption}

\usepackage{balance}

\usepackage{longtable}
\usepackage{xltabular}
\usepackage{booktabs}
\usepackage{multirow}

\usepackage{pifont}
\newcommand{\cmark}{\textcolor{green!60!black}{\ding{51}}}
\newcommand{\xmark}{\textcolor{red!80!black}{\ding{55}}}
\newcommand{\rxmark}{\textcolor{red!80!black}{\ding{55}}$^{\ddagger}$}

\usepackage{listings}
\lstdefinestyle{sqlcode}{%
  basicstyle=\ttfamily\footnotesize,
  backgroundcolor=\color{black!4},
  frame=single,
  rulecolor=\color{black!30},
  framesep=5pt,
  xleftmargin=6pt, xrightmargin=6pt,
  columns=fullflexible, keepspaces=true, showstringspaces=false,
  comment=[l]{--},
  commentstyle=\color{black!70},
  morekeywords={SELECT,FROM,WHERE,GROUP,BY,JOIN,ON,COUNT,AS,AI\_FILTER,PROMPT,Scan,Project,Filter,HashAggregate},
  keywordstyle=\bfseries,
}

\usepackage{xspace}
\newcommand{\sysname}{GSQ\xspace}

\begin{document}

\title{Extending GPU Databases with Semantic Queries\\ over Multimodal~Data}

\author{Rathijit Sen}
\affiliation{%
  \institution{Gray Systems Lab, Microsoft}
  \country{}
}
\email{rathijit.sen@microsoft.com}

\author{Matteo Interlandi}
\affiliation{%
  \institution{Gray Systems Lab, Microsoft}
  \country{}
}
\email{matteo.interlandi@microsoft.com}

\begin{abstract}
  Data analysts increasingly want to run SQL over unstructured, multimodal data (text,
  images, audio) with AI operators that filter, classify, extract, score, and join rows
  using large language models. 
  GPU databases accelerate relational queries by running scans, joins, and aggregations on the GPU.  
Although there is a natural synergy between the two, surprisingly, these capabilities remain separate: semantic query engines run the relational layer on CPUs, while GPU databases lack first-class support for semantic operators.
  
  We present \sysname, the first engine
  to address this gap. \sysname runs the relational operators of a semantic query on the
  GPU together with its AI operators in-process on the same GPU with cheaper,
  task-specialized, non-generative proxy models wherever possible. Across text, image, and audio workloads,
  \sysname runs semantic queries up to two orders of magnitude faster than served multimodal LLMs (MLLMs). 
  \sysname broadens the applicability of GPU databases to
  GPU-native execution of semantic queries.
  \looseness=-1
\end{abstract}

\maketitle

\pagestyle{plain}

\section{Introduction}
Relational databases were designed for structured data, but a large volume of
enterprise data is unstructured, e.g., documents, product images, scanned invoices,
and call recordings~\cite{murthy2012mdm, muscolino2023untapped}. Large language models (LLMs), and multimodal LLMs in particular,
make it possible to query this data declaratively: ``keep the reviews that sound
frustrated'', ``classify each invoice by vendor'', ``join products to listings
that describe the same item''. \emph{Semantic operators}~\cite{patel2025semantic} add such operations
to the relational model. Many systems now expose them as built-in SQL functions for sentiment analysis,
classification, extraction, semantic filtering, and generation, including production data platforms such as
Snowflake Cortex AISQL~\cite{snowflakeAISQL, liskowski2026cortex}, Google BigQuery~\cite{bigqueryAIFunctions},
Databricks~\cite{databricks2023aifunctions, databricksAIFunctions, lewallen2024aifunctions}, Microsoft
Fabric~\cite{fabricAIFunctions, tsqlAIFunctions}, Salesforce Data
360~\cite{salesforceAIFunctions}, Trino~\cite{trinoAIFunctions}, and Apache
Doris~\cite{dorisLLMFunctions}.
These systems share a common structural choice: the relational engine runs on the CPU,
and the GPU (if present) only serves the model.
To reduce inference costs, several systems
replace the autoregressive LLM with non-generative, single-pass models~\cite{thalamusdb2024,
caesura2024, eleet2024, jevdb2026, chung2026proxy, palimpzestcode, docetlcode} or plan inference
around a dedicated engine~\cite{quail2026}, but they too keep the relational layer
conventional and on the CPU, with most supporting one or two modalities (Table~\ref{tab:modality}).

A separate large body of
work runs relational analytics on the GPU: from early query
coprocessing~\cite{he2009coprocessing} to modern operator libraries such as
Crystal~\cite{shanbhag2020crystal} and cuDF/RAPIDS~\cite{rapids}, tensor-based frameworks such as
TQP~\cite{he2022tqp}, and production engines like HeavyDB~\cite{heavydb} and CoddSpeed~\cite{interlandi2026coddspeed}.
However, these target relational queries, not semantic queries. TDP~\cite{gandhi2023tdp} supports semantic processing only through
a UDF-based programming model, using differentiable operators to create trainable queries. No system, to our
knowledge, runs semantic queries with a GPU relational engine providing first-class support for semantic
operators.\looseness=-1

We present \sysname, a semantic SQL engine that addresses this gap. \sysname parses
SQL, lowers it to a plan of GPU relational operators, and evaluates semantic operators with task-specialized proxy models
that run in-process on the same GPU as the relational engine. A proxy is a non-generative model (e.g., a
classifier, embedding model, or cross-encoder) or rule that answers in a single pass, without
decoding. It is not a smaller LLM. An operator that no proxy
covers goes to a served model, such as a multimodal LLM, and any operator can be sent to a
served model instead of its proxy.\looseness=-1

Running semantic operators within a GPU relational engine unlocks several benefits.
For instance, \sysname can run full queries end-to-end on the GPU in most cases, including input preparation such as text tokenization,
image decoding, and extraction of audio features.
\sysname evaluates each distinct input once to avoid repeated inference.
To maintain high throughput, it keeps many requests in flight to served models, and it can size proxy batches to a memory budget that leaves GPU memory for relational execution.
Finally, \sysname provides a modality-aware blocking-plus-rerank~\cite{papadakis2020blocking}
operator on the GPU. The operator selects each row's most similar candidates using
embeddings and evaluates the predicate only on those candidates, making semantic
joins over large tables tractable.

\sysname is the first GPU database engine to jointly accelerate relational and semantic operators. While traditional semantic queries are overwhelmingly dominated by LLM inference, GPU-accelerated proxy models fundamentally change this balance, making relational processing a major bottleneck. For example, in one of our workloads, relational operators account for just 0.14\% of execution time with a served LLM, but 52\% with GPU proxies (Section~\ref{sec:substrate}). This shift makes end-to-end acceleration of both relational and semantic operators essential.
In summary, we make the following contributions.
\begin{itemize}
  \item \textbf{Semantic queries in a GPU database.} \sysname runs the full pipeline of
    a semantic query on the GPU, relational operators, input preparation, and
    inference, and sends operators that no proxy covers to served models. Relational
    operators keep exact SQL semantics. Coverage spans text, image, and audio operators,
    including semantic joins, which \sysname makes tractable with modality-aware
    blocking and reranking (Section~\ref{sec:overview}).
  \item \textbf{A serving-throughput roofline for semantic operators.} We adapt the roofline
    model to LLM serving, with prefill and decode roofs measured on the served models, and show
    that even short-answer semantic operators are capped by the prefill roof, which non-generative
    proxies exceed (Section~\ref{sec:roofline}).
  \item \textbf{In-process GPU proxies.} \sysname runs per-operator proxy models in the database
    process on the same GPU, for 80 of 85 workloads, resulting in a $49\times$ median speedup
    (up to $496\times$) over the faster of two served multimodal LLMs (MLLMs)
    (Section~\ref{sec:results}).
  \item \textbf{GPU input preparation.} \sysname tokenizes text, decodes images, and
    extracts audio features on the GPU, which no existing semantic-query system does.
    Where it applies, it makes queries up to $4.5\times$ faster than the same
    in-process proxy fed by CPU input preparation
    (Sections~\ref{sec:gputok},~\ref{sec:substrate}).
  \item \textbf{Co-location with the relational engine.} Running the proxy inside the
    database process rather than as a separate GPU service makes image and audio queries
    $1.04$--$1.8\times$ faster (Section~\ref{sec:substrate}).
  \item \textbf{Memory-bounded co-location.} The co-located proxy stays within a fixed
    GPU memory budget regardless of input size, so the relational engine's headroom is
    guaranteed (Section~\ref{sec:memory}).
\end{itemize}
\begin{table}[t]
  \centering
  \small
  \setlength{\tabcolsep}{3.3pt}
  \renewcommand{\arraystretch}{1.1}
  \caption{Semantic-operator modality support, SQL execution on the GPU, and proxy models and their
    execution on the GPU.
    \cmark: reported in its paper.
    \cmark$^{\dagger}$: supported in its current code~\cite{lotuscode2025, palimpzestcode, docetlcode, flockmtlcode, quailcode, jevdbcode} but not in its paper/blog post.
    \rxmark: supported in its paper~\cite{thalamusdb2024}, but not in its current code.\vspace{-3pt}}
  \label{tab:modality}
  \renewcommand{\rxmark}{\textcolor{red!80!black}{\ding{55}}\rlap{\textsuperscript{\small$\ddagger$}}}
  \newcommand{\cmarkd}{\cmark\rlap{\textsuperscript{\small$\dagger$}}}
  \resizebox{\columnwidth}{!}{%
  \begin{tabular}{@{}cl@{\hspace{2pt}}|@{\hspace{2pt}}*{14}{c}@{}}
    \toprule
    & & \rotatebox{90}{\textbf{\sysname}\,}
    & \rotatebox{90}{\shortstack[l]{Thalamus-\\DB~\cite{thalamusdbcode}\,}}
    & \rotatebox{90}{Cortex~\cite{liskowski2026cortex}\,}
    & \rotatebox{90}{LOTUS~\cite{patel2025semantic}\,}
    & \rotatebox{90}{\shortstack[l]{Palimp-\\zest~\cite{palimpzest2024}\,}}
    & \rotatebox{90}{\shortstack[l]{CAE-\\SURA~\cite{caesura2024}\,}}
    & \rotatebox{90}{DocETL~\cite{docetl2024}\,}
    & \rotatebox{90}{\shortstack[l]{Flock-\\MTL~\cite{flockmtl2025}\,}}
    & \rotatebox{90}{FFX~\cite{ffx2026}\,}
    & \rotatebox{90}{JEVDB~\cite{jevdb2026}\,}
    & \rotatebox{90}{Quail~\cite{quail2026}\,}
    & \rotatebox{90}{\shortstack[l]{Chung\\et al.~\cite{chung2026proxy}\,}}
    & \rotatebox{90}{ELEET~\cite{eleet2024}\,}
    & \rotatebox{90}{TDP~\cite{gandhi2023tdp}\,} \\
    \midrule
    \multicolumn{2}{@{}l@{\hspace{2pt}}|@{\hspace{2pt}}}{Text}  & \cmark & \cmark & \cmark & \cmark & \cmark & \cmark & \cmark & \cmark & \cmark & \cmark & \cmark & \cmark & \cmark & \xmark \\
    \multicolumn{2}{@{}l@{\hspace{2pt}}|@{\hspace{2pt}}}{Image} & \cmark & \cmark & \cmark & \cmark & \cmark & \cmark & \xmark & \cmarkd & \xmark & \cmarkd & \cmarkd & \xmark & \xmark & \cmark \\
    \multicolumn{2}{@{}l@{\hspace{2pt}}|@{\hspace{2pt}}}{Audio} & \cmark & \cmark & \cmark & \xmark & \cmarkd & \xmark & \xmark & \xmark & \xmark & \xmark & \xmark & \xmark & \xmark & \xmark \\
    \midrule
    \multicolumn{2}{@{}l@{\hspace{2pt}}|@{\hspace{2pt}}}{SQL-GPU} & \cmark & \xmark & \xmark & \xmark & \xmark & \xmark & \xmark & \xmark & \xmark & \xmark & \xmark & \xmark & \xmark & \cmark \\
    \midrule
    \multirow{4}{*}{\rotatebox[origin=c]{90}{PROXY}} & Text & \cmark & \rxmark & \xmark & \cmark & \cmarkd & \cmark & \cmarkd & \xmark & \xmark & \cmark & \cmarkd & \cmark & \cmark & \xmark \\
    & Image & \cmark & \rxmark & \xmark & \cmarkd & \cmarkd & \cmark & \xmark & \xmark & \xmark & \cmarkd & \xmark & \xmark & \xmark & \cmark \\
    & Audio & \cmark & \rxmark & \xmark & \xmark & \xmark & \xmark & \xmark & \xmark & \xmark & \xmark & \xmark & \xmark & \xmark & \xmark \\
    & GPU & \cmark & \rxmark & \xmark & \cmark & \cmarkd & \xmark & \xmark & \xmark & \xmark & \xmark & \cmarkd & \xmark & \cmark & \cmark \\
    \bottomrule
  \end{tabular}\vspace{-5pt}%
  }
\end{table}

\section{System Overview}
\label{sec:overview}
A semantic operator applies a natural-language predicate or transformation to each
row using a model. \sysname exposes operators including \texttt{AI\_FILTER} (row-level
predicate), \texttt{AI\_CLASSIFY} (multi-way labeling), \texttt{AI\_EXTRACT}
(field extraction), \texttt{AI\_SCORE} and \texttt{AI\_ANALYZE\_SENTIMENT}
(numeric/graded judgments), \texttt{AI\_COMPLETE} (free-form
generation), and semantic
joins. These compose with ordinary relational operators (selections,
projections, group-by aggregation, and equi-joins), so a single query can filter
rows semantically, extract a field, and aggregate the result.\looseness=-1

We measure throughput in semantic operations per second (semantic ops/s), the rate at
which a plan applies its semantic operators. One semantic operation is one application of a
semantic operator, to a single input for a unary operator and to a candidate pair for a binary
operator. This is a logical count, independent of how a model implements the semantic operation.
The model work is counted in model inferences per second
(inferences/s), one inference per distinct input the model is sent. The two relate as
\begin{equation}
  \text{semantic ops/s} = \text{inferences/s} \times \text{semantic ops/inference}.
\end{equation}
Result caching reuses inference answers for duplicates, making semantic ops/inference $>1$. Running one inference per column of a multi-column media predicate lowers
it. We count operations in the executed plan, so blocked joins (Section~\ref{sec:join}) are
counted over their evaluated candidate pairs instead of over the full cross product.

Unlike classical database queries, where relational operators account for much of
the execution time, semantic queries can be dominated by model inference. Each
semantic operator may invoke a multi-billion-parameter model once per row.
When a plan calls a served model for every row, the model becomes the
bottleneck. This motivates \sysname's design to reduce inference cost through
proxy substitution with an optimized in-process proxy execution pipeline
(Section~\ref{sec:proxy}), semantic result caching (Section~\ref{sec:exec}), and GPU-native
blocking for semantic joins (Section~\ref{sec:join}), along with harnessing the
performance potential of GPU databases. For the remaining inferences on served models,
\sysname reduces inference cost through concurrent dispatch and
output limits (Section~\ref{sec:query}).

\subsection{\sysname Architecture}
\label{sec:arch}
\sysname has four components as listed below. The SQL frontend runs on a CPU, and the other three
execute both the query's relational and semantic parts on one GPU, reaching an external model
server only for operators that require it.
\begin{itemize}
  \item A \textbf{SQL frontend} that parses T-SQL (\texttt{sqlglot}~\cite{sqlglot}) into a logical
    plan and lowers it into physical operators, tagging each semantic operator with
    its cap on generated tokens (Section~\ref{sec:query}) and a blocking step for semantic joins (Section~\ref{sec:join}).
  \item A \textbf{GPU relational engine}, built on cuDF~\cite{rapids}, that runs scans, projections, scalar
    filters, equi-joins, and group-by/aggregation on device-resident columns,
    keeping intermediate state in GPU memory except in a few cases, such as small inputs.
  \item An \textbf{in-process proxy runtime} that evaluates a semantic operator with
    a small task model on the same GPU, fed from cuDF columns (via DLPack~\cite{dlpack} for GPU-tokenized text).
    Its GPU-native media frontends prepare raw media in place, using the GPU's hardware JPEG decoder
    through nvImageCodec~\cite{nvimagecodec} (or nvJPEG~\cite{nvjpeg} for images it rejects) for images,
    and CUDA STFT/mel for audio. They fall back to the host in a few cases, such as faster host
    processing (Wav2CLIP's audio), non-JPEG images, and images that the GPU decoders reject or lack
    memory for. Media columns hold encoded files (e.g., JPEG or WAV),
    which semantic-query systems such as LOTUS~\cite{lotuscode2025},
    Palimpzest~\cite{palimpzestcode}, and ThalamusDB~\cite{thalamusdbcode} decode on the CPU or
    in the model server.
  \item A \textbf{GPU blocking operator} for semantic joins (an embedder, a
    similarity matmul, and top-$k$ selection) that shrinks a cross product to a
    candidate set before any predicate is scored.
\end{itemize}
A separate \textbf{model-serving tier} serves the models that \sysname does not run
in-process, for the inferences that require them. \sysname expects only an OpenAI-compatible HTTP endpoint and makes no assumption
about where the model runs, e.g., on other GPUs of the same machine, on another host, or at
a cloud provider. The only
data crossing the process boundary are the operands of each request and the model's
answers.

\subsection{Query Execution Pipeline}
\label{sec:exec}
\sysname parses, plans, lowers, and executes each query. Its AI functions mirror the
semantic operators of other engines (BigQuery's \texttt{AI.*}, Cortex AISQL's
\texttt{AI\_FILTER}/\texttt{AI\_CLASSIFY}, ThalamusDB's \texttt{NLfilter}, and FlockMTL's
\texttt{llm\_filter} and \texttt{llm\_complete}), so a semantic query written for those
systems maps onto the same \sysname operator surface.
Lowering turns the relational parts of the plan into cuDF operators and each AI function
into a semantic operator, which is dispatched to one backend at plan
time. A static router (Section~\ref{sec:selection}) selects a proxy
(Section~\ref{sec:proxy}) from the operator, its argument modality, and the predicate
intent, with no rows read. An operator class with no proxy (e.g., document OCR) is dispatched
to a served model instead (Section~\ref{sec:query}). A semantic predicate such as
\texttt{AI\_FILTER} produces a boolean column that is then combined with ordinary
predicates using the same GPU boolean algebra.

\sysname implements semantic result caching.
When a semantic operator's inputs repeat, as in a low-cardinality column of categories, repeated
text, or one image referenced by many rows, a naive scan would re-send
identical inputs. \sysname evaluates each distinct value once and reuses the answer for its
duplicates. It finds the distinct values on the GPU when the operator runs on an in-process
proxy, and on the host when it sends requests to a served model.

\subsection{Served-Model Inferences}
\label{sec:query}
\sysname runs the inferences no proxy serves on a served model, one request each, keeping
many in flight (Section~\ref{sec:setup}) so that the server can merge them into GPU batches.
In each request, text
operands fill the prompt and media operands are sent as separate attachments.\looseness=-1

To protect against a served model generating rambling output and wasting decode time,
\sysname caps each request's output. For an operator with a closed answer set, such as
\texttt{AI\_FILTER}, \texttt{AI\_CLASSIFY}, \texttt{AI\_SCORE}, or \texttt{AI\_ANALYZE\_SENTIMENT},
the cap is the longest admissible answer's length in characters plus two. A token spans at
least one character, so this bounds the answer's tokens and is computed at parse time
without a tokenizer. \texttt{AI\_CHOOSE} is capped per row, by its candidate count.
Open-ended operators (\texttt{AI\_EXTRACT}, \texttt{AI\_COMPLETE}) carry a fixed $1024$-token
cap, which bounds a generation that does not stop at its end-of-sequence token.

The input side is bounded too. Images sent to a served model are rendered at a
fixed 150\,DPI, trading resolution the operators do not need for smaller prompts.
The server caps the number of image and audio attachments per prompt, so a single
call cannot exhaust multimodal memory.

\subsection{Semantic Joins}
\label{sec:join}
A semantic join matches rows of $L$ and $R$ by a natural-language predicate rather
than an equality key (e.g. ``the product and the listing describe the same
item''). Figure~\ref{fig:joinquery} shows a concrete example: the join condition
is an \texttt{AI\_FILTER} over a prompt that interpolates one column from each
side, so a pair $(l,r)$ is kept when the model judges the predicate true.
Evaluated naively, this is a cross product with $|L|\times|R|$ model calls,
which is intractable for non-trivial tables. \sysname instead uses a
\emph{blocking-plus-rerank} operator. Note that blocking here is the candidate-pruning step of
entity resolution~\cite{papadakis2020blocking}, not a pipeline-blocking operator that must
consume its entire input before producing output, such as a sort or a hash-join build.

\begin{figure}[t]
  \captionsetup{belowskip=-8pt}
  \centering
\begin{lstlisting}[style=sqlcode]
-- abtbuy entity-matching semantic join
SELECT l.id, r.id
FROM Abt AS l JOIN Buy AS r 
ON AI_FILTER(PROMPT('These two product listings refer to 
   the same product. Abt: {0} | Buy: {1}', l.name, r.name));
\end{lstlisting}
  \caption{A semantic join. The \texttt{ON} clause is an \texttt{AI\_FILTER} over
    a prompt that interpolates a column from each side.}
  \label{fig:joinquery}
\end{figure}

A modality-aware embedder generates
candidates: text-to-text joins embed both sides with MiniLM~\cite{reimers2019sbert, wang2020minilm, ckptminilm}, and text-to-image joins embed both sides into CLIP's shared space~\cite{radford2021clip, ckptclip}. The same operator thus serves both same-modality and
cross-modality joins by swapping only the embedder. For each left row we take its top-$k$
right rows by cosine similarity, reducing the candidate set from $|L|\times|R|$ to
$|L|\times k$. The surviving candidate pairs are then reranked by the join
predicate using the same \texttt{AI\_FILTER} machinery (a served model or a proxy).

We generate candidates on the GPU. The embeddings are L2-normalized, one matmul
computes their similarity matrix, and top-$k$ selection keeps the surviving pairs.
Their indices go via DLPack to cuDF, which gathers the pairs before the
predicate rerank. The reduction factor is $|R|/k$, which is decisive at scale. The
\texttt{cortex/abtbuy} entity-matching join of Abt and Buy listings on product names
($|L|{=}1081$ Abt products, $|R|{=}1092$ Buy listings) has a full cross product of $1.18$M
pairs. Blocking with $k{=}10$ leaves about $11$k candidate pairs. The \texttt{mmqa/q7}
text-to-image join of a $925$-row text table with the $923$-image table has
$925\times923 = 853{,}775$ pairs, blocked to $9{,}250$ candidates, roughly a
$92\times$ reduction in model calls. Cortex's \texttt{ag\_news} join, of $7.6$K news
articles to their $4$ categories, is small enough that all $30.4$K pairs are scored.
Blocking turns the large joins from
infeasible (hundreds of thousands to millions of served-model calls) into ones bounded by
the reduced rerank cost.

\section{Proxy Models}
\label{sec:proxy}

\subsection{Why a proxy: a serving throughput roofline}
\label{sec:roofline}
\begin{figure}[t]
  \captionsetup{belowskip=-6pt}
  \centering
  \includegraphics[width=\columnwidth]{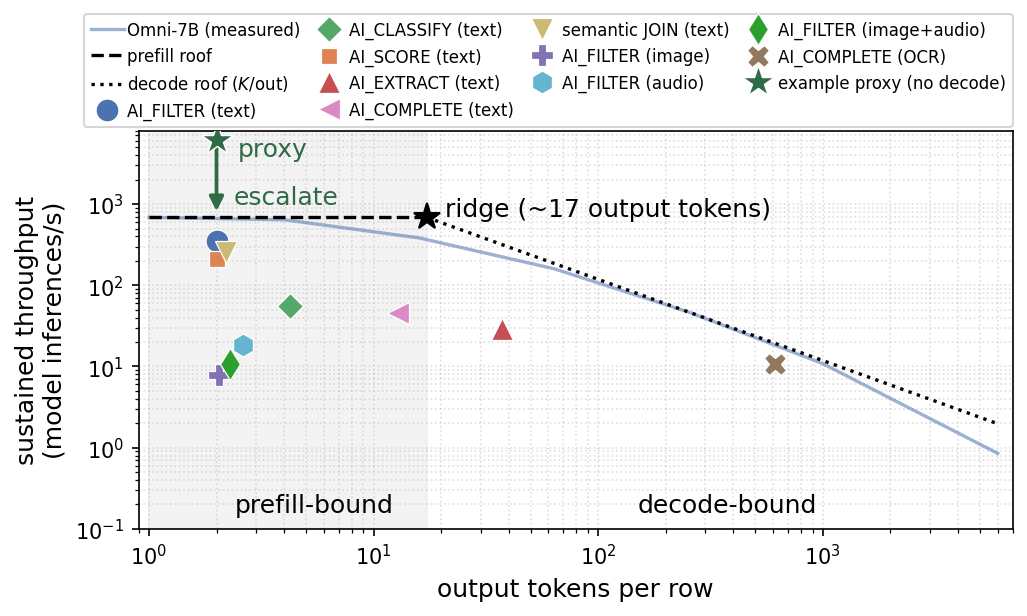}
  \caption{Serving-throughput roofline on one GPU, for omni, example operators, and a proxy, on log--log axes.}
  \label{fig:roofline}
\end{figure}

A serving-throughput roofline bounds what any served MLLM can achieve. 
We borrow the roofline idea from computer architecture~\cite{williams2009roofline}.
There, as a function of operational intensity, a kernel's attainable FLOP/s is capped by two roofs:
a flat roof set by peak compute and a sloped roof set by memory bandwidth.
We rebuild an analogous model for LLM serving.
An MLLM computes an answer in two phases. \emph{Prefill} processes the whole input in one pass
and produces the first output token. \emph{Decode} then produces each further output token with
one more pass.
We plot the model inferences per second a semantic operator receives against its
\emph{output length} (output tokens per row). 
The served model, GPU, and serving stack set the heights of
the roofs, and output length decides which roof bounds the operator.
 Under these axes each served model has two ceilings. Figure~\ref{fig:roofline} shows them for
one model, omni on an A100 (Section~\ref{sec:setup}), as an example.
The flat \emph{prefill roof} ($\sim\!686$~inferences/s) is the rate for a tiny fixed prompt and
a one-token output, which needs only the prefill of a minimal input. A real input adds prefill
work, so no request on the same served model, GPU, and serving stack can exceed this rate.
The sloped \emph{decode roof} falls as $1/\text{output}$ because the server can produce only up to a
maximum number of output tokens per second, shared by the requests in flight. 
The two meet at a
\emph{ridge} (near $17$ output tokens for this setup). 
Rows with shorter outputs are prefill-bound, and rows with
longer outputs are decode-bound. The ridge is thus the longest output at which the roofline still allows a served MLLM its peak
rate, whereas the textbook ridge is the minimum operational intensity required to reach
peak FLOP/s.\looseness=-1

Our new roofline model differs from the classical one in two ways. First, its roofs are
measured end-to-end serving rates, not hardware peaks. A sweep sends one served instance the tiny fixed prompt
with the output forced to lengths from $1$ to $6{,}000$ tokens and measures the inferences/s at
each length (the measured curve in Figure~\ref{fig:roofline}). The sweep keeps up to
$256$ requests in flight on one GPU, matching vLLM's~\cite{kwon2023vllm} default batch limit on an A100. The
decode roof is $K/\text{output}$, with $K$ the highest output-token rate (output length
$\times$ inferences/s) measured in the sweep (${\sim}12$K \mbox{tokens/s} for omni and ${\sim}11$K for phi4). Both MLLMs trace
similar curves. Second, an
operator cannot climb toward the ceiling by ``raising intensity'' the way a kernel
can. Its output length is set by its task, so only a different served model, GPU, or
serving stack can raise its ceiling.

The markers in Figure~\ref{fig:roofline} are example operators from our workloads, spanning
every modality, measured on omni. Each is plotted at the mean output length
the server reports. The text operators left of the ridge sit below the
prefill roof, at $352$~inferences/s for \texttt{AI\_FILTER}, $212$ for \texttt{AI\_SCORE}, $260$
for the semantic join, $55$ for \texttt{AI\_CLASSIFY} at ${\sim}4$ tokens and $45$ for a short
\texttt{AI\_COMPLETE} at ${\sim}13$ tokens. \texttt{AI\_EXTRACT} emits ${\sim}37$ tokens and sits
just past the ridge at $29$, while document OCR (\texttt{AI\_COMPLETE}) emits ${\sim}610$ tokens
per row and falls to $10.7$ far down the decode slope. The cost of processing the input sets how far below the roof
an operator sits. The image filter, with ${\sim}1.2$K input tokens per request, runs at
$7.9$~inferences/s, and the audio filter, with ${\sim}120$, at $18$. A filter over both an image
and an audio clip runs at $11$. No operator crosses either roof.

A non-generative proxy is not a point under
the roofline at all. It does not run on the served MLLM, and it emits a label or embedding with no autoregressive
decode, so it is bound by neither roof and lands well above the
ceiling (an example DistilBERT~\cite{sanh2019distilbert, ckptsst2} execution from our workloads reaches ${\sim}6$K~inferences/s,
the proxy point in Figure~\ref{fig:roofline}). The vertical arrow in Figure~\ref{fig:roofline}
illustrates escalation. In a cascade, uncertain rows would also incur the served
MLLM's cost, causing throughput to drop from the proxy's rate. The proxy returns the same kind of answer as the
short-answer operator it replaces, so it is plotted at that operator's output length (about two tokens), making the arrow vertical and
isolating the throughput drop. Such cascades are an established
technique~\cite{jevdb2026,patel2025semantic} that \sysname could adopt, though
the current pipeline runs the proxy alone.\looseness=-1

\subsection{The proxy set and routing}
\label{sec:selection}
For each semantic operator class, except free-form reading (OCR), \sysname provides a small, task-specialized,
non-generative proxy, not a smaller LLM, that runs in-process on the relational GPU and approximates the served MLLM at a
fraction of the cost. The set has 13 models and one rule. For images it has
CLIP~\cite{radford2021clip, ckptclip} and BiomedCLIP~\cite{zhang2023biomedclip, ckptbiomedclip}, and for
audio CLAP~\cite{wu2023clap, ckptclap} and Wav2CLIP~\cite{wu2022wav2clip, ckptwav2clip, ckptclip}. For text
it has MiniLM~\cite{reimers2019sbert, wang2020minilm, ckptminilm} (embeddings), a
cross-encoder~\cite{wang2020minilm, ckptmsmarco} (ranking), DistilBERT~\cite{sanh2019distilbert, ckptsst2}
(sentiment), RoBERTa~\cite{liu2019roberta, ckptgoemotions} (emotion), SST-5~\cite{devlin2019bert, ckptstar}
(scores), QA~\cite{he2023debertav3, ckptqa} (extraction), ELECTRA~\cite{clark2020electra, ckptmrpc}
(paraphrase), and the entailment models NLI~\cite{he2023debertav3, ckptnli} and
MNLI~\cite{sanh2019distilbert, ckptmnli}. Substring, a literal match, is the rule. \sysname currently trains no proxy, but uses off-the-shelf
public model checkpoints (Appendix~\ref{sec:proxyckpt} lists them). This avoids training
costs, but a proxy helps only if a public model covers the predicate's concept, e.g., the emotion
filter applies a GoEmotions~\cite{demszky2020goemotions} classifier unchanged to another emotion
benchmark.\looseness=-1

Figure~\ref{fig:selrules} lists the selection rules in the order \sysname applies them.
QA is extractive, and NLI is a cross-encoder whose premise and hypothesis columns are bound as described
below. MiniLM's one-vs-rest rule uses the list of categories given for the
filtered column. BiomedCLIP's antonyms come from WordNet~\cite{miller1995wordnet}. Membership of a
country or continent needs geography knowledge and goes to the served MLLM. The zero-shot proxies (CLIP, BiomedCLIP, CLAP, Wav2CLIP, MNLI and NLI)
read the prompt's predicate, without its sentences about provenance, usage or answer format. A
routing proxy sends each column to the proxy matching its modality, operator and workload domain
(medical).\looseness=-1

Proxy accuracy depends on how an operator's instruction becomes the model's input and how the
model's output becomes an answer. The class texts a zero-shot proxy compares an image or audio clip
with, the hypothesis an entailment model receives, and the rule that turns its label scores into
TRUE or FALSE can each change an operator's accuracy. \sysname derives an initial mapping from the
query and the schema. User guidance on these choices may further improve accuracy.

\sysname picks each operator's proxy from the operator, taken from the query's syntax tree,
its operands' modalities, taken from the catalog's multimodal column types, and any supplied
category list, but not using data values. \sysname uses best fit, which routes each operator to the proxy matching its concept
(Figure~\ref{fig:selrules}). Other policies prioritizing cost savings could be adopted.\looseness=-1

\begin{figure}[t]
  \captionsetup{belowskip=-8pt}
  \centering
  \footnotesize
  \setlength{\tabcolsep}{2pt}\renewcommand{\arraystretch}{1.1}
  \begin{tabular}{|m{3.9cm}|m{3.287cm}|c|}
  \hline
  \textbf{Operator, condition} & \textbf{Proxy} & \textbf{Ckpt.}\\
  \hline
  \multicolumn{3}{|l|}{\textbf{Any operator}}\\
  \hline
  written content (OCR) over an image & no proxy (served MLLM) & \\
  \hline
  \multicolumn{3}{|l|}{\textbf{Operators other than \texttt{AI\_FILTER}}}\\
  \hline
  \texttt{AI\_CLASSIFY}, text & MiniLM~\cite{reimers2019sbert, wang2020minilm} (nearest label) & \cite{ckptminilm}\\
  \hline
  \texttt{AI\_CLASSIFY}, image & CLIP~\cite{radford2021clip} & \cite{ckptclip}\\
  \hline
  \texttt{AI\_CLASSIFY}, audio & CLAP~\cite{wu2023clap} & \cite{ckptclap}\\
  \hline
  \texttt{AI\_SCORE} & SST-5~\cite{devlin2019bert} & \cite{ckptstar}\\
  \hline
  \texttt{AI\_ANALYZE\_SENTIMENT} & DistilBERT~\cite{sanh2019distilbert} & \cite{ckptsst2}\\
  \hline
  \texttt{AI\_EXTRACT}, text & QA~\cite{he2023debertav3} & \cite{ckptqa}\\
  \hline
  \texttt{AI\_EXTRACT}, image, a colour or a label named in the prompt & CLIP~\cite{radford2021clip} & \cite{ckptclip}\\
  \hline
  \texttt{AI\_EXTRACT}, image, other & no proxy (served MLLM) & \\
  \hline
  \texttt{AI\_RANK}, \texttt{AI\_CHOOSE} & cross-encoder~\cite{wang2020minilm} (ranking) & \cite{ckptmsmarco}\\
  \hline
  \texttt{AI\_COMPLETE}, answer TRUE or FALSE & as \texttt{AI\_FILTER} & \\
  \hline
  \texttt{AI\_COMPLETE}, choose a listed label & as \texttt{AI\_CLASSIFY} & \\
  \hline
  \texttt{AI\_COMPLETE}, other & as \texttt{AI\_EXTRACT} & \\
  \hline
  \multicolumn{3}{|l|}{\textbf{Text \texttt{AI\_FILTER}, by the predicate}}\\
  \hline
  names an emotion & RoBERTa~\cite{liu2019roberta} & \cite{ckptgoemotions}\\
  \hline
  names a category of the list given for its column & MiniLM~\cite{reimers2019sbert, wang2020minilm} (one-vs-rest) & \cite{ckptminilm}\\
  \hline
  sentiment & DistilBERT~\cite{sanh2019distilbert} & \cite{ckptsst2}\\
  \hline
  membership of a country or continent & no proxy (served MLLM) & \\
  \hline
  membership of a named value & Substring (literal match) & \\
  \hline
  two columns asserted equivalent & ELECTRA~\cite{clark2020electra} (paraphrase) & \cite{ckptmrpc}\\
  \hline
  two columns as premise and hypothesis & NLI~\cite{he2023debertav3} (premise, hypothesis) & \cite{ckptnli}\\
  \hline
  other, medical subject & MNLI~\cite{sanh2019distilbert} (value as premise, hypotheses from the prompt) & \cite{ckptmnli}\\
  \hline
  other, one column & NLI~\cite{he2023debertav3} (value as premise, hypothesis from the prompt) & \cite{ckptnli}\\
  \hline
  other & MNLI~\cite{sanh2019distilbert} (entailment) & \cite{ckptmnli}\\
  \hline
  \multicolumn{3}{|l|}{\textbf{Image \texttt{AI\_FILTER}}}\\
  \hline
  medical subject, two classes (named, or one and its WordNet antonym) & BiomedCLIP~\cite{zhang2023biomedclip} & \cite{ckptbiomedclip}\\
  \hline
  other & CLIP~\cite{radford2021clip} & \cite{ckptclip}\\
  \hline
  \multicolumn{3}{|l|}{\textbf{Audio \texttt{AI\_FILTER}}}\\
  \hline
  animal sound & Wav2CLIP~\cite{wu2022wav2clip} & \cite{ckptwav2clip, ckptclip}\\
  \hline
  other & CLAP~\cite{wu2023clap} & \cite{ckptclap}\\
  \hline
\end{tabular}

  \caption{Proxy selection rules (best fit). Within a group, the first matching row applies. Ckpt.: model checkpoint.}
  \label{fig:selrules}
\end{figure}

A semantic operator can reference several columns. After selecting the proxy (Figure~\ref{fig:selrules}), \sysname binds
the operator's columns to the proxy's inputs by one of the following rules.
\begin{itemize}
  \item \textbf{By modality.} In an \texttt{AI\_FILTER} over several image or audio columns, each
    column is judged by the proxy for its modality. If the prompt gives each modality its own clause
    (e.g., a torn car in the image and a bad ignition in the audio), each column is judged on its
    clause and the decisions are joined by the prompt's \emph{and}, \emph{or} or \emph{nor}. Otherwise
    the row passes if every column does. A two-label \texttt{AI\_COMPLETE} with a finding label
    (e.g., SICK vs.\ HEALTHY) gives the finding if any column shows it.
  \item \textbf{By image prompt.} With one text and one image column, the image goes to the image
    input of CLIP or BiomedCLIP, and the prompt filled with the row's text goes to its text input.
  \item \textbf{By position or type.} \texttt{AI\_RANK} takes (query, document) in argument order.
    \texttt{AI\_CHOOSE} takes the context columns, and the list column as the candidates.
  \item \textbf{By symmetry.} ELECTRA takes the two columns asserted equivalent as one sentence pair,
    in either order.
  \item \textbf{By role.} NLI is direction-sensitive. A premise entailing a hypothesis does not
    imply the converse, so swapping the columns inverts the predicate. \sysname assigns the roles
    in three tiers, tried in order. Tier 1 (cues) matches each column's name and the word that
    introduces it in the prompt against premise cues (e.g., premise, evidence, passage)
    and hypothesis cues (e.g., hypothesis, claim, question), and assigns the roles if the two
    columns differ. Tier 2 (embedding) otherwise embeds these words with MiniLM and takes as
    premise the column whose embedding is nearer that of the premise cues, by a margin of at
    least $0.05$. Tier 3 (template) takes the column the prompt presents as
    reference text as the premise. If no tier decides, the by-template rule applies.
  \item \textbf{By label.} DistilBERT labels each of two columns' values on its own, and a predicate
    asking for the same or opposite sentiment compares the two labels (\texttt{movie/Q5}--\texttt{Q7}).
  \item \textbf{By template.} Any other proxy given several columns classifies the prompt filled with
    those columns' values in the row as one string, except that RoBERTa, DistilBERT and MiniLM's category
    classifier read only those values, joined, and take from the prompt only the label to look for.
    Substring tests those joined values.
\end{itemize}

\subsection{GPU-Native Tokenization}
\label{sec:gputok}
Text proxies conventionally tokenize on the CPU~\cite{wu2016wordpiece, sennrich2016bpe, kudo2018sentencepiece}
and copy the token ids to the GPU. In contrast, \sysname tokenizes on the GPU where possible. It builds cuDF's \texttt{nvtext} WordPiece
tokenizer from each proxy's own vocabulary, normalizes and tokenizes on-device, and
a vectorized kernel windows or truncates each row as the model expects, writing
\texttt{input\_ids}, the attention mask, and (for pair operators)
\texttt{token\_type\_ids} straight into device tensors through DLPack. The
two-segment proxies (MNLI, ELECTRA and cross-encoder) assemble \texttt{[CLS]}~$A$~\texttt{[SEP]}~$B$~\texttt{[SEP]} on the GPU, so the host
tokenizer and the token host-to-device copy leave the critical path. cuDF's
batched WordPiece kernel disagrees with the reference tokenizer on a small fraction
of rows ($0.01$--$0.35\%$, depending on the proxy).
\sysname re-tokenizes the rows on which cuDF emits an \texttt{[UNK]} with the
reference tokenizer, which keeps token IDs identical to the CPU path without eroding
the gain, except for words longer than $100$ characters. The reference tokenizer maps such a
word to \texttt{[UNK]}, while cuDF splits it into pieces ($3$ of $1.97$M rows in our runs).

Apart from matching token IDs, we check that decisions match. We run
\texttt{movie/Q7} ($16{,}256$ distinct prompts, DistilBERT in fp16) through both paths with the same batch
limit (Section~\ref{sec:pipeline}), and the two paths make the same decision on every
prompt. fp16 results can depend on how rows are grouped into batches, though, and a decision near the
decision boundary can still flip.
GPU tokenization speeds up sentiment filtering of movie reviews (\texttt{imdb}) by $1.04\times$
and query--document ranking (\texttt{trec-covid}) by $1.59\times$ (Figure~\ref{fig:pipeline}).
GPU-native
tokenization covers every WordPiece text proxy (DistilBERT, MiniLM, MNLI, ELECTRA, SST-5
and cross-encoder). Three proxies, RoBERTa, NLI and QA, tokenize on the CPU, because cuDF has no complete GPU
tokenizer for them. RoBERTa uses byte-level BPE~\cite{liu2019roberta}, and NLI and QA use
SentencePiece~\cite{kudo2018sentencepiece}.\looseness=-1

\subsection{Proxy Execution Pipeline}
\label{sec:pipeline}
\begin{figure}[t]
  \captionsetup{belowskip=-8pt}
  \centering
  \includegraphics[width=\columnwidth]{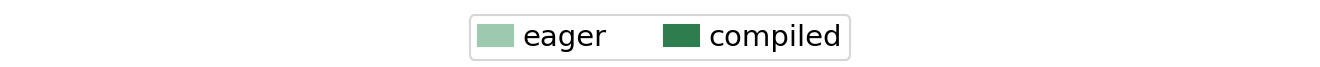}\\
  \begin{subfigure}{0.5\columnwidth}
    \centering
    \includegraphics[width=\linewidth]{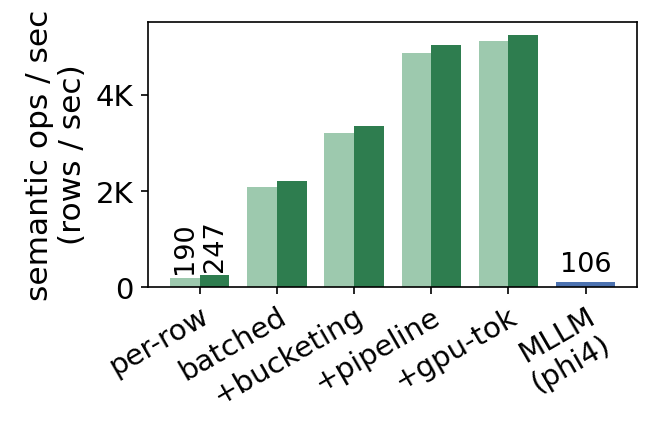}\vspace{-5pt}
    \caption{\texttt{imdb}}
    \label{fig:pipeline_imdb}
  \end{subfigure}\hfill
  \begin{subfigure}{0.5\columnwidth}
    \centering
    \includegraphics[width=\linewidth]{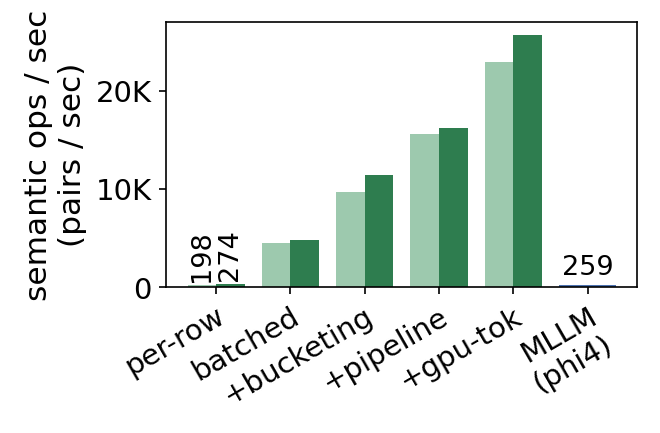}\vspace{-5pt}
    \caption{\texttt{trec-covid}}
    \label{fig:pipeline_trec_covid}
  \end{subfigure}
  \caption{Proxy throughput across pipeline optimizations, compared with the faster MLLM (phi4) for these queries.}
  \label{fig:pipeline}
\end{figure}

A proxy is only useful if its in-process execution is substantially faster than
the MLLM it replaces. A proxy evaluates an operator over its distinct input values in three steps. It
prepares the inputs for the model (tokenizing text, decoding and resizing images, or resampling audio),
groups them into batches (each the inputs of one forward pass), and runs the model on each batch, turning
its outputs into the operator's results. Text tokenized on the GPU is tokenized as a whole, and only then
are its rows sorted by length and cut into batches, so tokenization does not overlap with inference. Text
tokenized on the CPU is tokenized in a separate process one span at a time, a span being a run of
consecutive rows (e.g., $2^{16}$ characters at first for a GPU proxy, doubling up to $2^{24}$), and each
span's rows are sorted and cut into batches on their own. While inference runs on one span's batches, the
process tokenizes the next span, so inference waits only for the first span, and an input smaller than the
first span does not overlap at all. CPU worker threads read images from disk, and the images are decoded
and resized on the GPU up to two batches ahead of inference. The same worker threads read audio clips from
disk, and the clips are resampled (for CLAP, also converted to spectrograms) up to two batches ahead of
inference. Image and audio preparation thus overlaps with inference. This pipeline includes several
optimizations that unlock the proxy's speedup potential. We show their cumulative impact
below using two example workloads.
\begin{enumerate}
  \item \textbf{per-row}: tokenize and forward one row at a time. Dominated by
    Python and kernel-launch overhead.
  \item \textbf{batched}: pad rows into fixed batches of 512 rows and run one
    forward per batch, amortizing launch overhead.
  \item \textbf{+ bucketing}: sort rows by length and batch length-similar rows
    together, so padding no longer stretches every row to the batch maximum.\looseness=-1
  \item \textbf{+ pipeline}: replace the wrapped tokenizer with the raw one
    (\texttt{encode\_batch}), overlap host-side tokenization with GPU forward
    passes to reduce GPU idle time, and cap each batch at $2^{17}$ tokens per forward pass,
    counting padding (the limit for both proxies, selected from offline
    profiling runs).
  \item \textbf{+ gpu-tok}: tokenize on the GPU too, taking the host tokenizer
    and the token host-to-device copy off the critical path for all but the few rows the GPU
    tokenizer cannot match (Section~\ref{sec:gputok}).
\end{enumerate}
The cumulative effect moves proxy throughput up by more than an order of magnitude relative to
the per-row baseline. Figure~\ref{fig:pipeline} shows the progression on two queries, the
\texttt{imdb} filter's 25K movie reviews (DistilBERT) and the \texttt{trec-covid} ranking's 25K
query--document pairs (cross-encoder). On \texttt{imdb}, throughput rises from $247$ semantic ops/s
per-row to ${\sim}5.0$K with the overlapped pipeline (a $20\times$ improvement), and GPU tokenization
raises it to ${\sim}5.3$K. On \texttt{trec-covid}, it rises from $274$ to ${\sim}16.2$K ($59\times$), and
GPU tokenization raises it to ${\sim}25.7$K. The stages gain differently on the two queries.
Bucketing gains $1.5\times$ on \texttt{imdb} and $2.4\times$ on \texttt{trec-covid}, and GPU tokenization
$1.04\times$ and $1.59\times$. Absolute rates depend on the input, e.g., longer text costs more per row, roughly in proportion to its
tokens~\cite{kaplan2020scaling}. This advantage carries
through to the full query. On \texttt{imdb}, \sysname reaches ${\sim}5.3$K semantic
ops/s versus $57$ and $106$ for the two served MLLMs (Figure~\ref{fig:perfscore}).
\sysname compiles each proxy with \texttt{torch.compile}~\cite{ansel2024pytorch2} by default, and the numbers above are
compiled. Compared with eager execution, compilation raises the optimized pipeline throughput by
$1.03\times$ on \texttt{imdb} (from ${\sim}5.1$K semantic ops/s) and $1.12\times$ on \texttt{trec-covid} (from
${\sim}22.9$K). Compiling and loading a proxy, though, incurs a higher one-time cost, e.g., $26$~s
(DistilBERT), $43$~s (cross-encoder), $64$~s (CLIP), $316$~s (Wav2CLIP), compared to a load time of
$0.6$--$3.5$~s for these models in eager mode.\looseness=-1

\section{Experimental Setup}
\label{sec:setup}
We run \sysname on a single NVIDIA A100 GPU (80\,GiB), one of eight GPUs on an Azure
\texttt{Standard\_ND96ams\_A100\_v4} VM, which hosts the entire engine including the proxies.
In all experiments, including the CPU configurations of Section~\ref{sec:substrate}, the
process that executes the query is pinned to the $24$ cores of its GPU's NUMA node, the same
GPU and core counts as a single-A100 Azure VM (\texttt{Standard\_NC24ads\_A100\_v4}). Each
served model and the out-of-process proxy service run on their own GPU and NUMA node.
Separate studies measure proxy accuracy and retrieval-ranking quality.\looseness=-1

\begin{table*}[ht]
  \centering
  \footnotesize
  \caption{The 85-workload suite by group, spanning the text (T), image (I), and audio (A)
    modalities plus cross-modal queries, seven semantic-operator classes,
    and a range of relational complexity.}
  \label{tab:workloads}
  \newcommand{\sop}[1]{\textcolor{blue!70!black}{#1}}
  \setlength{\tabcolsep}{2pt}\setlength{\aboverulesep}{0pt}\setlength{\belowrulesep}{0pt}\renewcommand{\arraystretch}{1.1}
  \begin{subtable}[t]{0.605\textwidth}
  \begin{tabularx}{\linewidth}[t]{|>{\raggedright\arraybackslash}p{1.35cm}|>{\raggedright\arraybackslash}p{1.8cm}|>{\raggedright\arraybackslash}p{0.62cm}|r|>{\raggedright\arraybackslash}p{1.05cm}|>{\raggedright\arraybackslash}X|}
    \toprule
    \textbf{Group} & \textbf{Domain} & \textbf{Mod.} & \textbf{\#Q} &
      \textbf{Semantic} & \textbf{Relational}\\
    \midrule
    \texttt{movie}        & film reviews        & T & 10 & \sop{S1, S2} & R1, R2, R4, R8, R14--R17, R20, R21, R23\\
    \texttt{cortex}       & NLP benchmarks      & T & 5  & \sop{S1, S7}     & R1, R2\\
    \texttt{mmqa}         & multimodal QA       & T, I & 15 & \sop{S1, S5, S7} & R1--R4, R7, R9, R14, R19, R22\\
    \texttt{medical}      & patient diagnosis   & T, I, A & 12 & \sop{S1, S5}     & R1, R2, R4--R8, R10, R13--R15, R17, R18, R20, R23\\
    \texttt{cars}         & vehicle faults      & T, I, A & 10 & \sop{S1, S3}     & R1, R2, R4, R6--R8, R10, R13--R15, R17, R20, R23\\
    \texttt{animals}      & animal detection    & I, A & 9  & \sop{S1}         & R1, R2, R8, R10--R15, R22, R23\\
    \texttt{clinical}     & clinical notes      & T & 1  & \sop{S4}         & R1\\
    \texttt{invoice\_ocr} & invoice OCR         & T, I & 3  & \sop{S1, S5}     & R1, R2\\
    \texttt{amazon}, \texttt{imdb} & product and film review sentiment & T & 2  & \sop{S1}         & R1, R2\\
    \texttt{bbc news}     & news topics         & T & 5  & \sop{S1}         & R1, R2\\
    \texttt{emotion}      & tweet emotions      & T & 6  & \sop{S1}         & R1, R2\\
    \texttt{toxic}, \texttt{fever} & toxicity, fact checking & T & 2  & \sop{S1}         & R1, R2\\
    BEIR subset, \texttt{hellaswag} & retrieval, commonsense & T & 5 & \sop{S6} & R1, R2, R4, R8, R24\\
    \bottomrule
  \end{tabularx}
  \end{subtable}\hfill
  \begin{subtable}[t]{0.385\textwidth}
  \begin{tabularx}{\linewidth}[t]{|l|>{\raggedright\arraybackslash}X|l|>{\raggedright\arraybackslash}X|}
    \toprule
    \textbf{Code} & \textbf{Operator} & \textbf{Code} & \textbf{Operator}\\
    \midrule
    \sop{S1} & \sop{\texttt{AI\_FILTER}}   & R9  & \texttt{CROSS APPLY} (\texttt{OPENJSON})\\
    \sop{S2} & \sop{\texttt{AI\_SCORE}}    & R10 & \texttt{UNION}\\
    \sop{S3} & \sop{\texttt{AI\_CLASSIFY}} & R11 & \texttt{INTERSECT}\\
    \sop{S4} & \sop{\texttt{AI\_EXTRACT}}  & R12 & \texttt{NOT EXISTS}\\
    \sop{S5} & \sop{\texttt{AI\_COMPLETE}} & R13 & \texttt{DISTINCT}\\
    \sop{S6} & \sop{\texttt{AI\_RANK}}     & R14 & \texttt{GROUP BY}\\
    \sop{S7} & \sop{semantic join}         & R15 & \texttt{COUNT}\\
    R1  & \texttt{SELECT}\,\ldots\,\texttt{FROM}     & R16 & \texttt{SUM}\\
    R2  & \texttt{WHERE}                   & R17 & \texttt{AVG}\\
    R3  & \texttt{IN} (list)               & R18 & \texttt{MAX}\\
    R4  & \texttt{JOIN} (equi)             & R19 & \texttt{STRING\_AGG}\\
    R5  & \texttt{JOIN} (disjunctive) & R20 & \texttt{CASE} / \texttt{IIF}\\
    R6  & \texttt{LEFT JOIN}               & R21 & \texttt{CAST}\\
    R7  & \texttt{WITH} (CTE)              & R22 & \texttt{ORDER BY}\\
    R8  & \texttt{FROM (SELECT)}           & R23 & \texttt{TOP}\\
    R24 & \multicolumn{3}{l|}{\texttt{ROW\_NUMBER OVER (PARTITION BY, ORDER BY)}}\\
    \bottomrule
  \end{tabularx}
  \end{subtable}
\end{table*}

\textbf{Workloads.} We use 85 semantic-SQL
workloads from multiple sources, varying along four axes as we show in Table~\ref{tab:workloads}:
(i) the \emph{domain}, (ii) the \emph{modality} of the semantic
input (text, image, audio, and cross-modal combinations), (iii) the \emph{semantic
operator} class exercised, and (iv) the surrounding \emph{relational} complexity.

Our workloads originate from four sources, and we run T-SQL versions of their queries. The \texttt{movie},
\texttt{mmqa}, \texttt{medical}, \texttt{cars}, and \texttt{animals} groups come
from SemBench~\cite{sembenchcode}. The \texttt{cortex} queries are based on Cortex
AISQL~\cite{liskowski2026cortex}, and \texttt{clinical} and \texttt{invoice\_ocr} are our
queries over two public datasets~\cite{hfclinicalnotes, hfinvoices}. The
\texttt{amazon}, \texttt{imdb}, \texttt{bbc news}, \texttt{emotion}, \texttt{toxic}, \texttt{fever}, BEIR~\cite{thakur2021beir} subset, and
\texttt{hellaswag} workloads follow
Chung et al.~\cite{chung2026proxy}, with the same datasets on their validation split for
\texttt{hellaswag} and test split for others. We run every workload on its full input tables, except \texttt{invoice\_ocr} and \texttt{hellaswag} (200 rows each). Appendix~\ref{sec:appendix-workloads} gives each workload's input sizes and semantic-operation counts.\looseness=-1

Our workloads are diverse and complex. First,
the suite covers all four modality regimes, and \texttt{cars} and \texttt{medical} are
multimodal: a single query filters a text, an image, and an audio column at
once, which the proxy path handles by conjunctive per-column modality routing
(Section~\ref{sec:proxy}). Second, relational complexity ranges well beyond a filtered
scan: \texttt{movie} pairs reviews by matching or opposing sentiment in self-joins and
aggregates over a semantic predicate; \texttt{cars} and \texttt{medical} aggregate over
equi-joins with semantic filters, with \texttt{medical} lowering a
multi-branch \texttt{OR} of semantic predicates to a disjunctive semi-join
(Section~\ref{sec:join}); \texttt{cortex} has two semantic joins, \texttt{abtbuy} (matching Abt
and Buy listings on product names) and \texttt{ag\_news} (mapping news articles to categories);
and \texttt{abtbuy} and \texttt{mmqa/q7} reach hundreds of thousands to millions
of candidate pairs before blocking (Section~\ref{sec:join}).%
\looseness=-1

\textbf{Served-model baselines.}
We compare \sysname's proxies with two served multimodal LLMs (MLLMs). These are
\emph{omni} (\texttt{Qwen/\allowbreak Qwen2.5-Omni-7B}~\cite{qwen25omni, ckptqwenomni}) and \emph{phi4}
(\texttt{microsoft/\allowbreak Phi-4-multimodal-instruct}~\cite{phi4multimodal, ckptphi4mm}), both accepting
text, images, and audio. Each runs at its maximum supported context length ($2^{15}$ tokens for
omni, $2^{17}$ for phi4).
We run each MLLM in vLLM~\cite{kwon2023vllm} as a separate server process behind an
OpenAI-compatible API, similar to how related systems invoke
LLMs~\cite{patel2025semantic, palimpzest2024, docetl2024, thalamusdbcode, flockmtl2025, ffx2026, caesura2024, jevdb2026, liskowski2026cortex}.
The eight-GPU machine is a convenience, not a requirement. The two MLLMs run on separate GPUs
and NUMA nodes of the VM, different from \sysname's, but could equally be hosted on another
system. Our measurements therefore undercount the network transfer a remote endpoint would add.
The client keeps up to $256$ requests in flight, the default limit of vLLM's continuous
batching~\cite{yu2022orca} on an A100. Prefix
caching~\cite{zheng2024sglang} is enabled, so an operator's requests reuse the computation of
their common prompt prefix. We run vLLM with its default for HTTP server mode on an A100, at most
$2^{11}$ tokens per scheduling step. With $2^{13}$ tokens per step, vLLM's default for offline
batch mode on the same GPU, the proxies are a median of $47.4\times$ (up to $522.4\times$) faster than
the faster MLLM across the 80 workloads a proxy can serve, compared with $48.9\times$ (up to
$495.6\times$) with the default (Section~\ref{sec:results}).
Larger served models would be slower, since published throughput per GPU falls from $26$K
output \mbox{tokens/s} for an 8B model to ${\sim}3$K for a 70B model, both in FP8 on an
H100~\cite{trtllmPerfOverview}.

\textbf{Metrics.}
We report throughput in semantic ops/s (Section~\ref{sec:overview}) and speedup as query time with an MLLM over that with the proxy. Semantic ops/inference is
${\geq}\,1$ for MLLMs, since one inference answers a whole operation and its duplicates, but can be
${<}\,1$ for proxies, since a multi-column media predicate needs one inference per column.
We report accuracy against gold labels, nDCG@10 for the ordering a ranking operator
produces, and Spearman's $\rho$ and Kendall's $\tau$ for the scores of \texttt{movie/Q9} and
\texttt{Q10}, which are SemBench's metrics for them~\cite{lao2026sembench}. For semantic joins, we evaluate the served MLLMs over the same
blocked candidate set the proxy uses, since the full cross product is intractable.
The true MLLM-only baseline is the full cross product ($1.18$M pairs for
\texttt{abtbuy}), which we do not run. The throughput and accuracy comparisons for
semantic joins are thus proxy-vs-MLLM on the blocked candidates.%
\looseness=-1

\textbf{Warm runs.}
We time query execution, excluding one-time setup costs. Before the timed runs, we therefore do
two warmup runs with small inputs for each query, which initialize libraries and
computation kernels. We report the median of three timed runs over the real input (a single run
when the first exceeds $15$\,min). Before every timed run of the proxies, we clear \sysname's tokenizer
caches and its caches of values derived from semantic operator prompts. For vLLM, we reset only the prefix
and multimodal caches, not others such as its tokenizer, grammar, and encoder caches, which may let it reuse
some work across runs. Requests within a run still share the operator's instruction prefix through the
prefix cache. Warm times do not include loading the input tables into GPU memory. Image and audio
files are pinned in memory before the runs and read on the CPU during query execution and are included in the times, as in prior
work~\cite{lotuscode2025, thalamusdbcode}.

\section{\sysname Competitiveness}
\label{sec:results}
\begin{figure*}[t]
  \centering
  \includegraphics[width=\textwidth]{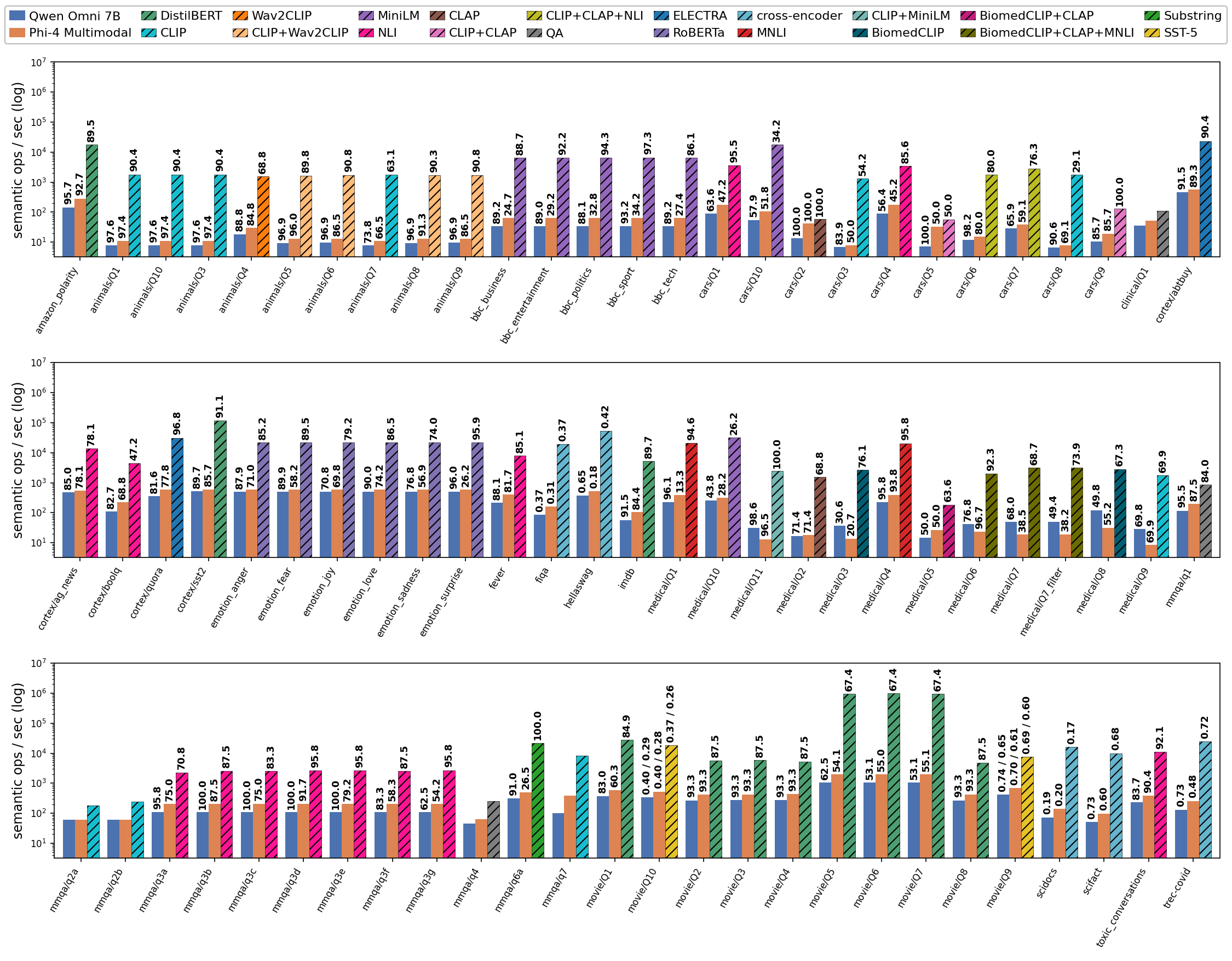}\vspace{-5pt}
  \caption{Per-workload throughput (semantic ops/s) of the two MLLMs (omni, phi4) and the
    per-operator proxy (hatched bars). Data labels show model scores: nDCG@10 (ranking),
    Spearman's $\rho$/Kendall's $\tau$ (\texttt{movie/Q9}, \texttt{Q10}), accuracy in \% (rest).}
  \label{fig:perfscore}
\end{figure*}
\textbf{Throughput.}
Figure~\ref{fig:perfscore} reports per-workload throughput (semantic ops/s) for the
two served MLLMs and the proxy, with each model's score above its bar, covering the 80 of 85 workloads a
proxy can serve (invoice OCR and two mmqa geography-membership queries have no
suitable proxy and are MLLM-only). The proxy is \emph{faster on every one of them}, by a
median of $49\times$ and up to $496\times$, over the faster MLLM, and even the smallest
margin ($1.4\times$) keeps it ahead.%
\looseness=-1

\textbf{Where the speedup is largest.}
The speedup over the faster MLLM is largest where a
fast proxy replaces a slow MLLM. The largest gains are on the review-pair filters
\texttt{movie/Q5}--\texttt{Q7} ($478$--$496\times$). Each keeps the pairs of one movie's reviews
with the same (\texttt{Q5}) or opposite (\texttt{Q6}, \texttt{Q7}) sentiment, $65{,}024$ pairs
of rows over $128$ distinct reviews. The MLLMs run one inference per distinct pair
($16{,}256$). The faster one, phi4, runs at ${\sim}500$ inferences/s, $70\%$ of its prefill roof
(Section~\ref{sec:roofline}), so at its roof it would be only $1.4\times$ faster. The proxy
instead labels each distinct review once per side of the pair with DistilBERT ($256$
inferences) and compares the two labels of each pair. Of the $478$--$496\times$, the proxy accounts for $10\times$ and deduplication for $48\times$,
since phi4 is $48\times$ faster if it labels reviews as the proxy does, using a rewritten query with
new prompts. We do not rewrite queries for MLLMs. On workloads without a
deduplication advantage, the median speedup is $49\times$ and the maximum $230\times$, on the
\texttt{cars/Q8} image filter. Image and audio workloads generally gain more than text
workloads, a median of $73\times$ against $37\times$. The largest text gain after
\texttt{movie/Q5}--\texttt{Q7} is on the \texttt{cortex/sst2} sentiment filter ($196\times$).
Both MLLMs run there at $75\%$/$84\%$ of their prefill roofs (Section~\ref{sec:roofline}), so
even at its roof phi4 would trail the proxy by over $160\times$.\looseness=-1

\begin{figure*}[t]
  \centering
  \includegraphics[width=\textwidth]{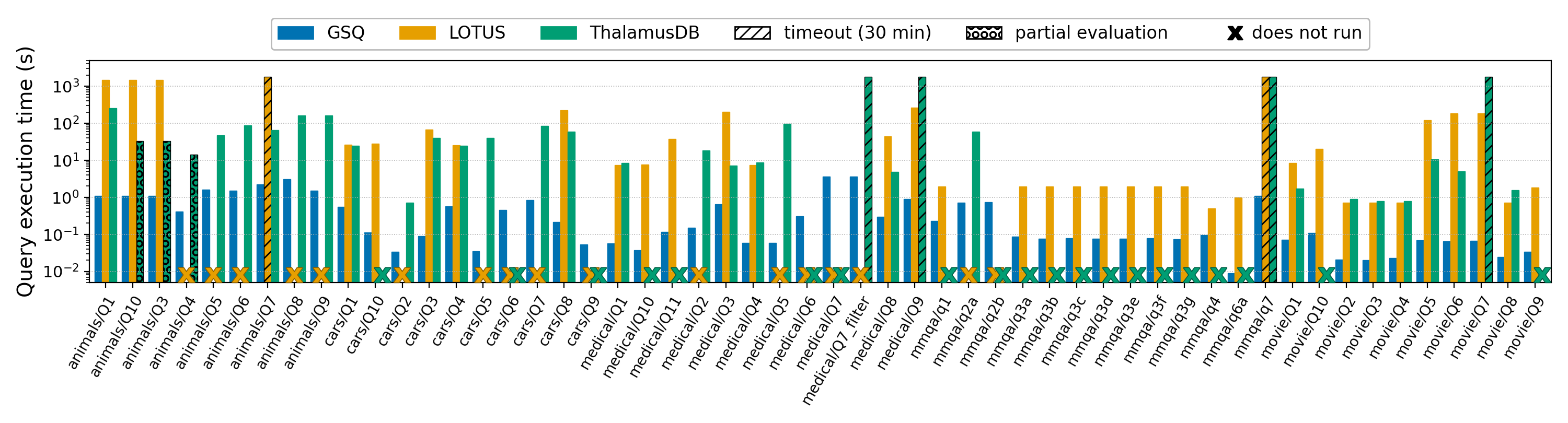}\vspace{-5pt}
  \caption{Query execution time (log scale) of \sysname (with proxies), LOTUS, and
    ThalamusDB on the $54$ SemBench workloads \sysname serves with proxies. {\fontfamily{DejaVuSans-TLF}\fontseries{b}\selectfont x}: unsupported or
    failed. Striped: did not finish within $30$ minutes. Circles: partial evaluation.}
  \label{fig:related_times}
\end{figure*}
\textbf{Accuracy.}
Of the 85 workloads, five have no suitable proxy and five more lack readily
available gold, so they are not scored. The rest are scored against gold, the five
ranking workloads by nDCG, \texttt{movie/Q9} and \texttt{Q10} by rank correlation, and
the remaining $68$ by accuracy. Accuracy is
measured at the semantic-operator level, comparing each per-row prediction against
gold rather than at the query-answer level. This is a strictly harder bar, since an
aggregate can land near the truth while many of its predictions are wrong, as when an
\texttt{AVG} runs over a noisy filter, so per-operator scoring exposes errors that
query-level accuracy would hide. Figure~\ref{fig:perfscore} gives each model's score
above its throughput bar, as accuracy in percent, as nDCG@10 for the ranking workloads,
and Spearman's $\rho$ / Kendall's $\tau$ for \texttt{movie/Q9} and \texttt{Q10}.
On these 68 workloads, the proxy's accuracy is within 10 percentage points of omni's
(phi4's), or above it, for 55 (64) workloads.
The proxy trails both MLLMs by more than 10 points on four workloads (\texttt{cars/Q8},
\texttt{cortex/boolq}, \texttt{cars/Q10}, \texttt{animals/Q4}). \texttt{cars/Q5} has only two scored rows, so one wrong answer puts the proxy at $50\%$ against omni's $100\%$.

\textbf{Ranking.}
Figure~\ref{fig:perfscore} reports ordering quality (nDCG@10) of \texttt{AI\_RANK} on four
BEIR~\cite{thakur2021beir} workloads with $500$ first-stage candidates per query and
on HellaSwag~\cite{zellers2019hellaswag}, adapting Chung et
al.'s setup~\cite{chung2026proxy}, where each of $200$ validation contexts ranks its top $500$
MiniLM candidates from the corpus of all $800$ endings and its correct ending is the
single relevant item, isolating ordering quality from the binary-decision accuracy
above. The cheap cross-encoder proxy exceeds phi4 on four of the five datasets, trailing it only on
\texttt{scidocs}, where every model is weak ($0.17$ to $0.20$). It reaches omni on
\texttt{fiqa} ($0.372$ against $0.369$) and comes within $0.01$ of it on
\texttt{trec-covid} ($0.717$ against $0.727$), and trails it on \texttt{scifact} ($0.683$
against $0.733$) and HellaSwag ($0.418$ against $0.655$). On the four BEIR datasets, ranking thus joins the on-axis
filters as a case where the proxy is both fast and accurate. HellaSwag, a
commonsense-inference benchmark, is the exception. On \texttt{movie/Q9} and \texttt{Q10}, which rank
reviews and movies, the SST-5 proxy's Spearman $\rho$ is within $0.06$ of both MLLMs ($0.69$ against
$0.70$--$0.74$, and $0.37$ against $0.40$).%
\looseness=-1

\textbf{Additional speedup potential.}\label{sec:coldstart}
\looseness=-1 \sysname prepares a proxy's inputs and runs the proxy when a query arrives.
When the data is known before the queries, part of this work can move out of the query. A
system can store each row's token IDs (text) or embeddings (images) for the models a query
might use. Quail~\cite{quailcode} stores token IDs, and Chung et al.~\cite{chung2026proxy}
evaluate classifiers over stored embeddings. As an example, storing CLIP embeddings for the
images of \texttt{animals/Q1} takes $1.5$\,s once. Afterwards, the query's semantic work
falls from $1.10$\,s to $10$\,ms and the query runs $87\times$ faster. Each query thus
saves $1.10$\,s, which repays the $1.5$\,s after two runs. For text, storing token IDs
removes only GPU tokenization, which is already fast, while the model still reads every
input, so the difference is small. Precomputations may not always be reusable. The same
column can reach different proxies in different queries, each with its own input
preparation (e.g., WordPiece tokens for DistilBERT, BPE for RoBERTa and SentencePiece for NLI
on a text column, or a $48$\,kHz clip cut to $10$\,s for CLAP but a whole $16$\,kHz clip for
Wav2CLIP on an audio column), so state stored for one proxy does not serve another. Moreover,
stored state must cover every row, since neither the query's
model nor its filters are known in advance, whereas \sysname chooses a model per operator
and prepares only the rows that reach it. \sysname could still use precomputation where its
cost is repaid, such as for repeated queries or for columns whose proxy is fixed.

\subsection{State-of-the-Art (SOTA) Systems Evaluation}
\label{sec:related-comparison}
We tested two SOTA systems, LOTUS v1.2.4~\cite{lotuscode2025} and ThalamusDB v0.1.15~\cite{thalamusdbcode}, on the $54$ SemBench workloads that \sysname serves with proxies. Both run SemBench's query implementations~\cite{sembenchcode}, with prompts, output columns, and joins edited to match \sysname's. \sysname's \texttt{movie/Q8} is a filter, so LOTUS's version uses a filter instead of SemBench's classification. SemBench has no LOTUS \texttt{medical/Q11} or ThalamusDB \texttt{medical/Q7\_filter}, so we translated \sysname's. Both call one of our served models (omni through vLLM with $256$ requests in flight) using litellm~\cite{litellm} with a per-thread HTTP client, except that ThalamusDB's join operator code~\cite{thalamusdbcode} sends one request at a time. Both send every semantic operation to omni, except LOTUS in semantic joins, where an embedding-model cascade (E5~\cite{wang2022e5} for text, CLIP~\cite{radford2021clip} for images) resolves the pairs it is confident about.

\textbf{Findings.}
Figure~\ref{fig:related_times} shows warm run times (Section~\ref{sec:setup}) for \sysname and the SOTA systems. \sysname is faster on every workload either system runs, by a median of $118\times$ ($5.3$--$2{,}784\times$) over LOTUS and $63\times$ ($11.2$--$1{,}665\times$) over ThalamusDB. LOTUS's cascade does not close the gap ($1{,}790$--$2{,}784\times$ on \texttt{movie/Q5}--\texttt{Q7}), as learning when it is confident takes many omni calls and much CPU work, and on \texttt{Q6}--\texttt{Q7} many pairs still go to omni. On \texttt{movie/Q5}--\texttt{Q7}, LOTUS sends omni $13.1$K--$28.0$K pairs of reviews, one per call, whereas \sysname's proxy labels the $128$ distinct reviews once per side of the pair ($256$ inferences, Section~\ref{sec:results}). Six runs exceed the $30$-minute limit, where \sysname is at least $494\times$ faster: LOTUS on \texttt{mmqa/q7} and \texttt{animals/Q7}, and ThalamusDB on \texttt{movie/Q7}, \texttt{mmqa/q7}, \texttt{medical/Q7\_filter}, \texttt{Q9}. ThalamusDB's nested-loop joins cover the full cross product ($22.1$M pairs for \texttt{medical/Q9}). Coverage is also partial. LOTUS cannot process audio ($15$ queries) and fails two image joins (\texttt{mmqa/q2a}, \texttt{q2b}) in its CLIP-based join plan. ThalamusDB cannot score, classify, extract, or complete ($9$), filter on two columns of one table ($8$) or on a join result ($2$), or take images and audio together ($1$). Its \texttt{ORDER BY {$\ldots$} LIMIT} (\texttt{animals/Q3}, \texttt{Q4}, \texttt{Q10}) does a partial evaluation, so those queries are excluded from \sysname speedups over it.

\section{Impact of Architectural Choices}
\label{sec:substrate}
\sysname runs the full pipeline (relational operators, input preparation, and inference)
in-process on the GPU, with few exceptions (Sections~\ref{sec:arch},~\ref{sec:gputok}). In this section, we
study how performance depends on whether semantic operators are evaluated by a proxy or by a
served model, whether the relational engine and the model's inference and input preparation
run on the CPU or the GPU, and whether the model runs inside or outside the database process. We use a subset of text, image, and audio workloads for this study.

\looseness=-1 \textbf{Taxonomy.}
We introduce a three-letter taxonomy of execution configurations, and
Table~\ref{tab:substrate-draft-arch} lists the ten we run. The first letter is where the
relational engine runs (\textbf{G} for the GPU, \textbf{C} for the CPU). The second is where the model that
evaluates the semantic operator runs (\textbf{L} for a served LLM, \textbf{C} for a proxy on the CPU inside the
database process, \textbf{S} for a proxy on a separate GPU server, \textbf{G} for a proxy on the GPU inside the
database process). The third is where that model's inputs are prepared (\textbf{C} for the CPU, \textbf{G} for
the GPU). \textbf{GGG} is \sysname's design. Input preparation is tokenization for text,
and decoding and feature extraction for images and audio. \textbf{GLC} and \textbf{CLC}
use the faster of omni and phi4 on each workload.

Existing semantic-query systems all run relational work on the CPU (first letter \textbf{C}), using
pandas~\cite{mckinney2010pandas}, SQLite~\cite{sqlite}, DuckDB~\cite{raasveldt2019duckdb}, DataFusion~\cite{lamb2024datafusion}, or custom
engines. LOTUS~\cite{lotuscode2025}, Palimpzest~\cite{palimpzest2024}, DocETL~\cite{docetl2024},
FlockMTL~\cite{flockmtl2025}, FFX~\cite{ffx2026}, Cortex~\cite{liskowski2026cortex}, and the current
ThalamusDB~\cite{thalamusdbcode} send each row to a served model (\textbf{CLC}). The original
ThalamusDB~\cite{thalamusdb2024} and LOTUS's local models run inference inside the query process with CPU input
preparation (\textbf{CGC}), and the original ThalamusDB, LOTUS, Palimpzest, and DocETL run their local models
on the CPU when no GPU is present (\textbf{CCC}). JEVDB~\cite{jevdb2026} calls a decision model served over
HTTP (\textbf{CSC} if that server uses a GPU), and ELEET~\cite{eleet2024} and Quail~\cite{quailcode} run their models in GPU worker processes, a local
form of \textbf{CSC}. Chung et al.~\cite{chung2026proxy} classify with a CPU model, and CAESURA~\cite{caesura2024} runs its
vision and text models in the query process on the CPU (\textbf{CCC}). These are design correspondences.
\textbf{CGG} corresponds to no existing system. It pairs a CPU relational engine with GPU
input preparation, a component that only \sysname provides.

\begin{table}[t]
  \centering
  \footnotesize
  \caption{Taxonomy of configurations we evaluate.}
  \label{tab:substrate-draft-arch}
  \setlength{\tabcolsep}{4pt}
  \setlength{\extrarowheight}{1pt}
  \begin{tabular}{@{}lccccc@{}}
    \toprule
    \textbf{Config} & \shortstack{\textbf{Relational}\\\textbf{backend}}
      & \shortstack{\textbf{Semantic}\\\textbf{model}}
      & \shortstack{\textbf{Inference}\\\textbf{backend}}
      & \shortstack{\textbf{Input-prep}\\\textbf{backend}}
      & \shortstack{\textbf{In-}\\\textbf{process?}} \\
    \midrule
    \textbf{GLC} & GPU & served MLLM & GPU & CPU & N \\
    \specialrule{\lightrulewidth}{0pt}{0pt}
    \textbf{GCC} & GPU & CPU proxy & CPU & CPU & Y \\
    \specialrule{\lightrulewidth}{0pt}{0pt}
    \textbf{GSC} & GPU & proxy server & GPU & CPU & N \\
    \specialrule{\lightrulewidth}{0pt}{0pt}
    \textbf{GGC} & GPU & GPU proxy & GPU & CPU & Y \\
    \specialrule{\lightrulewidth}{0pt}{0pt}
    \textbf{GGG} & GPU & GPU proxy & GPU & GPU & Y \\
    \specialrule{\lightrulewidth}{0pt}{0pt}
    \textbf{CLC} & CPU & served MLLM & GPU & CPU & N \\
    \specialrule{\lightrulewidth}{0pt}{0pt}
    \textbf{CCC} & CPU & CPU proxy & CPU & CPU & Y \\
    \specialrule{\lightrulewidth}{0pt}{0pt}
    \textbf{CSC} & CPU & proxy server & GPU & CPU & N \\
    \specialrule{\lightrulewidth}{0pt}{0pt}
    \textbf{CGC} & CPU & GPU proxy & GPU & CPU & Y \\
    \specialrule{\lightrulewidth}{0pt}{0pt}
    \textbf{CGG} & CPU & GPU proxy & GPU & GPU & Y \\
    \bottomrule
  \end{tabular}
\end{table}

\begin{figure}[t]
  \centering
  \includegraphics[width=\columnwidth]{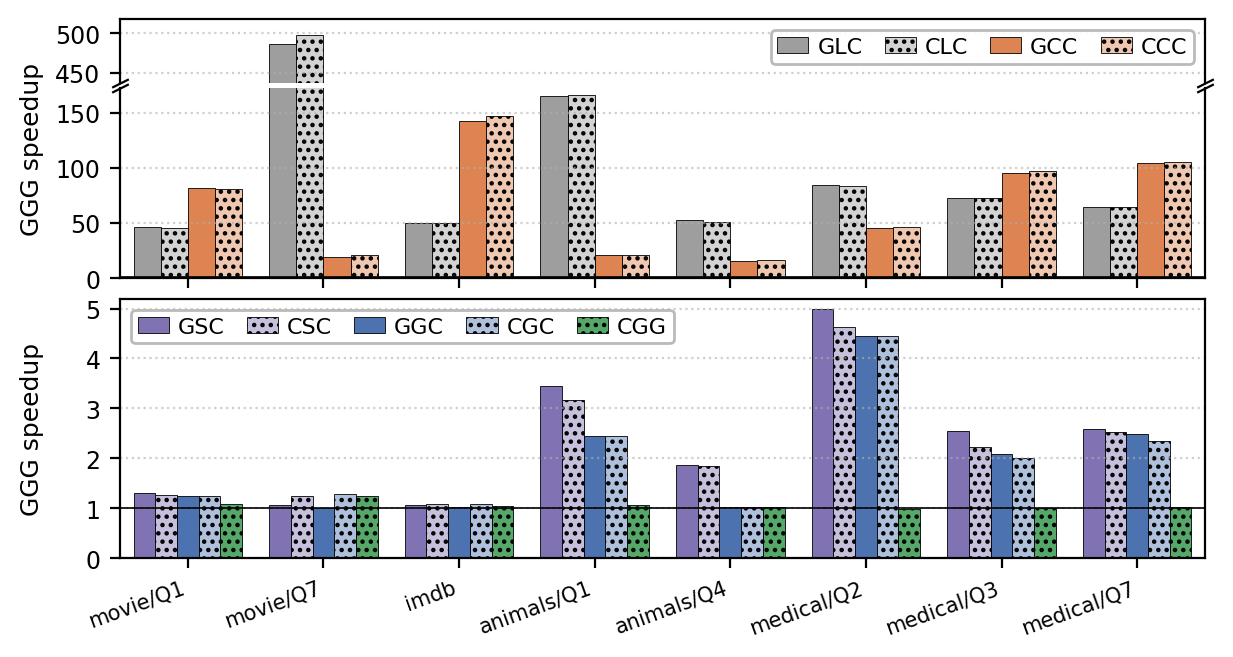}
  \caption{Speedup of \textbf{GGG} (=\sysname) over other configurations.}
  \label{fig:substrate-speedup}
\end{figure}

\looseness=-1 \textbf{Our setup.} For the CPU relational backend, we use DuckDB~\cite{duckdbcode}. In the
CPU-relational configurations, DuckDB runs the relational part of the query, the semantic predicate runs exactly
as \sysname runs it (same distinct-value batching, prompt filling, and backend calls) on the rows that reach it,
and DuckDB runs the rest of the query on the rows it keeps. Data transfer between DuckDB and the semantic
backend, in both directions, is included in the timings. Unlike many existing systems~\cite{thalamusdb2024, palimpzest2024, lotuscode2025, docetl2024, caesura2024}, we compile and tune our CPU proxies. CPU proxies are pre-compiled and run in fp32, the fastest
precision on these CPUs (fp16 runs at $0.079$--$0.23\times$ and bf16 at $0.058$--$0.21\times$ the throughput of
fp32), and prepare inputs with the Hugging Face fast tokenizer~\cite{wolf2020transformers} for text,
torchvision~\cite{torchvision2016} decoding with \sysname's resize on worker threads for images, \sysname's
resampling and mel computation per clip for CLAP, and Wav2CLIP's reference loader. All proxy configurations
share the same proxy code and pipeline (Section~\ref{sec:pipeline}). The GPU configurations run as in
Section~\ref{sec:setup}, except that \textbf{GSC} and \textbf{CSC} send raw strings or encoded media bytes to
the proxy service in binary requests of 32\,MB with 8 in flight (16 for CLIP), and the service prepares
inputs on its CPU. Batch sizes, request sizes, and requests in flight are fixed values selected from offline
profiling runs. GPU proxies run in fp16, and \textbf{GGC} in fp32 serves as a matched-precision
control. Figure~\ref{fig:substrate-speedup} shows \sysname's speedup over every other configuration.

\textbf{Q1: Which model should evaluate the operator? (second letter: L $\rightarrow$ C $\rightarrow$ G)}
Section~\ref{sec:results} shows that \sysname's proxies outrun the served MLLMs (median
$49\times$ over the faster MLLM). Here, \textbf{GGC} is $19$--$487\times$ faster than \textbf{GLC} on every
workload, most on \texttt{movie/Q7}, where the MLLM runs $16{,}256$ inferences
(Section~\ref{sec:results}) while the proxies run $256$.
A similar reduction to $256$ inferences for the MLLM would require rewriting the query with new prompts. A CPU proxy is not enough (Figure~\ref{fig:substrate-speedup}, upper). \textbf{GCC} beats
\textbf{GLC} only on three of the five image and audio workloads ($1.8$--$7.7\times$) and on
\texttt{movie/Q7} ($25.0\times$). On the other workloads, \textbf{GLC} is $1.3$--$2.9\times$
faster than \textbf{GCC}. \textbf{GGC} is $19$--$138\times$ faster than \textbf{GCC} on text and
$8.8$--$46\times$ on images and audio. Part of this gap is precision, since GPU proxies
run in fp16 and CPU proxies in fp32. Run in fp32, \textbf{GGC} is still $8.0$--$17\times$
faster than \textbf{GCC}, and fp16 adds a further $2.3$--$8.1\times$ for text models and
$0.97$--$2.9\times$ for image and audio models.
Substituting a proxy for a served MLLM thus pays off reliably only when the proxy
runs on a GPU.\looseness=-1

\textbf{Q2: In-process or a separate service? (second letter: S $\rightarrow$ G)}
\textbf{GSC} and \textbf{GGC} run the same GPU proxy and differ only in the process
boundary (Figure~\ref{fig:substrate-speedup}, lower). The boundary costs little for text, where
\textbf{GSC} is within $8\%$ of \textbf{GGC}, and more for images and audio, where \textbf{GSC} is
$1.04$--$1.8\times$ slower, most on \texttt{animals/Q4} ($1.8\times$, $102$\,KiB per clip) and
\texttt{animals/Q1} ($1.4\times$, $620$\,KiB per image). \textbf{CSC} and \textbf{CGC} differ by similar
factors on every workload.

\textbf{Q3: Where should inputs be prepared? (third letter: C $\rightarrow$ G)}
Once inference runs in-process on the GPU, preparing its inputs on the CPU becomes the
next cost, mostly for images and audio. Moving input preparation to the GPU (\textbf{GGC} to \textbf{GGG} in Figure~\ref{fig:substrate-speedup}, lower) gains
$1.2\times$ on \texttt{movie/Q1} through GPU tokenization
(Section~\ref{sec:gputok}), but at most $1.03\times$ on \texttt{imdb} and
\texttt{movie/Q7}. Decoding JPEGs on the GPU's hardware decoder (nvImageCodec) gains
$2.4\times$ on \texttt{animals/Q1} and $2.1\times$ on \texttt{medical/Q3}, GPU
resampling and mel computation gain $4.5\times$ on \texttt{medical/Q2}, and all three
together gain $2.5\times$ on \texttt{medical/Q7}. The C $\rightarrow$ G step in DuckDB
(\textbf{CGC} to \textbf{CGG}) gains $1.02$--$4.5\times$ on the same workloads. On
\texttt{animals/Q4}, \textbf{GGG} $=$ \textbf{GGC} and \textbf{CGG} $=$ \textbf{CGC}, since
\sysname prepares Wav2CLIP's input on the CPU, where its resampling is faster.

\looseness=-1 \textbf{Q4: Does keeping the entire pipeline on the GPU help? (first and third letters: C $\rightarrow$ G)}
Yes. Compared with \textbf{CGC} (Figure~\ref{fig:substrate-speedup}, lower), which runs relational
operators and input preparation on the CPU, \textbf{GGG} is $1.1$--$1.3\times$ faster on text and
$2.0$--$4.5\times$ on images and audio, but only $3\%$ on \texttt{animals/Q4}, whose input \sysname prepares on the CPU.
Moving only the relational operators (\textbf{CGG} to \textbf{GGG}) gains $1.25\times$ on
\texttt{movie/Q7}'s self-join and at most $8\%$ elsewhere.
These workloads do not include heavy relational work, like large joins and
aggregations.

\looseness=-1 A semantic query has a relational part and a semantic part, and the balance
between them is orthogonal to the architectural choices above but changes the relative
differences between them. This balance can be affected by several factors. First, a faster
semantic part raises the relational share. On \texttt{medical/Q2}, the relational share is
$0.08\%$ with \textbf{CLC}, $0.2\%$ with \textbf{CCC}, $1.0\%$ with \textbf{CGC}, and $4.9\%$
with \textbf{CGG}, and on \texttt{movie/Q7}, it is $0.14\%$ with \textbf{CLC} ($16{,}256$ inferences) but $52.2\%$ with \textbf{CGG} ($256$ inferences).
Second, predicate and join selectivities change the ratio of relational to
semantic work. To evaluate this, we add a predicate before \texttt{movie/Q1}'s semantic operator
that passes a fraction $s$ of the rows, down to 3 at $s=0.001$. The semantic work shrinks with
$s$, while part of the relational work, such as reading the input table, does not. With
\textbf{CGG}, the relational share rises from $7.8\%$ at $s=1$ (against $0.22\%$ with \textbf{CLC}) to
${\sim}34\%$ at $s\le0.01$. Third, precomputation
raises the relational share (Section~\ref{sec:coldstart}). Accelerating the relational
operators themselves is the subject of GPU-database research~\cite{cui2026tqpp, wu2026eiger}.
\sysname inherits that work, and its use of cuDF is an implementation choice rather than a
claim about relational performance.

\section{Proxy Memory Budgeting}
\label{sec:memory}
In the proxy-only deployment (no served MLLM), the relational engine and the proxies share one GPU.
The proxies are lightweight. All $13$ proxy models together take $3.3$~GiB of GPU memory
($4.1\%$ of an $80$~GiB A100), the largest $0.81$~GiB, against $16.8$~GiB for
omni's weights and $8.8$~GiB for phi4's as vLLM loads them. A served
MLLM also needs a KV cache that grows with the requests in flight and their context
($56$ and $128$~KiB per token, and vLLM held $55$ and $62$~GiB in our runs), whereas a proxy keeps
no per-request state beyond a batch's activations. On top of the resident models only the
running proxy's transient activation varies with the workload, and the relational
data is the large, variable tenant on the rest of the GPU. We investigate whether
the proxies' memory, the resident models and the running proxy's transient, can be held
within a fixed budget so the relational engine's headroom is guaranteed, even for very
large inputs. Given a memory budget, \sysname subtracts the memory of
the models it has loaded and sizes the running proxy's batches to the rest.\looseness=-1

\begin{figure}[t]
  \centering
  \includegraphics[width=\columnwidth]{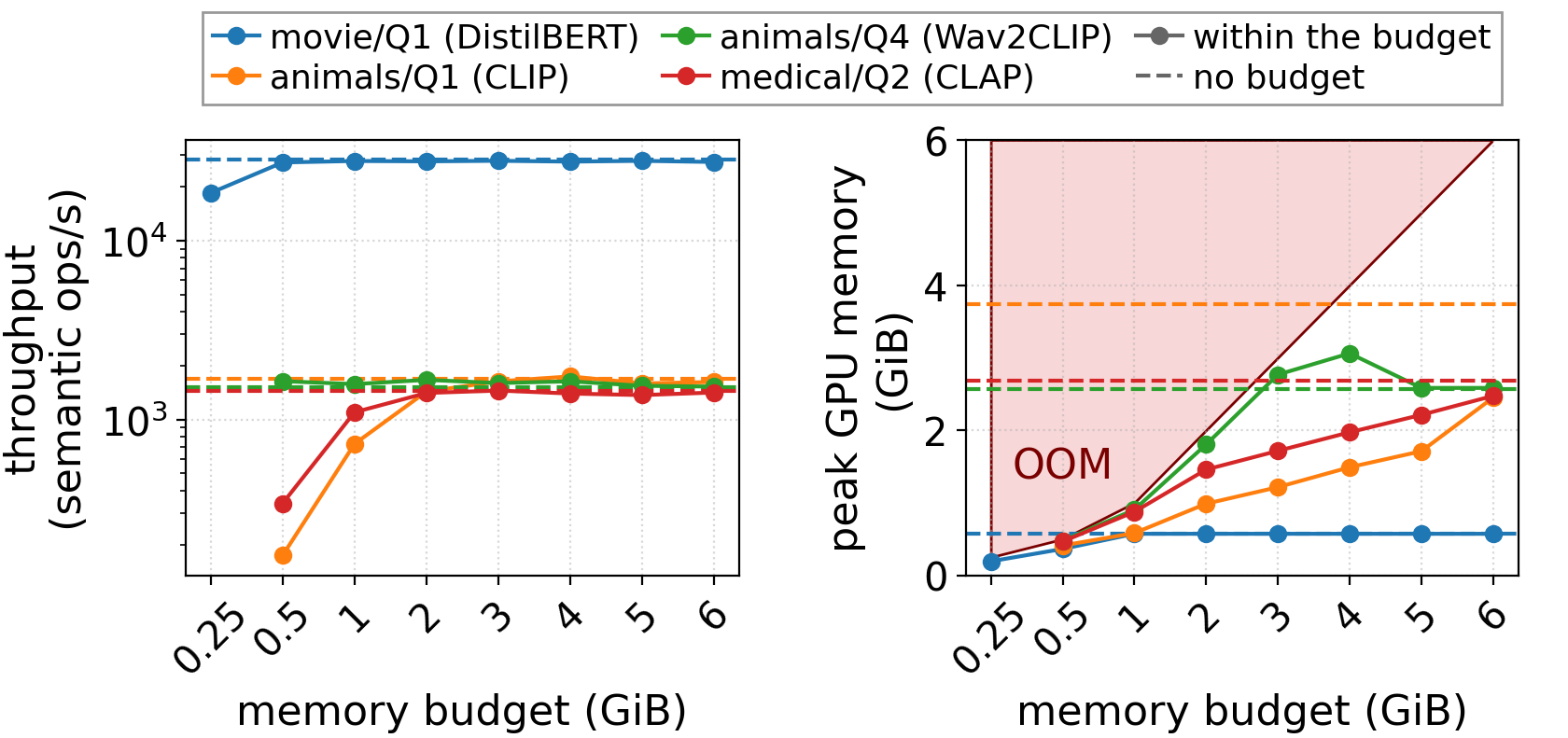}
  \caption{Throughput and peak GPU memory of one query per proxy under each memory budget
    and without one.}
  \label{fig:membudget}
\end{figure}

\begin{figure}[t]
  \captionsetup{belowskip=-6.5pt}
  \centering
  \includegraphics[width=\columnwidth]{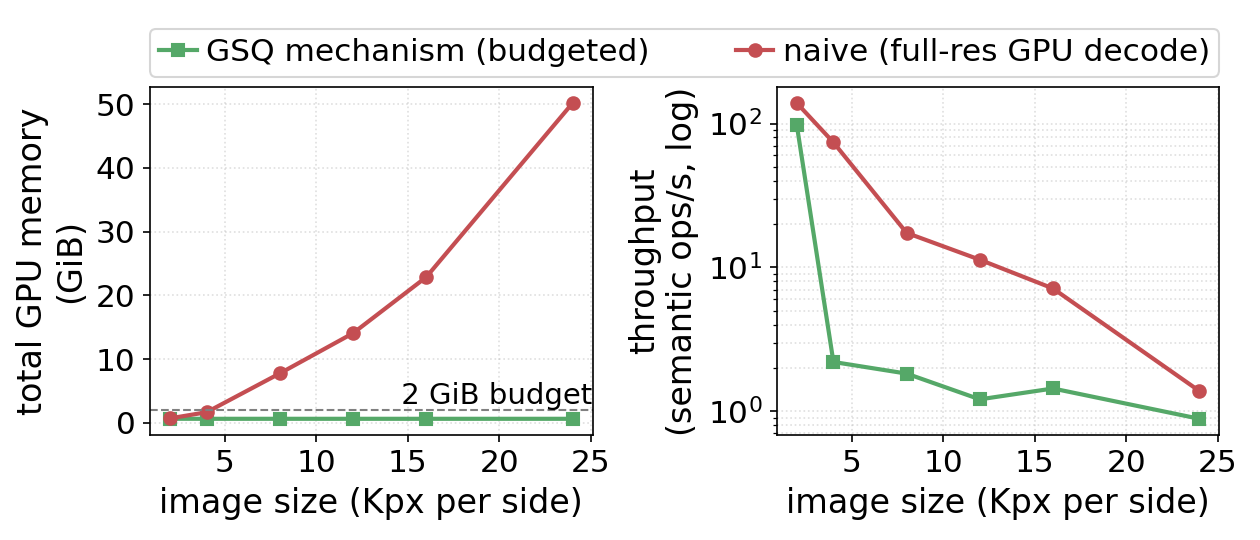}
  \caption{Total GPU memory and throughput versus image size, for stress test, with and without a
    memory budget.}
  \label{fig:memstress}
\end{figure}

\textbf{Staying within a memory budget.}
Given only a memory budget, \sysname sizes each proxy's batches and input-preparation steps
to the memory left after the models it keeps resident. The semantic part of the query thus
stays within any budget of at least that resident memory plus what one item needs, and
completes without running out of memory. Figure~\ref{fig:membudget} shows this on DistilBERT, CLIP, Wav2CLIP and CLAP queries under budgets
from $0.5$ to $6$~GiB ($0.25$~GiB also for DistilBERT) and without one. Here and in
the stress test of Figure~\ref{fig:memstress}, only the query's proxy is loaded. Every
budgeted run completes within its budget, and the adaptation costs throughput most at small
budgets. From $2$~GiB ($3$~GiB for images) every proxy keeps $94$ to $109\%$ of its
unbudgeted throughput. At $0.5$~GiB, CLIP and CLAP fall to $10\%$ and $24\%$ with about $0.2$~GiB remaining
beyond their resident models. At $4$ to $6$~GiB, CLIP and CLAP still use less peak GPU memory
than without a budget. \sysname prepares their inputs in
budget-sized pieces instead of whole batches, so less memory is in use at once, and the
allocator keeps less freed memory cached for reuse than in the unbudgeted runs.\looseness=-1

\textbf{Bounding a single oversized input.}
Batch sizing bounds the aggregate but not one large item. \sysname therefore
bounds each item, per modality. For images it uses \emph{downscale-on-decode}, a host-side
libjpeg~\cite{libjpegturbo} scaled decode that shrinks an image too large for the budget before it reaches the
GPU, at a cost in throughput. For audio, CLAP takes a fixed $10$~s input, and \sysname
\emph{truncates} a clip to that window before it reaches the GPU. For Wav2CLIP, \sysname splits
a clip too long for the budget into windows and pools their embeddings.
For text it uses \emph{windowing} with mean-pooling and tokenizes a row too large for the
budget in pieces. A batch selector picks the largest batch whose activations fit half of
the working budget, the budget minus the resident models. \sysname also caps the GPU memory
allocator so that, together with the memory the image decoders and the GPU tokenizer
allocate outside the model framework, the proxy stays within the budget. If a step still
needs more memory than the cap leaves, its allocation fails, and \sysname redoes the step on
two halves of its batch, halving again down to a single item if needed
(\emph{OOM-backoff}). This covers the forward passes and the GPU input preparation (image
resizing, audio features, tokenization).

\textbf{The bounds hold regardless of input size.}
With these per-item bounds, no single input can push the proxy past its budget, however
large it grows. Figure~\ref{fig:memstress} demonstrates this on synthetic images up to
$24$K px per side, far beyond the largest image in our datasets ($3{,}264$ px, median
$450$ px). Without a budget, decoding each image at full resolution on the GPU takes total
GPU memory from $0.71$~GiB at $2$K~px to $50.2$~GiB at $24$K~px. With a $2$~GiB budget,
downscale-on-decode holds it within $0.65$~GiB at every size. Throughput is $97$ against
$139$~semantic ops/s at $2$K~px and drops at larger sizes ($2.2$ against $74$ at $4$K~px,
$1.8$ against $17$ at $8$K~px). Audio and text stay within the same budget. CLAP's peak
stays at $1.17$~GiB for clips from $10$ to $240$~s, since only a clip's $10$~s window reaches
the GPU. The text peak grows from $0.40$ to $1.68$~GiB between $64$ and $16{,}384$ words,
below the budget at every length.

\textbf{Cost of the bound.}
The mechanisms differ in whether they cost throughput, fidelity, both, or neither. Batch
sizing, the allocator cap and OOM-backoff do not shrink or cut any input. The exception is a
single Wav2CLIP clip or text row that still does not fit, which OOM-backoff splits. These
mechanisms cost throughput most when the budget is too small for the workload. OOM-backoff
needs no prior memory estimate but wastes the work of a failed attempt. Once an image decoder
is first used, \sysname reserves memory for the largest decode the budget allows. This reserve
leaves less memory for batches. Of the per-item bounds, downscale-on-decode costs
throughput, since it moves decoding to the slower host. It is lossy only for a model that
would use higher resolution. Windowing a clip for Wav2CLIP can cost throughput and fidelity,
since each window needs its own forward pass and pooling the windows' embeddings only
approximates one pass over the whole clip. Tokenizing a text row in pieces yields the same
windows as tokenizing the row whole whenever each piece ends at whitespace. Truncation to
CLAP's window adds no cost, since CLAP uses only that window with or without a budget.\looseness=-1

\section{Related Work}
\sysname sits at the intersection of two active lines of work. \emph{Semantic query
processing} extends SQL with LLM-backed operators but executes the relational layer on CPUs.
\emph{GPU databases} run relational operators on the GPU but lack first-class semantic
operators. To our knowledge, no prior system runs semantic queries on a GPU relational
engine with first-class support for semantic operators.

\textbf{Semantic query processing.}
A recent wave of systems adds natural-language, LLM-backed operators to the
relational model. Snowflake's Cortex AISQL~\cite{liskowski2026cortex} serves
open-weight models on GPU but runs SQL on CPU warehouses, billing the two separately.
LOTUS~\cite{patel2025semantic} formalizes semantic operators as a declarative relational
extension, using the GPU only to serve the LLM and
embedding models. SemBench~\cite{lao2026sembench} benchmarks such engines with the
relational layer on CPU and the GPU only for embeddings. Prior semantic query systems run their
operators over CPU relational engines, such as custom Python executors (Palimpzest~\cite{palimpzest2024},
DocETL~\cite{docetl2024}), DuckDB (ThalamusDB~\cite{thalamusdb2024}, FlockMTL~\cite{flockmtl2025}),
pandas~\cite{mckinney2010pandas} (LOTUS, ELEET~\cite{eleet2024}), SQLite (CAESURA~\cite{caesura2024}), and a custom
factorized engine (FFX~\cite{ffx2026}).
FlockMTL accepts audio but transcribes it to text before the model call~\cite{flockmtlcode}. CAESURA~\cite{caesura2024} uses an LLM to plan queries
over tables, text, and images.
JEVDB~\cite{jevdb2026, jevdbcode} maps typed predicates to non-generative, single-pass decision
models and prunes join candidates with semijoin reduction and semantic Bloom filters
over a vectorized CPU engine, and its code accepts images.
Quail~\cite{quail2026, quailcode} couples query planning with its own GPU LLM-inference engine
(plan-driven KV reuse), but its relational layer is DataFusion on the CPU and
it queries text and images. In all of
these the relational layer stays on the CPU and the GPU, if used, only runs inference.
\sysname instead runs the relational operators on the GPU (cuDF) and co-locates proxy
inference on the same device.%
\looseness=-1

\textbf{Proxy models and cascades.}
The high per-row cost of LLM operators has motivated cheaper approximations.
Chung et al.'s proxy-model study~\cite{chung2026proxy} runs lightweight proxies over
embedding vectors for semantic filtering and ranking on CPU OLAP and HTAP backends,
but \emph{trains} each proxy for the target query, online from LLM-labeled samples or
offline per workload. ELEET~\cite{eleet2024} replaces the LLM in joins and unions over
text and tables with a pre-trained small model.
LOTUS~\cite{patel2025semantic} likewise adds lightweight proxies via model cascades and
accuracy-guaranteed optimizations. Cortex AISQL's cascades~\cite{liskowski2026cortex} also call
their first stage a proxy, but it is a smaller LLM (Llama3.1-8B), not a proxy by our definition. The non-generative decision models of
JEVDB~\cite{jevdb2026} are the same single-pass, no-decode class as \sysname's proxies;
our substrate analysis (Section~\ref{sec:substrate}) shows that on the CPU this class beats
the served MLLM only on image and audio operators, while on the GPU it beats it on every
workload. \sysname trains no proxy, choosing off-the-shelf
pre-trained models by the query's operator, modality and workload, trading peak per-dataset
accuracy for zero training cost and no overfitting, executes them on the GPU alongside
the relational engine, and studies where proxies match or fall short of the served
multimodal model across a broad workload suite.\looseness=-1

\textbf{GPU databases.}
Relational analytics on GPUs is a large, active area, optimizing GPU query operators,
data placement, interconnects, storage I/O, and compression~\cite{he2009coprocessing,
heimel2013ocelot, yuan2013yinyang, wang2014concurrent, shanbhag2020crystal,
sioulas19-partitioned-radix-join, wu25-gpu-joins-groupby, Yogatama22-mordred,
boeschen24-golap, Shanbhag22-compression, yeo2026zipflow, hong25-themis, li:hippogriffdb:vldb:2016,
chrysogelos19-hetexchange, kabic25-maximus, Rosenfeld22-revisit, cao2023gpudb}, with
systems that scale across a single GPU's memory and multiple
GPUs~\cite{yuan25-vortex, Yogatama25-lancelot, wu2026terabyte}. Production and open GPU
engines include NVIDIA GQE~\cite{nvidia_gqe}, HeavyDB~\cite{heavydb}, Kinetica~\cite{kinetica},
BlazingSQL~\cite{blazingsql}, Theseus~\cite{aramburu2025theseus}, Sirius~\cite{yogatama2026sirius},
and CoddSpeed in Microsoft Fabric~\cite{interlandi2026coddspeed}, several built directly
on the GPU DataFrame library cuDF/RAPIDS~\cite{rapids} (GQE, Sirius, Theseus, BlazingSQL), and relational operators have also been mapped
onto tensor and ML runtimes~\cite{he2022tqp, cui2026tqpp, gandhi2023tdp,
asada2022tea, tcudb, luo2026pystachio, huang2026compressed}. These deliver
high relational throughput but target relational queries, not semantic queries.
TDP~\cite{gandhi2023tdp} supports semantic processing only through a UDF-based programming
model. \sysname builds on this foundation and adds semantic
operators with proxy/served-model execution, in a design not specific to cuDF that we
expect to carry over to other GPU databases.

\section{Conclusion}
We describe \sysname, the first system to run semantic SQL queries with a GPU relational
engine providing first-class support for semantic operators. It lowers SQL to a GPU
relational plan, runs task-specialized proxies in-process on the same GPU for the semantic operators
with GPU-native tokenization, and reduces large semantic joins with a modality-aware
blocking-plus-rerank operator. Across a broad suite of text, image, and
audio workloads, its proxies deliver large speedups over the served MLLMs, with comparable accuracy on most
of them.%
\looseness=-1

\begin{acks}
We used generative AI agents to assist with coding, scripting, experimentation,
data analysis, literature search, and paper drafting and review. All paper contents remain
the responsibility of the authors.
\end{acks}

\balance
\bibliographystyle{ACM-Reference-Format}
\bibliography{references}


\begin{thebibliography}{128}


\ifx \showCODEN    \undefined \def \showCODEN     #1{\unskip}     \fi
\ifx \showDOI      \undefined \def \showDOI       #1{#1}\fi
\ifx \showISBNx    \undefined \def \showISBNx     #1{\unskip}     \fi
\ifx \showISBNxiii \undefined \def \showISBNxiii  #1{\unskip}     \fi
\ifx \showISSN     \undefined \def \showISSN      #1{\unskip}     \fi
\ifx \showLCCN     \undefined \def \showLCCN      #1{\unskip}     \fi
\ifx \shownote     \undefined \def \shownote      #1{#1}          \fi
\ifx \showarticletitle \undefined \def \showarticletitle #1{#1}   \fi
\ifx \showURL      \undefined \def \showURL       {\relax}        \fi
\providecommand\bibfield[2]{#2}
\providecommand\bibinfo[2]{#2}
\providecommand\natexlab[1]{#1}
\providecommand\showeprint[2][]{arXiv:#2}

\bibitem[\protect\citeauthoryear{Abouelenin, Ashfaq, Atkinson, Awadalla, Bach,
  Bao, Benhaim, Cai, Chaudhary, Chen, Chen, Chen, Chen, Chen, Chen, Chen, Dai,
  Dai, Fan, Gao, Gao, Garg, Goswami, Hao, Hendy, Hu, Jin, Khademi, Kim, Kim,
  Lee, Li, Li, Liang, Lin, Lin, Liu, Liu, Lopez, Luo, Madan, Mazalov, Mitra,
  Mousavi, Nguyen, Pan, Perez-Becker, Platin, Portet, Qiu, Ren, Ren, Roy,
  Shang, Shen, Singhal, Som, Song, Sych, Vaddamanu, Wang, Wang, Wang, Wu, Xu,
  Xu, Yang, Yang, Yu, Zabir, Zhang, Zhang, Zhang, and Zhou}{Abouelenin
  et~al\mbox{.}}{2025}]%
        {phi4multimodal}
\bibfield{author}{\bibinfo{person}{Abdelrahman Abouelenin},
  \bibinfo{person}{Atabak Ashfaq}, \bibinfo{person}{Adam Atkinson},
  \bibinfo{person}{Hany Awadalla}, \bibinfo{person}{Nguyen Bach},
  \bibinfo{person}{Jianmin Bao}, \bibinfo{person}{Alon Benhaim},
  \bibinfo{person}{Martin Cai}, \bibinfo{person}{Vishrav Chaudhary},
  \bibinfo{person}{Congcong Chen}, \bibinfo{person}{Dong Chen},
  \bibinfo{person}{Dongdong Chen}, \bibinfo{person}{Junkun Chen},
  \bibinfo{person}{Weizhu Chen}, \bibinfo{person}{Yen-Chun Chen},
  \bibinfo{person}{Yi-ling Chen}, \bibinfo{person}{Qi Dai},
  \bibinfo{person}{Xiyang Dai}, \bibinfo{person}{Ruchao Fan},
  \bibinfo{person}{Mei Gao}, \bibinfo{person}{Min Gao}, \bibinfo{person}{Amit
  Garg}, \bibinfo{person}{Abhishek Goswami}, \bibinfo{person}{Junheng Hao},
  \bibinfo{person}{Amr Hendy}, \bibinfo{person}{Yuxuan Hu},
  \bibinfo{person}{Xin Jin}, \bibinfo{person}{Mahmoud Khademi},
  \bibinfo{person}{Dongwoo Kim}, \bibinfo{person}{Young~Jin Kim},
  \bibinfo{person}{Gina Lee}, \bibinfo{person}{Jinyu Li},
  \bibinfo{person}{Yunsheng Li}, \bibinfo{person}{Chen Liang},
  \bibinfo{person}{Xihui Lin}, \bibinfo{person}{Zeqi Lin},
  \bibinfo{person}{Mengchen Liu}, \bibinfo{person}{Yang Liu},
  \bibinfo{person}{Gilsinia Lopez}, \bibinfo{person}{Chong Luo},
  \bibinfo{person}{Piyush Madan}, \bibinfo{person}{Vadim Mazalov},
  \bibinfo{person}{Arindam Mitra}, \bibinfo{person}{Ali Mousavi},
  \bibinfo{person}{Anh Nguyen}, \bibinfo{person}{Jing Pan},
  \bibinfo{person}{Daniel Perez-Becker}, \bibinfo{person}{Jacob Platin},
  \bibinfo{person}{Thomas Portet}, \bibinfo{person}{Kai Qiu},
  \bibinfo{person}{Bo Ren}, \bibinfo{person}{Liliang Ren},
  \bibinfo{person}{Sambuddha Roy}, \bibinfo{person}{Ning Shang},
  \bibinfo{person}{Yelong Shen}, \bibinfo{person}{Saksham Singhal},
  \bibinfo{person}{Subhojit Som}, \bibinfo{person}{Xia Song},
  \bibinfo{person}{Tetyana Sych}, \bibinfo{person}{Praneetha Vaddamanu},
  \bibinfo{person}{Shuohang Wang}, \bibinfo{person}{Yiming Wang},
  \bibinfo{person}{Zhenghao Wang}, \bibinfo{person}{Haibin Wu},
  \bibinfo{person}{Haoran Xu}, \bibinfo{person}{Weijian Xu},
  \bibinfo{person}{Yifan Yang}, \bibinfo{person}{Ziyi Yang},
  \bibinfo{person}{Donghan Yu}, \bibinfo{person}{Ishmam Zabir},
  \bibinfo{person}{Jianwen Zhang}, \bibinfo{person}{Li~Lyna Zhang},
  \bibinfo{person}{Yunan Zhang}, {and} \bibinfo{person}{Xiren Zhou}.}
  \bibinfo{year}{2025}\natexlab{}.
\newblock \bibinfo{title}{Phi-4-Mini Technical Report: Compact yet Powerful
  Multimodal Language Models via Mixture-of-LoRAs}.
\newblock
\newblock
\urldef\tempurl%
\url{https://doi.org/10.48550/arXiv.2503.01743}
\showDOI{\tempurl}
\showeprint[arxiv]{2503.01743}~[cs.CL]


\bibitem[\protect\citeauthoryear{{AGBonnet}}{{AGBonnet}}{2024}]%
        {hfclinicalnotes}
\bibfield{author}{\bibinfo{person}{{AGBonnet}}.}
  \bibinfo{year}{2024}\natexlab{}.
\newblock \bibinfo{title}{Augmented Clinical Notes}.
\newblock
  \bibinfo{howpublished}{\url{https://huggingface.co/datasets/AGBonnet/augmented-clinical-notes/tree/c1cb55e3fb2a08bef749c0de59500ef97ca582b6}}.
\newblock
\newblock
\shownote{Hugging Face dataset, revision c1cb55e; accessed 2026.}


\bibitem[\protect\citeauthoryear{Ansel, Yang, He, Gimelshein, Jain,
  Voznesensky, Bao, Bell, Berard, Burovski, Chauhan, Chourdia, Constable,
  Desmaison, DeVito, Ellison, Feng, Gong, Gschwind, Hirsh, Huang, Kalambarkar,
  Kirsch, Lazos, Lezcano, Liang, Liang, Lu, Luk, Maher, Pan, Puhrsch, Reso,
  Saroufim, Siraichi, Suk, Suo, Tillet, Wang, Wang, Wen, Zhang, Zhao, Zhou,
  Zou, Mathews, Chanan, Wu, and Chintala}{Ansel et~al\mbox{.}}{2024}]%
        {ansel2024pytorch2}
\bibfield{author}{\bibinfo{person}{Jason Ansel}, \bibinfo{person}{Edward Yang},
  \bibinfo{person}{Horace He}, \bibinfo{person}{Natalia Gimelshein},
  \bibinfo{person}{Animesh Jain}, \bibinfo{person}{Michael Voznesensky},
  \bibinfo{person}{Bin Bao}, \bibinfo{person}{Peter Bell},
  \bibinfo{person}{David Berard}, \bibinfo{person}{Evgeni Burovski},
  \bibinfo{person}{Geeta Chauhan}, \bibinfo{person}{Anjali Chourdia},
  \bibinfo{person}{Will Constable}, \bibinfo{person}{Alban Desmaison},
  \bibinfo{person}{Zachary DeVito}, \bibinfo{person}{Elias Ellison},
  \bibinfo{person}{Will Feng}, \bibinfo{person}{Jiong Gong},
  \bibinfo{person}{Michael Gschwind}, \bibinfo{person}{Brian Hirsh},
  \bibinfo{person}{Sherlock Huang}, \bibinfo{person}{Kshiteej Kalambarkar},
  \bibinfo{person}{Laurent Kirsch}, \bibinfo{person}{Michael Lazos},
  \bibinfo{person}{Mario Lezcano}, \bibinfo{person}{Yanbo Liang},
  \bibinfo{person}{Jason Liang}, \bibinfo{person}{Yinghai Lu},
  \bibinfo{person}{CK Luk}, \bibinfo{person}{Bert Maher},
  \bibinfo{person}{Yunjie Pan}, \bibinfo{person}{Christian Puhrsch},
  \bibinfo{person}{Matthias Reso}, \bibinfo{person}{Mark Saroufim},
  \bibinfo{person}{Marcos~Yukio Siraichi}, \bibinfo{person}{Helen Suk},
  \bibinfo{person}{Michael Suo}, \bibinfo{person}{Phil Tillet},
  \bibinfo{person}{Eikan Wang}, \bibinfo{person}{Xiaodong Wang},
  \bibinfo{person}{William Wen}, \bibinfo{person}{Shunting Zhang},
  \bibinfo{person}{Xu Zhao}, \bibinfo{person}{Keren Zhou},
  \bibinfo{person}{Richard Zou}, \bibinfo{person}{Ajit Mathews},
  \bibinfo{person}{Gregory Chanan}, \bibinfo{person}{Peng Wu}, {and}
  \bibinfo{person}{Soumith Chintala}.} \bibinfo{year}{2024}\natexlab{}.
\newblock \showarticletitle{{PyTorch} 2: Faster Machine Learning Through
  Dynamic {Python} Bytecode Transformation and Graph Compilation}. In
  \bibinfo{booktitle}{\emph{Proceedings of the 29th ACM International
  Conference on Architectural Support for Programming Languages and Operating
  Systems, Volume 2}} \emph{(\bibinfo{series}{ASPLOS '24})}.
  \bibinfo{publisher}{ACM}, \bibinfo{pages}{929--947}.
\newblock
\urldef\tempurl%
\url{https://doi.org/10.1145/3620665.3640366}
\showDOI{\tempurl}
\newblock
\shownote{Version used: 2.8.0.}


\bibitem[\protect\citeauthoryear{{Apache Doris}}{{Apache Doris}}{2026}]%
        {dorisLLMFunctions}
\bibfield{author}{\bibinfo{person}{{Apache Doris}}.}
  \bibinfo{year}{2026}\natexlab{}.
\newblock \bibinfo{title}{{LLM SQL} Functions}.
\newblock
  \bibinfo{howpublished}{\url{https://doris.apache.org/docs/dev/key-features/llm-sql-functions}}.
\newblock
\newblock
\shownote{Accessed 2026.}


\bibitem[\protect\citeauthoryear{Aramburú, Malpica, Abrougui, Aramoon,
  Auccapuclla, Brisson, Brobbel, Farrell, Garigipati, Hoozemans, Kamburugamuve,
  Nair, Ocsa, Peltenburg, Quesada~López, Sihag, Uyar, Vats, Wendt, Patel, and
  Aramburú}{Aramburú et~al\mbox{.}}{2025}]%
        {aramburu2025theseus}
\bibfield{author}{\bibinfo{person}{Felipe Aramburú}, \bibinfo{person}{William
  Malpica}, \bibinfo{person}{Kaouther Abrougui}, \bibinfo{person}{Amin
  Aramoon}, \bibinfo{person}{Romulo Auccapuclla}, \bibinfo{person}{Claude
  Brisson}, \bibinfo{person}{Matthijs Brobbel}, \bibinfo{person}{Colby
  Farrell}, \bibinfo{person}{Pradeep Garigipati}, \bibinfo{person}{Joost
  Hoozemans}, \bibinfo{person}{Supun Kamburugamuve}, \bibinfo{person}{Akhil
  Nair}, \bibinfo{person}{Alexander Ocsa}, \bibinfo{person}{Johan Peltenburg},
  \bibinfo{person}{Rubén Quesada~López}, \bibinfo{person}{Deepak Sihag},
  \bibinfo{person}{Ahmet Uyar}, \bibinfo{person}{Dhruv Vats},
  \bibinfo{person}{Michael Wendt}, \bibinfo{person}{Jignesh~M. Patel}, {and}
  \bibinfo{person}{Rodrigo Aramburú}.} \bibinfo{year}{2025}\natexlab{}.
\newblock \bibinfo{title}{Theseus: A Distributed and Scalable GPU-Accelerated
  Query Processing Platform Optimized for Efficient Data Movement}.
\newblock
\newblock
\urldef\tempurl%
\url{https://doi.org/10.48550/arXiv.2508.05029}
\showDOI{\tempurl}
\showeprint[arxiv]{2508.05029}~[cs.DC]


\bibitem[\protect\citeauthoryear{Asada, Fu, Gandhi, Gemawat, Zhang, He, Gupta,
  Nosakhare, Banda, Sen, and Interlandi}{Asada et~al\mbox{.}}{2022}]%
        {asada2022tea}
\bibfield{author}{\bibinfo{person}{Yuki Asada}, \bibinfo{person}{Victor Fu},
  \bibinfo{person}{Apurva Gandhi}, \bibinfo{person}{Advitya Gemawat},
  \bibinfo{person}{Lihao Zhang}, \bibinfo{person}{Dong He},
  \bibinfo{person}{Vivek Gupta}, \bibinfo{person}{Ehi Nosakhare},
  \bibinfo{person}{Dalitso Banda}, \bibinfo{person}{Rathijit Sen}, {and}
  \bibinfo{person}{Matteo Interlandi}.} \bibinfo{year}{2022}\natexlab{}.
\newblock \showarticletitle{Share the Tensor Tea: How Databases can Leverage
  the Machine Learning Ecosystem}.
\newblock \bibinfo{journal}{\emph{Proceedings of the VLDB Endowment}}
  \bibinfo{volume}{15}, \bibinfo{number}{12} (\bibinfo{year}{2022}),
  \bibinfo{pages}{3598--3601}.
\newblock
\urldef\tempurl%
\url{https://doi.org/10.14778/3554821.3554853}
\showDOI{\tempurl}


\bibitem[\protect\citeauthoryear{{BerriAI}}{{BerriAI}}{2026}]%
        {litellm}
\bibfield{author}{\bibinfo{person}{{BerriAI}}.}
  \bibinfo{year}{2026}\natexlab{}.
\newblock \bibinfo{title}{{LiteLLM}}.
\newblock \bibinfo{howpublished}{\url{https://github.com/BerriAI/litellm}}.
\newblock
\newblock
\shownote{Versions 1.106.2 (with LOTUS) and 1.75.9 (with ThalamusDB).}


\bibitem[\protect\citeauthoryear{{BlazingSQL}}{{BlazingSQL}}{2021}]%
        {blazingsql}
\bibfield{author}{\bibinfo{person}{{BlazingSQL}}.}
  \bibinfo{year}{2021}\natexlab{}.
\newblock \bibinfo{title}{{BlazingSQL}: A {GPU}-accelerated {SQL} engine}.
\newblock
  \bibinfo{howpublished}{\url{https://github.com/BlazingDB/blazingsql/tree/v21.08.00}}.
\newblock
\newblock
\shownote{Release 21.08.00; accessed 2026.}


\bibitem[\protect\citeauthoryear{Boeschen, Ziegler, and Binnig}{Boeschen
  et~al\mbox{.}}{2024}]%
        {boeschen24-golap}
\bibfield{author}{\bibinfo{person}{Nils Boeschen}, \bibinfo{person}{Tobias
  Ziegler}, {and} \bibinfo{person}{Carsten Binnig}.}
  \bibinfo{year}{2024}\natexlab{}.
\newblock \showarticletitle{{GOLAP}: A {GPU}-in-Data-Path Architecture for
  High-Speed {OLAP}}.
\newblock \bibinfo{journal}{\emph{Proc. ACM Manag. Data}} \bibinfo{volume}{2},
  \bibinfo{number}{6}, Article \bibinfo{articleno}{237} (\bibinfo{date}{Dec.}
  \bibinfo{year}{2024}), \bibinfo{numpages}{26}~pages.
\newblock
\urldef\tempurl%
\url{https://doi.org/10.1145/3698812}
\showDOI{\tempurl}


\bibitem[\protect\citeauthoryear{Cao, Sen, Interlandi, Arulraj, and Kim}{Cao
  et~al\mbox{.}}{2023}]%
        {cao2023gpudb}
\bibfield{author}{\bibinfo{person}{Jiashen Cao}, \bibinfo{person}{Rathijit
  Sen}, \bibinfo{person}{Matteo Interlandi}, \bibinfo{person}{Joy Arulraj},
  {and} \bibinfo{person}{Hyesoon Kim}.} \bibinfo{year}{2023}\natexlab{}.
\newblock \showarticletitle{GPU Database Systems Characterization and
  Optimization}.
\newblock \bibinfo{journal}{\emph{Proceedings of the VLDB Endowment}}
  \bibinfo{volume}{17}, \bibinfo{number}{3} (\bibinfo{year}{2023}),
  \bibinfo{pages}{441--454}.
\newblock
\urldef\tempurl%
\url{https://doi.org/10.14778/3632093.3632107}
\showDOI{\tempurl}


\bibitem[\protect\citeauthoryear{Chrysogelos, Karpathiotakis, Appuswamy, and
  Ailamaki}{Chrysogelos et~al\mbox{.}}{2019}]%
        {chrysogelos19-hetexchange}
\bibfield{author}{\bibinfo{person}{Periklis Chrysogelos},
  \bibinfo{person}{Manos Karpathiotakis}, \bibinfo{person}{Raja Appuswamy},
  {and} \bibinfo{person}{Anastasia Ailamaki}.} \bibinfo{year}{2019}\natexlab{}.
\newblock \showarticletitle{{HetExchange}: Encapsulating heterogeneous
  {CPU}-{GPU} parallelism in {JIT} compiled engines}.
\newblock \bibinfo{journal}{\emph{Proc. VLDB Endow.}} \bibinfo{volume}{12},
  \bibinfo{number}{5} (\bibinfo{year}{2019}), \bibinfo{pages}{544--556}.
\newblock
\urldef\tempurl%
\url{https://doi.org/10.14778/3303753.3303760}
\showDOI{\tempurl}


\bibitem[\protect\citeauthoryear{Chung, Desai, He, Xiao, Hottelier, Kom~Samo,
  Khadilkar, Chen, Idicula, {\"O}zcan, Halevy, and Papakonstantinou}{Chung
  et~al\mbox{.}}{2026}]%
        {chung2026proxy}
\bibfield{author}{\bibinfo{person}{Yeounoh Chung}, \bibinfo{person}{Rushabh
  Desai}, \bibinfo{person}{Jian He}, \bibinfo{person}{Yu Xiao},
  \bibinfo{person}{Thibaud Hottelier}, \bibinfo{person}{Yves-Laurent Kom~Samo},
  \bibinfo{person}{Pushkar Khadilkar}, \bibinfo{person}{Xianshun Chen},
  \bibinfo{person}{Sam Idicula}, \bibinfo{person}{Fatma {\"O}zcan},
  \bibinfo{person}{Alon Halevy}, {and} \bibinfo{person}{Yannis
  Papakonstantinou}.} \bibinfo{year}{2026}\natexlab{}.
\newblock \showarticletitle{100x Cost \& Latency Reduction: Performance
  Analysis of {AI} Query Approximation using Lightweight Proxy Models:
  [Experiments \& Analysis]}.
\newblock \bibinfo{journal}{\emph{Proc. ACM Manag. Data}} \bibinfo{volume}{4},
  \bibinfo{number}{3}, Article \bibinfo{articleno}{125} (\bibinfo{date}{June}
  \bibinfo{year}{2026}), \bibinfo{numpages}{23}~pages.
\newblock
\urldef\tempurl%
\url{https://doi.org/10.1145/3802002}
\showDOI{\tempurl}


\bibitem[\protect\citeauthoryear{Clark, Luong, Le, and Manning}{Clark
  et~al\mbox{.}}{2020}]%
        {clark2020electra}
\bibfield{author}{\bibinfo{person}{Kevin Clark}, \bibinfo{person}{Minh-Thang
  Luong}, \bibinfo{person}{Quoc~V. Le}, {and} \bibinfo{person}{Christopher~D.
  Manning}.} \bibinfo{year}{2020}\natexlab{}.
\newblock \showarticletitle{{ELECTRA}: Pre-training Text Encoders as
  Discriminators Rather Than Generators}. In
  \bibinfo{booktitle}{\emph{International Conference on Learning
  Representations (ICLR)}}.
\newblock


\bibitem[\protect\citeauthoryear{{cross-encoder}}{{cross-encoder}}{2025}]%
        {ckptnli}
\bibfield{author}{\bibinfo{person}{{cross-encoder}}.}
  \bibinfo{year}{2025}\natexlab{}.
\newblock \bibinfo{title}{{nli-deberta-v3-small}}.
\newblock
  \bibinfo{howpublished}{\url{https://huggingface.co/cross-encoder/nli-deberta-v3-small/tree/fa2804872c3b4bd748f38c0185cc85775361e735}}.
\newblock
\newblock
\shownote{Hugging Face model, revision fa28048.}


\bibitem[\protect\citeauthoryear{{cross-encoder}}{{cross-encoder}}{2026}]%
        {ckptmsmarco}
\bibfield{author}{\bibinfo{person}{{cross-encoder}}.}
  \bibinfo{year}{2026}\natexlab{}.
\newblock \bibinfo{title}{{ms-marco-MiniLM-L6-v2}}.
\newblock
  \bibinfo{howpublished}{\url{https://huggingface.co/cross-encoder/ms-marco-MiniLM-L6-v2/tree/233902d25c440f23af6f7d6e94d2946bac0bee0a}}.
\newblock
\newblock
\shownote{Hugging Face model, revision 233902d.}


\bibitem[\protect\citeauthoryear{Cui, Cheng, Curino, Sen, and Interlandi}{Cui
  et~al\mbox{.}}{2026}]%
        {cui2026tqpp}
\bibfield{author}{\bibinfo{person}{Wei Cui}, \bibinfo{person}{Peng Cheng},
  \bibinfo{person}{Carlo Curino}, \bibinfo{person}{Rathijit Sen}, {and}
  \bibinfo{person}{Matteo Interlandi}.} \bibinfo{year}{2026}\natexlab{}.
\newblock \showarticletitle{TQP++: Bridging ML Compilers and Analytical Query
  Processing on GPUs}.
\newblock \bibinfo{journal}{\emph{Proceedings of the VLDB Endowment}}
  \bibinfo{volume}{19}, \bibinfo{number}{12} (\bibinfo{year}{2026}),
  \bibinfo{pages}{4116--4129}.
\newblock
\urldef\tempurl%
\url{https://doi.org/10.14778/3827998.3828020}
\showDOI{\tempurl}


\bibitem[\protect\citeauthoryear{{DAIS Lab}}{{DAIS Lab}}{2026}]%
        {flockmtlcode}
\bibfield{author}{\bibinfo{person}{{DAIS Lab}}.}
  \bibinfo{year}{2026}\natexlab{}.
\newblock \bibinfo{title}{{FlockMTL} Source Code}.
\newblock
  \bibinfo{howpublished}{\url{https://github.com/dais-labo/flock/tree/832f351fd7776b69cb4498ff0f4870a47e89810b}}.
\newblock
\newblock
\shownote{Revision 832f351fd7776b69cb4498ff0f4870a47e89810b; accessed December
  1, 2026.}


\bibitem[\protect\citeauthoryear{{Databricks}}{{Databricks}}{2026}]%
        {databricksAIFunctions}
\bibfield{author}{\bibinfo{person}{{Databricks}}.}
  \bibinfo{year}{2026}\natexlab{}.
\newblock \bibinfo{title}{Transform Unstructured Data Using {AI} Functions}.
\newblock
  \bibinfo{howpublished}{\url{https://docs.databricks.com/aws/en/large-language-models/ai-functions}}.
\newblock
\newblock
\shownote{Accessed 2026.}


\bibitem[\protect\citeauthoryear{{deepset}}{{deepset}}{2024}]%
        {ckptqa}
\bibfield{author}{\bibinfo{person}{{deepset}}.}
  \bibinfo{year}{2024}\natexlab{}.
\newblock \bibinfo{title}{{deberta-v3-large-squad2}}.
\newblock
  \bibinfo{howpublished}{\url{https://huggingface.co/deepset/deberta-v3-large-squad2/tree/ff971b7ff7946434a93edc8271fa4de35eab29f7}}.
\newblock
\newblock
\shownote{Hugging Face model, revision ff971b7.}


\bibitem[\protect\citeauthoryear{Demszky, Movshovitz-Attias, Ko, Cowen, Nemade,
  and Ravi}{Demszky et~al\mbox{.}}{2020}]%
        {demszky2020goemotions}
\bibfield{author}{\bibinfo{person}{Dorottya Demszky}, \bibinfo{person}{Dana
  Movshovitz-Attias}, \bibinfo{person}{Jeongwoo Ko}, \bibinfo{person}{Alan
  Cowen}, \bibinfo{person}{Gaurav Nemade}, {and} \bibinfo{person}{Sujith
  Ravi}.} \bibinfo{year}{2020}\natexlab{}.
\newblock \showarticletitle{{G}o{E}motions: A Dataset of Fine-Grained
  Emotions}. In \bibinfo{booktitle}{\emph{Proceedings of the 58th Annual
  Meeting of the {A}ssociation for {C}omputational {L}inguistics}}.
  \bibinfo{publisher}{Association for Computational Linguistics},
  \bibinfo{pages}{4040--4054}.
\newblock
\urldef\tempurl%
\url{https://doi.org/10.18653/v1/2020.acl-main.372}
\showDOI{\tempurl}


\bibitem[\protect\citeauthoryear{{Descript}}{{Descript}}{2021}]%
        {ckptwav2clip}
\bibfield{author}{\bibinfo{person}{{Descript}}.}
  \bibinfo{year}{2021}\natexlab{}.
\newblock \bibinfo{title}{{Wav2CLIP} Model Weights ({Wav2CLIP.pt})}.
\newblock
  \bibinfo{howpublished}{\url{https://github.com/descriptinc/lyrebird-wav2clip/releases/tag/v0.1.0-alpha}}.
\newblock
\newblock
\shownote{Release v0.1.0-alpha, loaded by the wav2clip 0.1.0 Python package.}


\bibitem[\protect\citeauthoryear{Devlin, Chang, Lee, and Toutanova}{Devlin
  et~al\mbox{.}}{2019}]%
        {devlin2019bert}
\bibfield{author}{\bibinfo{person}{Jacob Devlin}, \bibinfo{person}{Ming-Wei
  Chang}, \bibinfo{person}{Kenton Lee}, {and} \bibinfo{person}{Kristina
  Toutanova}.} \bibinfo{year}{2019}\natexlab{}.
\newblock \showarticletitle{{BERT}: Pre-training of Deep Bidirectional
  Transformers for Language Understanding}. In
  \bibinfo{booktitle}{\emph{Proceedings of the 2019 Conference of the {N}orth
  {A}merican Chapter of the {A}ssociation for {C}omputational {L}inguistics:
  Human Language Technologies, Volume 1 (Long and Short Papers)}}.
  \bibinfo{publisher}{Association for Computational Linguistics},
  \bibinfo{pages}{4171--4186}.
\newblock
\urldef\tempurl%
\url{https://doi.org/10.18653/v1/N19-1423}
\showDOI{\tempurl}


\bibitem[\protect\citeauthoryear{{distilbert}}{{distilbert}}{2023}]%
        {ckptsst2}
\bibfield{author}{\bibinfo{person}{{distilbert}}.}
  \bibinfo{year}{2023}\natexlab{}.
\newblock \bibinfo{title}{{distilbert-base-uncased-finetuned-sst-2-english}}.
\newblock
  \bibinfo{howpublished}{\url{https://huggingface.co/distilbert/distilbert-base-uncased-finetuned-sst-2-english/tree/714eb0fa89d2f80546fda750413ed43d93601a13}}.
\newblock
\newblock
\shownote{Hugging Face model, revision 714eb0f.}


\bibitem[\protect\citeauthoryear{{DMLC}}{{DMLC}}{2023}]%
        {dlpack}
\bibfield{author}{\bibinfo{person}{{DMLC}}.} \bibinfo{year}{2023}\natexlab{}.
\newblock \bibinfo{title}{{DLPack}: Open In-Memory Tensor Structure}.
\newblock
  \bibinfo{howpublished}{\url{https://github.com/dmlc/dlpack/tree/v0.8}}.
\newblock
\newblock
\shownote{Version 0.8 (as used by PyTorch 2.8.0); accessed 2026.}


\bibitem[\protect\citeauthoryear{Dorbani, Yasser, Lin, and Mhedhbi}{Dorbani
  et~al\mbox{.}}{2025}]%
        {flockmtl2025}
\bibfield{author}{\bibinfo{person}{Anas Dorbani}, \bibinfo{person}{Sunny
  Yasser}, \bibinfo{person}{Jimmy Lin}, {and} \bibinfo{person}{Amine Mhedhbi}.}
  \bibinfo{year}{2025}\natexlab{}.
\newblock \showarticletitle{Beyond Quacking: Deep Integration of Language
  Models and {RAG} into {DuckDB}}.
\newblock \bibinfo{journal}{\emph{Proc. VLDB Endow.}} \bibinfo{volume}{18},
  \bibinfo{number}{12} (\bibinfo{year}{2025}), \bibinfo{pages}{5415--5418}.
\newblock
\urldef\tempurl%
\url{https://doi.org/10.14778/3750601.3750685}
\showDOI{\tempurl}


\bibitem[\protect\citeauthoryear{{EPIC Data Lab}}{{EPIC Data Lab}}{2026}]%
        {docetlcode}
\bibfield{author}{\bibinfo{person}{{EPIC Data Lab}}.}
  \bibinfo{year}{2026}\natexlab{}.
\newblock \bibinfo{title}{{DocETL} Source Code}.
\newblock
  \bibinfo{howpublished}{\url{https://github.com/ucbepic/docetl/tree/63c49b96f22290c4333d54e7caa6a02fb2607e66}}.
\newblock
\newblock
\shownote{Revision 63c49b96f22290c4333d54e7caa6a02fb2607e66; accessed December
  1, 2026.}


\bibitem[\protect\citeauthoryear{{Full Stack Data Lab}}{{Full Stack Data
  Lab}}{2026}]%
        {quailcode}
\bibfield{author}{\bibinfo{person}{{Full Stack Data Lab}}.}
  \bibinfo{year}{2026}\natexlab{}.
\newblock \bibinfo{title}{{Quail} Source Code}.
\newblock
  \bibinfo{howpublished}{\url{https://github.com/fsdatalab/quail/tree/e2cbb26e747c8a46ce718b0d72fb353a420ef56f}}.
\newblock
\newblock
\shownote{Revision e2cbb26e747c8a46ce718b0d72fb353a420ef56f; accessed December
  1, 2026.}


\bibitem[\protect\citeauthoryear{Gandhi, Asada, Fu, Gemawat, Zhang, Sen,
  Curino, Camacho-Rodr{\'\i}guez, and Interlandi}{Gandhi et~al\mbox{.}}{2023}]%
        {gandhi2023tdp}
\bibfield{author}{\bibinfo{person}{Apurva Gandhi}, \bibinfo{person}{Yuki
  Asada}, \bibinfo{person}{Victor Fu}, \bibinfo{person}{Advitya Gemawat},
  \bibinfo{person}{Lihao Zhang}, \bibinfo{person}{Rathijit Sen},
  \bibinfo{person}{Carlo Curino}, \bibinfo{person}{Jes{\'u}s
  Camacho-Rodr{\'\i}guez}, {and} \bibinfo{person}{Matteo Interlandi}.}
  \bibinfo{year}{2023}\natexlab{}.
\newblock \showarticletitle{The Tensor Data Platform: Towards an AI-centric
  Database System}. In \bibinfo{booktitle}{\emph{13th Conference on Innovative
  Data Systems Research (CIDR)}}.
\newblock


\bibitem[\protect\citeauthoryear{He, Lu, Yang, Fang, Govindaraju, Luo, and
  Sander}{He et~al\mbox{.}}{2009}]%
        {he2009coprocessing}
\bibfield{author}{\bibinfo{person}{Bingsheng He}, \bibinfo{person}{Mian Lu},
  \bibinfo{person}{Ke Yang}, \bibinfo{person}{Rui Fang},
  \bibinfo{person}{Naga~K. Govindaraju}, \bibinfo{person}{Qiong Luo}, {and}
  \bibinfo{person}{Pedro~V. Sander}.} \bibinfo{year}{2009}\natexlab{}.
\newblock \showarticletitle{Relational Query Coprocessing on Graphics
  Processors}.
\newblock \bibinfo{journal}{\emph{ACM Trans. Database Syst.}}
  \bibinfo{volume}{34}, \bibinfo{number}{4}, Article \bibinfo{articleno}{21}
  (\bibinfo{date}{Dec.} \bibinfo{year}{2009}), \bibinfo{numpages}{39}~pages.
\newblock
\urldef\tempurl%
\url{https://doi.org/10.1145/1620585.1620588}
\showDOI{\tempurl}


\bibitem[\protect\citeauthoryear{He, Nakandala, Banda, Sen, Saur, Park, Curino,
  Camacho-Rodr{\'\i}guez, Karanasos, and Interlandi}{He et~al\mbox{.}}{2022}]%
        {he2022tqp}
\bibfield{author}{\bibinfo{person}{Dong He}, \bibinfo{person}{Supun~C.
  Nakandala}, \bibinfo{person}{Dalitso Banda}, \bibinfo{person}{Rathijit Sen},
  \bibinfo{person}{Karla Saur}, \bibinfo{person}{Kwanghyun Park},
  \bibinfo{person}{Carlo Curino}, \bibinfo{person}{Jes{\'u}s
  Camacho-Rodr{\'\i}guez}, \bibinfo{person}{Konstantinos Karanasos}, {and}
  \bibinfo{person}{Matteo Interlandi}.} \bibinfo{year}{2022}\natexlab{}.
\newblock \showarticletitle{Query Processing on Tensor Computation Runtimes}.
\newblock \bibinfo{journal}{\emph{Proceedings of the VLDB Endowment}}
  \bibinfo{volume}{15}, \bibinfo{number}{11} (\bibinfo{year}{2022}),
  \bibinfo{pages}{2811--2825}.
\newblock
\urldef\tempurl%
\url{https://doi.org/10.14778/3551793.3551833}
\showDOI{\tempurl}


\bibitem[\protect\citeauthoryear{He and Sethi}{He and Sethi}{2025}]%
        {bigqueryAIFunctions}
\bibfield{author}{\bibinfo{person}{Jian He} {and} \bibinfo{person}{Vaibhav
  Sethi}.} \bibinfo{year}{2025}\natexlab{}.
\newblock \bibinfo{title}{Announcing {BigQuery}-managed {AI} Functions for
  Better {SQL}}.
\newblock
  \bibinfo{howpublished}{\url{https://cloud.google.com/blog/products/data-analytics/sql-reimagined-for-the-ai-era-with-bigquery-ai-functions}}.
\newblock
\newblock
\shownote{Accessed 2026.}


\bibitem[\protect\citeauthoryear{He, Gao, and Chen}{He et~al\mbox{.}}{2023}]%
        {he2023debertav3}
\bibfield{author}{\bibinfo{person}{Pengcheng He}, \bibinfo{person}{Jianfeng
  Gao}, {and} \bibinfo{person}{Weizhu Chen}.} \bibinfo{year}{2023}\natexlab{}.
\newblock \showarticletitle{{DeBERTaV3}: Improving {DeBERTa} using
  {ELECTRA}-Style Pre-Training with Gradient-Disentangled Embedding Sharing}.
  In \bibinfo{booktitle}{\emph{International Conference on Learning
  Representations (ICLR)}}.
\newblock


\bibitem[\protect\citeauthoryear{{HEAVY.AI}}{{HEAVY.AI}}{2026}]%
        {heavydb}
\bibfield{author}{\bibinfo{person}{{HEAVY.AI}}.}
  \bibinfo{year}{2026}\natexlab{}.
\newblock \bibinfo{title}{{HeavyDB} (formerly {MapD} Core or {OmniSciDB})}.
\newblock
  \bibinfo{howpublished}{\url{https://github.com/heavyai/heavydb/tree/v10.0.0}}.
\newblock
\newblock
\shownote{Release 10.0.0; accessed 2026.}


\bibitem[\protect\citeauthoryear{Heimel, Saecker, Pirk, Manegold, and
  Markl}{Heimel et~al\mbox{.}}{2013}]%
        {heimel2013ocelot}
\bibfield{author}{\bibinfo{person}{Max Heimel}, \bibinfo{person}{Michael
  Saecker}, \bibinfo{person}{Holger Pirk}, \bibinfo{person}{Stefan Manegold},
  {and} \bibinfo{person}{Volker Markl}.} \bibinfo{year}{2013}\natexlab{}.
\newblock \showarticletitle{Hardware-Oblivious Parallelism for In-Memory
  Column-Stores}.
\newblock \bibinfo{journal}{\emph{Proceedings of the VLDB Endowment}}
  \bibinfo{volume}{6}, \bibinfo{number}{9} (\bibinfo{year}{2013}),
  \bibinfo{pages}{709--720}.
\newblock
\urldef\tempurl%
\url{https://doi.org/10.14778/2536360.2536370}
\showDOI{\tempurl}


\bibitem[\protect\citeauthoryear{{hhy212}}{{hhy212}}{2021}]%
        {ckptmrpc}
\bibfield{author}{\bibinfo{person}{{hhy212}}.} \bibinfo{year}{2021}\natexlab{}.
\newblock \bibinfo{title}{{electra-base-qqp}}.
\newblock
  \bibinfo{howpublished}{\url{https://huggingface.co/hhy212/electra-base-qqp/tree/a997e9e1e78ef857a4ea9f345341a0a0e7eabbae}}.
\newblock
\newblock
\shownote{Hugging Face model, revision a997e9e.}


\bibitem[\protect\citeauthoryear{Hong, Kim, Lee, Moon, Bhowmick, and Han}{Hong
  et~al\mbox{.}}{2024}]%
        {hong25-themis}
\bibfield{author}{\bibinfo{person}{Kijae Hong}, \bibinfo{person}{Kyoungmin
  Kim}, \bibinfo{person}{Young-Koo Lee}, \bibinfo{person}{Yang-Sae Moon},
  \bibinfo{person}{Sourav~S Bhowmick}, {and} \bibinfo{person}{Wook-Shin Han}.}
  \bibinfo{year}{2024}\natexlab{}.
\newblock \showarticletitle{{Themis}: A {GPU}-Accelerated Relational Query
  Execution Engine}.
\newblock \bibinfo{journal}{\emph{Proc. VLDB Endow.}} \bibinfo{volume}{18},
  \bibinfo{number}{2} (\bibinfo{date}{Oct.} \bibinfo{year}{2024}),
  \bibinfo{pages}{426--438}.
\newblock
\urldef\tempurl%
\url{https://doi.org/10.14778/3705829.3705856}
\showDOI{\tempurl}


\bibitem[\protect\citeauthoryear{Hu, Li, and Tseng}{Hu et~al\mbox{.}}{2022}]%
        {tcudb}
\bibfield{author}{\bibinfo{person}{Yu-Ching Hu}, \bibinfo{person}{Yuliang Li},
  {and} \bibinfo{person}{Hung-Wei Tseng}.} \bibinfo{year}{2022}\natexlab{}.
\newblock \showarticletitle{{TCUDB}: Accelerating Database with Tensor
  Processors}. In \bibinfo{booktitle}{\emph{Proceedings of the 2022
  International Conference on Management of Data}}
  \emph{(\bibinfo{series}{SIGMOD '22})}. \bibinfo{publisher}{ACM},
  \bibinfo{pages}{1360--1374}.
\newblock
\urldef\tempurl%
\url{https://doi.org/10.1145/3514221.3517869}
\showDOI{\tempurl}


\bibitem[\protect\citeauthoryear{Huang, Sakowski, Lehnert, Cui, Curino,
  Interlandi, Dumitru, and Sen}{Huang et~al\mbox{.}}{2025}]%
        {huang2026compressed}
\bibfield{author}{\bibinfo{person}{Zezhou Huang}, \bibinfo{person}{Krystian
  Sakowski}, \bibinfo{person}{Hans Lehnert}, \bibinfo{person}{Wei Cui},
  \bibinfo{person}{Carlo Curino}, \bibinfo{person}{Matteo Interlandi},
  \bibinfo{person}{Marius Dumitru}, {and} \bibinfo{person}{Rathijit Sen}.}
  \bibinfo{year}{2025}\natexlab{}.
\newblock \showarticletitle{GPU Acceleration of SQL Analytics on Compressed
  Data}.
\newblock \bibinfo{journal}{\emph{Proceedings of the VLDB Endowment}}
  \bibinfo{volume}{19}, \bibinfo{number}{3} (\bibinfo{year}{2025}),
  \bibinfo{pages}{320--333}.
\newblock
\urldef\tempurl%
\url{https://doi.org/10.14778/3778092.3778095}
\showDOI{\tempurl}


\bibitem[\protect\citeauthoryear{Interlandi, Bruno, Haynes, Curino, Sen, Li,
  Rajan, Ding, Maas, Cui, Gaffney, Hong, Kroth, Rajendra, Cheng, Chaudhuri,
  Gehrke, Ramakrishnan, Zhou, Al-Ghosien, Peeper, Dumitru, Cunningham,
  Bocksrocker, Sundar, Boskovic, Kwon, Zivanovic, Shi, Sakowski, Lamtsov,
  Aguilar~Saborit, Srinivasan, Kapil, Putnam, Kambapu, Konduri, Landy, Moore,
  Pitman, Oks, Gosalia, Kandimalla, Pelton, Crivat, Galindo-Legaria, Kulkarni,
  Camacho~Rodriguez, Babin, Lehnert~Marino, Konev, Arroyo, Penaranda, Datar,
  Borup~Petersen, Simmons, Poonian, Danda, Rydberg, Calvo, Bajaj, Sumanth
  Kammal~Shetty, Bhat, and Iracheta}{Interlandi et~al\mbox{.}}{2026}]%
        {interlandi2026coddspeed}
\bibfield{author}{\bibinfo{person}{Matteo Interlandi}, \bibinfo{person}{Nicolas
  Bruno}, \bibinfo{person}{Brandon Haynes}, \bibinfo{person}{Carlo Curino},
  \bibinfo{person}{Rathijit Sen}, \bibinfo{person}{Yinan Li},
  \bibinfo{person}{Kaushik Rajan}, \bibinfo{person}{Bailu Ding},
  \bibinfo{person}{Lukas~M. Maas}, \bibinfo{person}{Wei Cui},
  \bibinfo{person}{Kevin Gaffney}, \bibinfo{person}{Mingsheng Hong},
  \bibinfo{person}{Brian Kroth}, \bibinfo{person}{Sampath Rajendra},
  \bibinfo{person}{Peng Cheng}, \bibinfo{person}{Surajit Chaudhuri},
  \bibinfo{person}{Johannes Gehrke}, \bibinfo{person}{Raghu Ramakrishnan},
  \bibinfo{person}{Lidong Zhou}, \bibinfo{person}{Momin Al-Ghosien},
  \bibinfo{person}{Craig Peeper}, \bibinfo{person}{Marius Dumitru},
  \bibinfo{person}{Conor Cunningham}, \bibinfo{person}{Kevin Bocksrocker},
  \bibinfo{person}{Prasanna Sundar}, \bibinfo{person}{Ron Boskovic},
  \bibinfo{person}{YongChul Kwon}, \bibinfo{person}{Marko Zivanovic},
  \bibinfo{person}{Runbin Shi}, \bibinfo{person}{Krystian Sakowski},
  \bibinfo{person}{Denis Lamtsov}, \bibinfo{person}{Josep Aguilar~Saborit},
  \bibinfo{person}{Krish Srinivasan}, \bibinfo{person}{Adarsh Kapil},
  \bibinfo{person}{Andrew Putnam}, \bibinfo{person}{Anudeep Kambapu},
  \bibinfo{person}{Aparna Konduri}, \bibinfo{person}{Aaron Landy},
  \bibinfo{person}{Aaron Moore}, \bibinfo{person}{Aaron Pitman},
  \bibinfo{person}{Artem Oks}, \bibinfo{person}{Ashit Gosalia},
  \bibinfo{person}{Babu Kandimalla}, \bibinfo{person}{Blake Pelton},
  \bibinfo{person}{Bogdan Crivat}, \bibinfo{person}{Cesar Galindo-Legaria},
  \bibinfo{person}{Chidamber Kulkarni}, \bibinfo{person}{Jesus
  Camacho~Rodriguez}, \bibinfo{person}{Evgeny Babin}, \bibinfo{person}{Hans
  Lehnert~Marino}, \bibinfo{person}{Igor Konev}, \bibinfo{person}{Israel
  Arroyo}, \bibinfo{person}{Luis Penaranda}, \bibinfo{person}{Mandar Datar},
  \bibinfo{person}{Morten Borup~Petersen}, \bibinfo{person}{Nicholas Simmons},
  \bibinfo{person}{Parminder Poonian}, \bibinfo{person}{Pravija Danda},
  \bibinfo{person}{Rob Rydberg}, \bibinfo{person}{Esteban Calvo},
  \bibinfo{person}{Ronak Bajaj}, \bibinfo{person}{Sai Sumanth Kammal~Shetty},
  \bibinfo{person}{Sharanya Bhat}, {and} \bibinfo{person}{Zach Iracheta}.}
  \bibinfo{year}{2026}\natexlab{}.
\newblock \showarticletitle{CoddSpeed: Hardware Accelerated Query Processing in
  Microsoft Fabric}. In \bibinfo{booktitle}{\emph{Companion of the
  International Conference on Management of Data}}
  \emph{(\bibinfo{series}{SIGMOD Companion '26})}. \bibinfo{publisher}{ACM},
  \bibinfo{pages}{359--372}.
\newblock
\urldef\tempurl%
\url{https://doi.org/10.1145/3788853.3803077}
\showDOI{\tempurl}


\bibitem[\protect\citeauthoryear{Jo and Trummer}{Jo and Trummer}{2024}]%
        {thalamusdb2024}
\bibfield{author}{\bibinfo{person}{Saehan Jo} {and} \bibinfo{person}{Immanuel
  Trummer}.} \bibinfo{year}{2024}\natexlab{}.
\newblock \showarticletitle{{ThalamusDB}: Approximate Query Processing on
  Multi-Modal Data}.
\newblock \bibinfo{journal}{\emph{Proc. ACM Manag. Data}} \bibinfo{volume}{2},
  \bibinfo{number}{3}, Article \bibinfo{articleno}{186} (\bibinfo{date}{June}
  \bibinfo{year}{2024}), \bibinfo{numpages}{26}~pages.
\newblock
\urldef\tempurl%
\url{https://doi.org/10.1145/3654989}
\showDOI{\tempurl}


\bibitem[\protect\citeauthoryear{Jo and Trummer}{Jo and Trummer}{2025}]%
        {thalamusdbcode}
\bibfield{author}{\bibinfo{person}{Saehan Jo} {and} \bibinfo{person}{Immanuel
  Trummer}.} \bibinfo{year}{2025}\natexlab{}.
\newblock \bibinfo{title}{{ThalamusDB} Source Code}.
\newblock
  \bibinfo{howpublished}{\url{https://github.com/itrummer/thalamusdb/tree/9e0e2f08959691133627cb922d534941d7098b32}}.
\newblock
\newblock
\shownote{Release 0.1.15, revision 9e0e2f08959691133627cb922d534941d7098b32;
  accessed October 21, 2026.}


\bibitem[\protect\citeauthoryear{Kabi{\'c}, Chandran, and Alonso}{Kabi{\'c}
  et~al\mbox{.}}{2025}]%
        {kabic25-maximus}
\bibfield{author}{\bibinfo{person}{Marko Kabi{\'c}}, \bibinfo{person}{Shriram
  Chandran}, {and} \bibinfo{person}{Gustavo Alonso}.}
  \bibinfo{year}{2025}\natexlab{}.
\newblock \showarticletitle{{Maximus}: A Modular Accelerated Query Engine for
  Data Analytics on Heterogeneous Systems}.
\newblock \bibinfo{journal}{\emph{Proc. ACM Manag. Data}} \bibinfo{volume}{3},
  \bibinfo{number}{3}, Article \bibinfo{articleno}{187} (\bibinfo{date}{June}
  \bibinfo{year}{2025}), \bibinfo{numpages}{25}~pages.
\newblock
\urldef\tempurl%
\url{https://doi.org/10.1145/3725324}
\showDOI{\tempurl}


\bibitem[\protect\citeauthoryear{Kaplan, McCandlish, Henighan, Brown, Chess,
  Child, Gray, Radford, Wu, and Amodei}{Kaplan et~al\mbox{.}}{2020}]%
        {kaplan2020scaling}
\bibfield{author}{\bibinfo{person}{Jared Kaplan}, \bibinfo{person}{Sam
  McCandlish}, \bibinfo{person}{Tom Henighan}, \bibinfo{person}{Tom~B. Brown},
  \bibinfo{person}{Benjamin Chess}, \bibinfo{person}{Rewon Child},
  \bibinfo{person}{Scott Gray}, \bibinfo{person}{Alec Radford},
  \bibinfo{person}{Jeffrey Wu}, {and} \bibinfo{person}{Dario Amodei}.}
  \bibinfo{year}{2020}\natexlab{}.
\newblock \showarticletitle{Scaling Laws for Neural Language Models}.
\newblock \bibinfo{journal}{\emph{arXiv preprint arXiv:2001.08361}}
  (\bibinfo{year}{2020}).
\newblock


\bibitem[\protect\citeauthoryear{{Kinetica}}{{Kinetica}}{2025}]%
        {kinetica}
\bibfield{author}{\bibinfo{person}{{Kinetica}}.}
  \bibinfo{year}{2025}\natexlab{}.
\newblock \bibinfo{title}{{Kinetica}: The real-time analytics database}.
\newblock \bibinfo{howpublished}{\url{https://www.kinetica.com/}}.
\newblock
\newblock
\shownote{Version 7.2.3 (release notes:
  \url{https://docs.kinetica.com/content/release/7_2}); accessed 2026.}


\bibitem[\protect\citeauthoryear{Kudo and Richardson}{Kudo and
  Richardson}{2018}]%
        {kudo2018sentencepiece}
\bibfield{author}{\bibinfo{person}{Taku Kudo} {and} \bibinfo{person}{John
  Richardson}.} \bibinfo{year}{2018}\natexlab{}.
\newblock \showarticletitle{{SentencePiece}: A Simple and Language Independent
  Subword Tokenizer and Detokenizer for Neural Text Processing}. In
  \bibinfo{booktitle}{\emph{Proceedings of the 2018 Conference on Empirical
  Methods in Natural Language Processing: System Demonstrations}}.
  \bibinfo{publisher}{Association for Computational Linguistics},
  \bibinfo{pages}{66--71}.
\newblock
\urldef\tempurl%
\url{https://doi.org/10.18653/v1/D18-2012}
\showDOI{\tempurl}


\bibitem[\protect\citeauthoryear{Kwon, Li, Zhuang, Sheng, Zheng, Yu, Gonzalez,
  Zhang, and Stoica}{Kwon et~al\mbox{.}}{2023}]%
        {kwon2023vllm}
\bibfield{author}{\bibinfo{person}{Woosuk Kwon}, \bibinfo{person}{Zhuohan Li},
  \bibinfo{person}{Siyuan Zhuang}, \bibinfo{person}{Ying Sheng},
  \bibinfo{person}{Lianmin Zheng}, \bibinfo{person}{Cody~Hao Yu},
  \bibinfo{person}{Joseph~E. Gonzalez}, \bibinfo{person}{Hao Zhang}, {and}
  \bibinfo{person}{Ion Stoica}.} \bibinfo{year}{2023}\natexlab{}.
\newblock \showarticletitle{Efficient Memory Management for Large Language
  Model Serving with {PagedAttention}}. In
  \bibinfo{booktitle}{\emph{Proceedings of the 29th Symposium on Operating
  Systems Principles}} \emph{(\bibinfo{series}{SOSP '23})}.
  \bibinfo{publisher}{ACM}, \bibinfo{pages}{611--626}.
\newblock
\urldef\tempurl%
\url{https://doi.org/10.1145/3600006.3613165}
\showDOI{\tempurl}
\newblock
\shownote{Version used: 0.23.0.}


\bibitem[\protect\citeauthoryear{{LAION}}{{LAION}}{2023}]%
        {ckptclap}
\bibfield{author}{\bibinfo{person}{{LAION}}.} \bibinfo{year}{2023}\natexlab{}.
\newblock \bibinfo{title}{{clap-htsat-unfused}}.
\newblock
  \bibinfo{howpublished}{\url{https://huggingface.co/laion/clap-htsat-unfused/tree/8fa0f1c6d0433df6e97c127f64b2a1d6c0dcda8a}}.
\newblock
\newblock
\shownote{Hugging Face model, revision 8fa0f1c.}


\bibitem[\protect\citeauthoryear{Lamb, Shen, Heres, Chakraborty, Kabak, Hsieh,
  and Sun}{Lamb et~al\mbox{.}}{2024}]%
        {lamb2024datafusion}
\bibfield{author}{\bibinfo{person}{Andrew Lamb}, \bibinfo{person}{Yijie Shen},
  \bibinfo{person}{Dani{\"e}l Heres}, \bibinfo{person}{Jayjeet Chakraborty},
  \bibinfo{person}{Mehmet~Ozan Kabak}, \bibinfo{person}{Liang-Chi Hsieh}, {and}
  \bibinfo{person}{Chao Sun}.} \bibinfo{year}{2024}\natexlab{}.
\newblock \showarticletitle{Apache Arrow {DataFusion}: A Fast, Embeddable,
  Modular Analytic Query Engine}. In \bibinfo{booktitle}{\emph{Companion of the
  2024 International Conference on Management of Data}}
  \emph{(\bibinfo{series}{SIGMOD '24})}. \bibinfo{publisher}{ACM},
  \bibinfo{pages}{5--17}.
\newblock
\urldef\tempurl%
\url{https://doi.org/10.1145/3626246.3653368}
\showDOI{\tempurl}


\bibitem[\protect\citeauthoryear{Lao, Zimmerer, Ovcharenko, Cong, Russo,
  Vitagliano, Cochez, {\"O}zcan, Gupta, Hottelier, Jagadish, Kissel, Schelter,
  Kipf, and Trummer}{Lao et~al\mbox{.}}{2026}]%
        {lao2026sembench}
\bibfield{author}{\bibinfo{person}{Jiale Lao}, \bibinfo{person}{Andreas
  Zimmerer}, \bibinfo{person}{Olga Ovcharenko}, \bibinfo{person}{Tianji Cong},
  \bibinfo{person}{Matthew Russo}, \bibinfo{person}{Gerardo Vitagliano},
  \bibinfo{person}{Michael Cochez}, \bibinfo{person}{Fatma {\"O}zcan},
  \bibinfo{person}{Gautam Gupta}, \bibinfo{person}{Thibaud Hottelier},
  \bibinfo{person}{H.~V. Jagadish}, \bibinfo{person}{Kris Kissel},
  \bibinfo{person}{Sebastian Schelter}, \bibinfo{person}{Andreas Kipf}, {and}
  \bibinfo{person}{Immanuel Trummer}.} \bibinfo{year}{2026}\natexlab{}.
\newblock \showarticletitle{SemBench: A Benchmark for Semantic Query Processing
  Engines}.
\newblock \bibinfo{journal}{\emph{Proceedings of the VLDB Endowment}}
  \bibinfo{volume}{19}, \bibinfo{number}{8} (\bibinfo{year}{2026}),
  \bibinfo{pages}{1754--1767}.
\newblock
\urldef\tempurl%
\url{https://doi.org/10.14778/3811243.3811249}
\showDOI{\tempurl}


\bibitem[\protect\citeauthoryear{Lewallen}{Lewallen}{2024}]%
        {lewallen2024aifunctions}
\bibfield{author}{\bibinfo{person}{Jeremy Lewallen}.}
  \bibinfo{year}{2024}\natexlab{}.
\newblock \bibinfo{title}{{AI} Functions: Using {AI} in {SQL}}.
\newblock
  \bibinfo{howpublished}{\url{https://www.youtube.com/watch?v=RAbjvoGXK-I}}.
\newblock
\newblock
\shownote{Talk, Databricks. Accessed 2026.}


\bibitem[\protect\citeauthoryear{Li, Tseng, Lin, Papakonstantinou, and
  Swanson}{Li et~al\mbox{.}}{2016}]%
        {li:hippogriffdb:vldb:2016}
\bibfield{author}{\bibinfo{person}{Jing Li}, \bibinfo{person}{Hung-Wei Tseng},
  \bibinfo{person}{Chunbin Lin}, \bibinfo{person}{Yannis Papakonstantinou},
  {and} \bibinfo{person}{Steven Swanson}.} \bibinfo{year}{2016}\natexlab{}.
\newblock \showarticletitle{{HippogriffDB}: Balancing {I/O} and {GPU} Bandwidth
  in Big Data Analytics}.
\newblock \bibinfo{journal}{\emph{Proc. VLDB Endow.}} \bibinfo{volume}{9},
  \bibinfo{number}{14} (\bibinfo{date}{Oct.} \bibinfo{year}{2016}),
  \bibinfo{pages}{1647--1658}.
\newblock
\urldef\tempurl%
\url{https://doi.org/10.14778/3007328.3007331}
\showDOI{\tempurl}


\bibitem[\protect\citeauthoryear{Liskowski, Han, Aggarwal, Chen, Jiang, Jindal,
  Li, Lin, Schmaus, Tayade, Zhao, Datta, Wiegand, and Tsirogiannis}{Liskowski
  et~al\mbox{.}}{2026}]%
        {liskowski2026cortex}
\bibfield{author}{\bibinfo{person}{Pawe{\l} Liskowski},
  \bibinfo{person}{Benjamin Han}, \bibinfo{person}{Paritosh Aggarwal},
  \bibinfo{person}{Bowei Chen}, \bibinfo{person}{Boxin Jiang},
  \bibinfo{person}{Nitish Jindal}, \bibinfo{person}{Zihan Li},
  \bibinfo{person}{Aaron Lin}, \bibinfo{person}{Kyle Schmaus},
  \bibinfo{person}{Jay Tayade}, \bibinfo{person}{Weicheng Zhao},
  \bibinfo{person}{Anupam Datta}, \bibinfo{person}{Nathan Wiegand}, {and}
  \bibinfo{person}{Dimitris Tsirogiannis}.} \bibinfo{year}{2026}\natexlab{}.
\newblock \showarticletitle{Cortex AISQL: A Production SQL Engine for
  Unstructured Data}. In \bibinfo{booktitle}{\emph{Companion of the
  International Conference on Management of Data}}
  \emph{(\bibinfo{series}{SIGMOD Companion '26})}. \bibinfo{publisher}{ACM},
  \bibinfo{pages}{400--412}.
\newblock
\urldef\tempurl%
\url{https://doi.org/10.1145/3788853.3803093}
\showDOI{\tempurl}


\bibitem[\protect\citeauthoryear{Liu, Russo, Cafarella, Cao, Chen, Chen,
  Franklin, Kraska, Madden, Shahout, and Vitagliano}{Liu et~al\mbox{.}}{2025}]%
        {palimpzest2024}
\bibfield{author}{\bibinfo{person}{Chunwei Liu}, \bibinfo{person}{Matthew
  Russo}, \bibinfo{person}{Michael Cafarella}, \bibinfo{person}{Lei Cao},
  \bibinfo{person}{Peter~Baile Chen}, \bibinfo{person}{Zui Chen},
  \bibinfo{person}{Michael Franklin}, \bibinfo{person}{Tim Kraska},
  \bibinfo{person}{Samuel Madden}, \bibinfo{person}{Rana Shahout}, {and}
  \bibinfo{person}{Gerardo Vitagliano}.} \bibinfo{year}{2025}\natexlab{}.
\newblock \showarticletitle{Palimpzest: Optimizing {AI}-Powered Analytics with
  Declarative Query Processing}. In \bibinfo{booktitle}{\emph{15th Annual
  Conference on Innovative Data Systems Research}} \emph{(\bibinfo{series}{CIDR
  '25})}.
\newblock


\bibitem[\protect\citeauthoryear{Liu, Ott, Goyal, Du, Joshi, Chen, Levy, Lewis,
  Zettlemoyer, and Stoyanov}{Liu et~al\mbox{.}}{2019}]%
        {liu2019roberta}
\bibfield{author}{\bibinfo{person}{Yinhan Liu}, \bibinfo{person}{Myle Ott},
  \bibinfo{person}{Naman Goyal}, \bibinfo{person}{Jingfei Du},
  \bibinfo{person}{Mandar Joshi}, \bibinfo{person}{Danqi Chen},
  \bibinfo{person}{Omer Levy}, \bibinfo{person}{Mike Lewis},
  \bibinfo{person}{Luke Zettlemoyer}, {and} \bibinfo{person}{Veselin
  Stoyanov}.} \bibinfo{year}{2019}\natexlab{}.
\newblock \bibinfo{title}{RoBERTa: A Robustly Optimized BERT Pretraining
  Approach}.
\newblock
\newblock
\urldef\tempurl%
\url{https://doi.org/10.48550/arXiv.1907.11692}
\showDOI{\tempurl}
\showeprint[arxiv]{1907.11692}~[cs.CL]


\bibitem[\protect\citeauthoryear{{LOTUS Project}}{{LOTUS Project}}{2026}]%
        {lotuscode2025}
\bibfield{author}{\bibinfo{person}{{LOTUS Project}}.}
  \bibinfo{year}{2026}\natexlab{}.
\newblock \bibinfo{title}{{LOTUS} Source Code}.
\newblock
  \bibinfo{howpublished}{\url{https://github.com/lotus-data/lotus/tree/136ae4f4a344a2f75d89f811e516dfcb0de30e46}}.
\newblock
\newblock
\shownote{Release 1.2.4, revision 136ae4f4a344a2f75d89f811e516dfcb0de30e46;
  accessed October 21, 2026.}


\bibitem[\protect\citeauthoryear{Luo, Boeschen, El-Hindi, and Binnig}{Luo
  et~al\mbox{.}}{2026}]%
        {luo2026pystachio}
\bibfield{author}{\bibinfo{person}{Jigao Luo}, \bibinfo{person}{Nils Boeschen},
  \bibinfo{person}{Muhammad El-Hindi}, {and} \bibinfo{person}{Carsten Binnig}.}
  \bibinfo{year}{2026}\natexlab{}.
\newblock \showarticletitle{{PystachIO}: Efficient Distributed {GPU} Query
  Processing with {PyTorch} over Fast Networks \& Fast Storage}.
\newblock \bibinfo{journal}{\emph{Proceedings of the VLDB Endowment}}
  \bibinfo{volume}{19}, \bibinfo{number}{9} (\bibinfo{year}{2026}),
  \bibinfo{pages}{2494--2507}.
\newblock
\urldef\tempurl%
\url{https://doi.org/10.14778/3819518.3819566}
\showDOI{\tempurl}


\bibitem[\protect\citeauthoryear{Lutz, Allen, Atal, Rosenfeld, and
  Schmidt}{Lutz et~al\mbox{.}}{2026}]%
        {nvidia_gqe}
\bibfield{author}{\bibinfo{person}{Clemens Lutz}, \bibinfo{person}{Tyler
  Allen}, \bibinfo{person}{Miloni Atal}, \bibinfo{person}{Viktor Rosenfeld},
  {and} \bibinfo{person}{Eric Schmidt}.} \bibinfo{year}{2026}\natexlab{}.
\newblock \bibinfo{title}{Designing GPU-Accelerated Query Engines with NVIDIA
  GQE}.
\newblock
  \bibinfo{howpublished}{\url{https://developer.nvidia.com/blog/designing-gpu-accelerated-query-engines-with-nvidia-gqe/}}.
\newblock
\newblock
\shownote{GPU Query Engine (GQE); source code:
  \url{https://github.com/rapidsai/gqe/tree/50facc46fb99ecf4a955697e78803707335814b3}
  (revision 50facc4; accessed 2026).}


\bibitem[\protect\citeauthoryear{Mao}{Mao}{2026}]%
        {sqlglot}
\bibfield{author}{\bibinfo{person}{Toby Mao}.} \bibinfo{year}{2026}\natexlab{}.
\newblock \bibinfo{title}{{SQLGlot}: {Python} {SQL} Parser and Transpiler}.
\newblock
  \bibinfo{howpublished}{\url{https://github.com/tobymao/sqlglot/tree/v30.18.0}}.
\newblock
\newblock
\shownote{Version 30.18.0; accessed 2026.}


\bibitem[\protect\citeauthoryear{McKinney}{McKinney}{2010}]%
        {mckinney2010pandas}
\bibfield{author}{\bibinfo{person}{Wes McKinney}.}
  \bibinfo{year}{2010}\natexlab{}.
\newblock \showarticletitle{Data Structures for Statistical Computing in
  {Python}}. In \bibinfo{booktitle}{\emph{Proceedings of the 9th Python in
  Science Conference (SciPy)}}. \bibinfo{pages}{56--61}.
\newblock


\bibitem[\protect\citeauthoryear{{Microsoft}}{{Microsoft}}{2025a}]%
        {ckptbiomedclip}
\bibfield{author}{\bibinfo{person}{{Microsoft}}.}
  \bibinfo{year}{2025}\natexlab{a}.
\newblock
  \bibinfo{title}{{BiomedCLIP-PubMedBERT\_256-vit\_base\_patch16\_224}}.
\newblock
  \bibinfo{howpublished}{\url{https://huggingface.co/microsoft/BiomedCLIP-PubMedBERT_256-vit_base_patch16_224/tree/9f341de24bfb00180f1b847274256e9b65a3a32e}}.
\newblock
\newblock
\shownote{Hugging Face model, revision 9f341de.}


\bibitem[\protect\citeauthoryear{{Microsoft}}{{Microsoft}}{2025b}]%
        {ckptphi4mm}
\bibfield{author}{\bibinfo{person}{{Microsoft}}.}
  \bibinfo{year}{2025}\natexlab{b}.
\newblock \bibinfo{title}{{Phi-4-multimodal-instruct}}.
\newblock
  \bibinfo{howpublished}{\url{https://huggingface.co/microsoft/Phi-4-multimodal-instruct/tree/93f923e1a7727d1c4f446756212d9d3e8fcc5d81}}.
\newblock
\newblock
\shownote{Hugging Face model, revision 93f923e.}


\bibitem[\protect\citeauthoryear{{Microsoft}}{{Microsoft}}{2026a}]%
        {tsqlAIFunctions}
\bibfield{author}{\bibinfo{person}{{Microsoft}}.}
  \bibinfo{year}{2026}\natexlab{a}.
\newblock \bibinfo{title}{{AI} Functions ({Transact-SQL})}.
\newblock
  \bibinfo{howpublished}{\url{https://learn.microsoft.com/en-us/sql/t-sql/functions/ai-functions-transact-sql}}.
\newblock
\newblock
\shownote{Accessed 2026.}


\bibitem[\protect\citeauthoryear{{Microsoft}}{{Microsoft}}{2026b}]%
        {fabricAIFunctions}
\bibfield{author}{\bibinfo{person}{{Microsoft}}.}
  \bibinfo{year}{2026}\natexlab{b}.
\newblock \bibinfo{title}{Use {AI} Functions (Preview)}.
\newblock
  \bibinfo{howpublished}{\url{https://learn.microsoft.com/en-us/fabric/data-warehouse/ai-functions}}.
\newblock
\newblock
\shownote{Accessed 2026.}


\bibitem[\protect\citeauthoryear{Miller}{Miller}{1995}]%
        {miller1995wordnet}
\bibfield{author}{\bibinfo{person}{George~A. Miller}.}
  \bibinfo{year}{1995}\natexlab{}.
\newblock \showarticletitle{{WordNet}: A Lexical Database for {English}}.
\newblock \bibinfo{journal}{\emph{Commun. ACM}} \bibinfo{volume}{38},
  \bibinfo{number}{11} (\bibinfo{year}{1995}), \bibinfo{pages}{39--41}.
\newblock


\bibitem[\protect\citeauthoryear{{MIT Data Systems Group}}{{MIT Data Systems
  Group}}{2026}]%
        {palimpzestcode}
\bibfield{author}{\bibinfo{person}{{MIT Data Systems Group}}.}
  \bibinfo{year}{2026}\natexlab{}.
\newblock \bibinfo{title}{{Palimpzest} Source Code}.
\newblock
  \bibinfo{howpublished}{\url{https://github.com/mitdbg/palimpzest/tree/807ed301c4d2457ef304647e6095184556bd1e83}}.
\newblock
\newblock
\shownote{Revision 807ed301c4d2457ef304647e6095184556bd1e83; accessed October
  7, 2026.}


\bibitem[\protect\citeauthoryear{Murthy, Deshpande, Dey, Halasipuram, Mohania,
  {Deepak P}, Reed, and Schumacher}{Murthy et~al\mbox{.}}{2012}]%
        {murthy2012mdm}
\bibfield{author}{\bibinfo{person}{Karin Murthy}, \bibinfo{person}{Prasad~M.
  Deshpande}, \bibinfo{person}{Atreyee Dey}, \bibinfo{person}{Ramanujam
  Halasipuram}, \bibinfo{person}{Mukesh Mohania}, \bibinfo{person}{{Deepak P}},
  \bibinfo{person}{Jennifer Reed}, {and} \bibinfo{person}{Scott Schumacher}.}
  \bibinfo{year}{2012}\natexlab{}.
\newblock \showarticletitle{Exploiting Evidence from Unstructured Data to
  Enhance Master Data Management}.
\newblock \bibinfo{journal}{\emph{Proc. VLDB Endow.}} \bibinfo{volume}{5},
  \bibinfo{number}{12} (\bibinfo{date}{Aug.} \bibinfo{year}{2012}),
  \bibinfo{pages}{1862--1873}.
\newblock
\urldef\tempurl%
\url{https://doi.org/10.14778/2367502.2367524}
\showDOI{\tempurl}


\bibitem[\protect\citeauthoryear{Muscolino, Machado, Rydning, and
  Vesset}{Muscolino et~al\mbox{.}}{2023}]%
        {muscolino2023untapped}
\bibfield{author}{\bibinfo{person}{Holly Muscolino}, \bibinfo{person}{Amy
  Machado}, \bibinfo{person}{John Rydning}, {and} \bibinfo{person}{Dan
  Vesset}.} \bibinfo{year}{2023}\natexlab{}.
\newblock \bibinfo{booktitle}{\emph{Untapped Value: What Every Executive Needs
  to Know About Unstructured Data}}.
\newblock \bibinfo{type}{White Paper, sponsored by Box} US51128223.
  \bibinfo{institution}{IDC}.
\newblock


\bibitem[\protect\citeauthoryear{{NVIDIA}}{{NVIDIA}}{2025a}]%
        {nvjpeg}
\bibfield{author}{\bibinfo{person}{{NVIDIA}}.}
  \bibinfo{year}{2025}\natexlab{a}.
\newblock \bibinfo{title}{{nvJPEG}: {GPU}-Accelerated {JPEG} Decoder, Encoder
  and Transcoder}.
\newblock \bibinfo{howpublished}{\url{https://developer.nvidia.com/nvjpeg}}.
\newblock
\newblock
\shownote{CUDA 12.8 version, as bundled with torchvision 0.23.0; accessed
  2026.}


\bibitem[\protect\citeauthoryear{{NVIDIA}}{{NVIDIA}}{2025b}]%
        {trtllmPerfOverview}
\bibfield{author}{\bibinfo{person}{{NVIDIA}}.}
  \bibinfo{year}{2025}\natexlab{b}.
\newblock \bibinfo{title}{{TensorRT-LLM} Overview}.
\newblock
  \bibinfo{howpublished}{\url{https://nvidia.github.io/TensorRT-LLM/performance/perf-overview.html}}.
\newblock
\newblock
\shownote{Throughput measurements of the v0.21 benchmarks; accessed 2026.}


\bibitem[\protect\citeauthoryear{{NVIDIA}}{{NVIDIA}}{2026a}]%
        {rapids}
\bibfield{author}{\bibinfo{person}{{NVIDIA}}.}
  \bibinfo{year}{2026}\natexlab{a}.
\newblock \bibinfo{title}{{cuDF}: {GPU} {DataFrame} Library}.
\newblock
  \bibinfo{howpublished}{\url{https://github.com/NVIDIA/cudf/tree/v26.02.01}}.
\newblock
\newblock
\shownote{Version 26.02.01, part of {NVIDIA} {RAPIDS}.}


\bibitem[\protect\citeauthoryear{{NVIDIA}}{{NVIDIA}}{2026b}]%
        {nvimagecodec}
\bibfield{author}{\bibinfo{person}{{NVIDIA}}.}
  \bibinfo{year}{2026}\natexlab{b}.
\newblock \bibinfo{title}{{nvImageCodec}: {GPU}-Accelerated Image Codec
  Library}.
\newblock
  \bibinfo{howpublished}{\url{https://github.com/NVIDIA/nvImageCodec/tree/v0.9.0}}.
\newblock
\newblock
\shownote{Version 0.9.0; accessed 2026.}


\bibitem[\protect\citeauthoryear{{OpenAI}}{{OpenAI}}{2024}]%
        {ckptclip}
\bibfield{author}{\bibinfo{person}{{OpenAI}}.} \bibinfo{year}{2024}\natexlab{}.
\newblock \bibinfo{title}{{clip-vit-base-patch32}}.
\newblock
  \bibinfo{howpublished}{\url{https://huggingface.co/openai/clip-vit-base-patch32/tree/3d74acf9a28c67741b2f4f2ea7635f0aaf6f0268}}.
\newblock
\newblock
\shownote{Hugging Face model, revision 3d74acf.}


\bibitem[\protect\citeauthoryear{Papadakis, Skoutas, Thanos, and
  Palpanas}{Papadakis et~al\mbox{.}}{2020}]%
        {papadakis2020blocking}
\bibfield{author}{\bibinfo{person}{George Papadakis},
  \bibinfo{person}{Dimitrios Skoutas}, \bibinfo{person}{Emmanouil Thanos},
  {and} \bibinfo{person}{Themis Palpanas}.} \bibinfo{year}{2020}\natexlab{}.
\newblock \showarticletitle{Blocking and Filtering Techniques for Entity
  Resolution: A Survey}.
\newblock \bibinfo{journal}{\emph{ACM Comput. Surv.}} \bibinfo{volume}{53},
  \bibinfo{number}{2}, Article \bibinfo{articleno}{31} (\bibinfo{date}{March}
  \bibinfo{year}{2020}), \bibinfo{numpages}{42}~pages.
\newblock
\urldef\tempurl%
\url{https://doi.org/10.1145/3377455}
\showDOI{\tempurl}


\bibitem[\protect\citeauthoryear{Patel, Jha, Pan, Gupta, Asawa, Guestrin, and
  Zaharia}{Patel et~al\mbox{.}}{2025}]%
        {patel2025semantic}
\bibfield{author}{\bibinfo{person}{Liana Patel}, \bibinfo{person}{Siddharth
  Jha}, \bibinfo{person}{Melissa Pan}, \bibinfo{person}{Harshit Gupta},
  \bibinfo{person}{Parth Asawa}, \bibinfo{person}{Carlos Guestrin}, {and}
  \bibinfo{person}{Matei Zaharia}.} \bibinfo{year}{2025}\natexlab{}.
\newblock \showarticletitle{Semantic Operators and Their Optimization: Enabling
  {LLM}-Based Data Processing with Accuracy Guarantees in {LOTUS}}.
\newblock \bibinfo{journal}{\emph{Proc. VLDB Endow.}} \bibinfo{volume}{18},
  \bibinfo{number}{11} (\bibinfo{year}{2025}), \bibinfo{pages}{4171--4184}.
\newblock
\urldef\tempurl%
\url{https://doi.org/10.14778/3749646.3749685}
\showDOI{\tempurl}


\bibitem[\protect\citeauthoryear{{Purdue Data \& AI System Lab}}{{Purdue Data
  \& AI System Lab}}{2026}]%
        {jevdbcode}
\bibfield{author}{\bibinfo{person}{{Purdue Data \& AI System Lab}}.}
  \bibinfo{year}{2026}\natexlab{}.
\newblock \bibinfo{title}{{JEVDB} Source Code}.
\newblock
  \bibinfo{howpublished}{\url{https://github.com/PDAIS/JEVDB/tree/5a17c023d83e304aba5280832c933388e6f1863d}}.
\newblock
\newblock
\shownote{Revision 5a17c023d83e304aba5280832c933388e6f1863d; accessed December
  1, 2026.}


\bibitem[\protect\citeauthoryear{{Qwen}}{{Qwen}}{2025}]%
        {ckptqwenomni}
\bibfield{author}{\bibinfo{person}{{Qwen}}.} \bibinfo{year}{2025}\natexlab{}.
\newblock \bibinfo{title}{{Qwen2.5-Omni-7B}}.
\newblock
  \bibinfo{howpublished}{\url{https://huggingface.co/Qwen/Qwen2.5-Omni-7B/tree/ae9e1690543ffd5c0221dc27f79834d0294cba00}}.
\newblock
\newblock
\shownote{Hugging Face model, revision ae9e169.}


\bibitem[\protect\citeauthoryear{Raasveldt and M{\"u}hleisen}{Raasveldt and
  M{\"u}hleisen}{2019}]%
        {raasveldt2019duckdb}
\bibfield{author}{\bibinfo{person}{Mark Raasveldt} {and}
  \bibinfo{person}{Hannes M{\"u}hleisen}.} \bibinfo{year}{2019}\natexlab{}.
\newblock \showarticletitle{{DuckDB}: an Embeddable Analytical Database}. In
  \bibinfo{booktitle}{\emph{Proceedings of the 2019 International Conference on
  Management of Data}} \emph{(\bibinfo{series}{SIGMOD '19})}.
  \bibinfo{publisher}{ACM}, \bibinfo{pages}{1981--1984}.
\newblock
\urldef\tempurl%
\url{https://doi.org/10.1145/3299869.3320212}
\showDOI{\tempurl}


\bibitem[\protect\citeauthoryear{Raasveldt and M{\"u}hleisen}{Raasveldt and
  M{\"u}hleisen}{2026}]%
        {duckdbcode}
\bibfield{author}{\bibinfo{person}{Mark Raasveldt} {and}
  \bibinfo{person}{Hannes M{\"u}hleisen}.} \bibinfo{year}{2026}\natexlab{}.
\newblock \bibinfo{title}{{DuckDB}}.
\newblock
  \bibinfo{howpublished}{\url{https://github.com/duckdb/duckdb/tree/v1.5.6}}.
\newblock
\newblock
\shownote{Version 1.5.6; accessed 2026.}


\bibitem[\protect\citeauthoryear{Radford, Kim, Hallacy, Ramesh, Goh, Agarwal,
  Sastry, Askell, Mishkin, Clark, Krueger, and Sutskever}{Radford
  et~al\mbox{.}}{2021}]%
        {radford2021clip}
\bibfield{author}{\bibinfo{person}{Alec Radford}, \bibinfo{person}{Jong~Wook
  Kim}, \bibinfo{person}{Chris Hallacy}, \bibinfo{person}{Aditya Ramesh},
  \bibinfo{person}{Gabriel Goh}, \bibinfo{person}{Sandhini Agarwal},
  \bibinfo{person}{Girish Sastry}, \bibinfo{person}{Amanda Askell},
  \bibinfo{person}{Pamela Mishkin}, \bibinfo{person}{Jack Clark},
  \bibinfo{person}{Gretchen Krueger}, {and} \bibinfo{person}{Ilya Sutskever}.}
  \bibinfo{year}{2021}\natexlab{}.
\newblock \showarticletitle{Learning Transferable Visual Models From Natural
  Language Supervision}. In \bibinfo{booktitle}{\emph{Proceedings of the 38th
  International Conference on Machine Learning}}
  \emph{(\bibinfo{series}{Proceedings of Machine Learning Research})},
  Vol.~\bibinfo{volume}{139}. \bibinfo{publisher}{PMLR},
  \bibinfo{pages}{8748--8763}.
\newblock


\bibitem[\protect\citeauthoryear{{Realgon}}{{Realgon}}{2023}]%
        {ckptstar}
\bibfield{author}{\bibinfo{person}{{Realgon}}.}
  \bibinfo{year}{2023}\natexlab{}.
\newblock \bibinfo{title}{{bert\_sst5\_padding0model}}.
\newblock
  \bibinfo{howpublished}{\url{https://huggingface.co/Realgon/bert_sst5_padding0model/tree/08b77f633bfaebabfe35f99ae553e28670b16b84}}.
\newblock
\newblock
\shownote{Hugging Face model, revision 08b77f6.}


\bibitem[\protect\citeauthoryear{Reimers and Gurevych}{Reimers and
  Gurevych}{2019}]%
        {reimers2019sbert}
\bibfield{author}{\bibinfo{person}{Nils Reimers} {and} \bibinfo{person}{Iryna
  Gurevych}.} \bibinfo{year}{2019}\natexlab{}.
\newblock \showarticletitle{Sentence-{BERT}: Sentence Embeddings using
  {S}iamese {BERT}-Networks}. In \bibinfo{booktitle}{\emph{Proceedings of the
  2019 Conference on Empirical Methods in Natural Language Processing and the
  9th International Joint Conference on Natural Language Processing
  ({EMNLP}-{IJCNLP})}}. \bibinfo{publisher}{Association for Computational
  Linguistics}, \bibinfo{pages}{3982--3992}.
\newblock
\urldef\tempurl%
\url{https://doi.org/10.18653/v1/D19-1410}
\showDOI{\tempurl}


\bibitem[\protect\citeauthoryear{Rosenfeld, Bre{\ss}, and Markl}{Rosenfeld
  et~al\mbox{.}}{2022}]%
        {Rosenfeld22-revisit}
\bibfield{author}{\bibinfo{person}{Viktor Rosenfeld},
  \bibinfo{person}{Sebastian Bre{\ss}}, {and} \bibinfo{person}{Volker Markl}.}
  \bibinfo{year}{2022}\natexlab{}.
\newblock \showarticletitle{Query Processing on Heterogeneous {CPU}/{GPU}
  Systems}.
\newblock \bibinfo{journal}{\emph{ACM Comput. Surv.}} \bibinfo{volume}{55},
  \bibinfo{number}{1}, Article \bibinfo{articleno}{11} (\bibinfo{date}{Jan.}
  \bibinfo{year}{2022}), \bibinfo{numpages}{38}~pages.
\newblock
\urldef\tempurl%
\url{https://doi.org/10.1145/3485126}
\showDOI{\tempurl}


\bibitem[\protect\citeauthoryear{{Salesforce}}{{Salesforce}}{2026}]%
        {salesforceAIFunctions}
\bibfield{author}{\bibinfo{person}{{Salesforce}}.}
  \bibinfo{year}{2026}\natexlab{}.
\newblock \bibinfo{title}{{AI} Functions: {Data 360 SQL} Reference}.
\newblock
  \bibinfo{howpublished}{\url{https://developer.salesforce.com/docs/data/data-cloud-query-guide/references/dc-sql-reference/ai-funcs.html}}.
\newblock
\newblock
\shownote{Accessed 2026.}


\bibitem[\protect\citeauthoryear{{Sam Lowe}}{{Sam Lowe}}{2026}]%
        {ckptgoemotions}
\bibfield{author}{\bibinfo{person}{{Sam Lowe}}.}
  \bibinfo{year}{2026}\natexlab{}.
\newblock \bibinfo{title}{{roberta-base-go\_emotions}}.
\newblock
  \bibinfo{howpublished}{\url{https://huggingface.co/SamLowe/roberta-base-go_emotions/tree/d75048347613a25d77de8cf6412eaae9fa7b26be}}.
\newblock
\newblock
\shownote{Hugging Face model, revision d750483.}


\bibitem[\protect\citeauthoryear{Sanh, Debut, Chaumond, and Wolf}{Sanh
  et~al\mbox{.}}{2019}]%
        {sanh2019distilbert}
\bibfield{author}{\bibinfo{person}{Victor Sanh}, \bibinfo{person}{Lysandre
  Debut}, \bibinfo{person}{Julien Chaumond}, {and} \bibinfo{person}{Thomas
  Wolf}.} \bibinfo{year}{2019}\natexlab{}.
\newblock \bibinfo{title}{DistilBERT, a Distilled Version of BERT: Smaller,
  Faster, Cheaper and Lighter}.
\newblock
\newblock
\urldef\tempurl%
\url{https://doi.org/10.48550/arXiv.1910.01108}
\showDOI{\tempurl}
\showeprint[arxiv]{1910.01108}~[cs.CL]


\bibitem[\protect\citeauthoryear{{SemBench}}{{SemBench}}{2026}]%
        {sembenchcode}
\bibfield{author}{\bibinfo{person}{{SemBench}}.}
  \bibinfo{year}{2026}\natexlab{}.
\newblock \bibinfo{title}{{SemBench}}.
\newblock \bibinfo{howpublished}{\url{https://github.com/SemBench/SemBench}}.
\newblock
\newblock
\shownote{Revision c556cae469d7fe4873ab2ab337493cdb58ab5de3; accessed 2026.}


\bibitem[\protect\citeauthoryear{Sennrich, Haddow, and Birch}{Sennrich
  et~al\mbox{.}}{2016}]%
        {sennrich2016bpe}
\bibfield{author}{\bibinfo{person}{Rico Sennrich}, \bibinfo{person}{Barry
  Haddow}, {and} \bibinfo{person}{Alexandra Birch}.}
  \bibinfo{year}{2016}\natexlab{}.
\newblock \showarticletitle{Neural Machine Translation of Rare Words with
  Subword Units}. In \bibinfo{booktitle}{\emph{Proceedings of the 54th Annual
  Meeting of the {A}ssociation for {C}omputational {L}inguistics (Volume 1:
  Long Papers)}}. \bibinfo{publisher}{Association for Computational
  Linguistics}, \bibinfo{pages}{1715--1725}.
\newblock
\urldef\tempurl%
\url{https://doi.org/10.18653/v1/P16-1162}
\showDOI{\tempurl}


\bibitem[\protect\citeauthoryear{{sentence-transformers}}{{sentence-transformers}}{2026}]%
        {ckptminilm}
\bibfield{author}{\bibinfo{person}{{sentence-transformers}}.}
  \bibinfo{year}{2026}\natexlab{}.
\newblock \bibinfo{title}{{all-MiniLM-L6-v2}}.
\newblock
  \bibinfo{howpublished}{\url{https://huggingface.co/sentence-transformers/all-MiniLM-L6-v2/tree/1110a243fdf4706b3f48f1d95db1a4f5529b4d41}}.
\newblock
\newblock
\shownote{Hugging Face model, revision 1110a24.}


\bibitem[\protect\citeauthoryear{Shanbhag, Madden, and Yu}{Shanbhag
  et~al\mbox{.}}{2020}]%
        {shanbhag2020crystal}
\bibfield{author}{\bibinfo{person}{Anil Shanbhag}, \bibinfo{person}{Samuel
  Madden}, {and} \bibinfo{person}{Xiangyao Yu}.}
  \bibinfo{year}{2020}\natexlab{}.
\newblock \showarticletitle{A Study of the Fundamental Performance
  Characteristics of GPUs and CPUs for Database Analytics}. In
  \bibinfo{booktitle}{\emph{Proceedings of the 2020 ACM SIGMOD International
  Conference on Management of Data}} \emph{(\bibinfo{series}{SIGMOD '20})}.
  \bibinfo{publisher}{ACM}, \bibinfo{pages}{1617--1632}.
\newblock
\urldef\tempurl%
\url{https://doi.org/10.1145/3318464.3380595}
\showDOI{\tempurl}


\bibitem[\protect\citeauthoryear{Shanbhag, Yogatama, Yu, and Madden}{Shanbhag
  et~al\mbox{.}}{2022}]%
        {Shanbhag22-compression}
\bibfield{author}{\bibinfo{person}{Anil Shanbhag}, \bibinfo{person}{Bobbi~W.
  Yogatama}, \bibinfo{person}{Xiangyao Yu}, {and} \bibinfo{person}{Samuel
  Madden}.} \bibinfo{year}{2022}\natexlab{}.
\newblock \showarticletitle{Tile-based Lightweight Integer Compression in
  {GPU}}. In \bibinfo{booktitle}{\emph{Proceedings of the 2022 International
  Conference on Management of Data}} \emph{(\bibinfo{series}{SIGMOD '22})}.
  \bibinfo{publisher}{ACM}, \bibinfo{pages}{1390--1403}.
\newblock
\urldef\tempurl%
\url{https://doi.org/10.1145/3514221.3526132}
\showDOI{\tempurl}


\bibitem[\protect\citeauthoryear{{ShanenThomas}}{{ShanenThomas}}{2024}]%
        {hfinvoices}
\bibfield{author}{\bibinfo{person}{{ShanenThomas}}.}
  \bibinfo{year}{2024}\natexlab{}.
\newblock \bibinfo{title}{Augmented Invoices Dataset}.
\newblock
  \bibinfo{howpublished}{\url{https://huggingface.co/datasets/ShanenThomas/augmented-invoices-dataset/tree/b3108b03e2fa72bf55171eecd43462a7a909f981}}.
\newblock
\newblock
\shownote{Hugging Face dataset, revision b3108b0; accessed 2026.}


\bibitem[\protect\citeauthoryear{Shankar, Chambers, Shah, Parameswaran, and
  Wu}{Shankar et~al\mbox{.}}{2025}]%
        {docetl2024}
\bibfield{author}{\bibinfo{person}{Shreya Shankar}, \bibinfo{person}{Tristan
  Chambers}, \bibinfo{person}{Tarak Shah}, \bibinfo{person}{Aditya~G.
  Parameswaran}, {and} \bibinfo{person}{Eugene Wu}.}
  \bibinfo{year}{2025}\natexlab{}.
\newblock \showarticletitle{{DocETL}: Agentic Query Rewriting and Evaluation
  for Complex Document Processing}.
\newblock \bibinfo{journal}{\emph{Proc. VLDB Endow.}} \bibinfo{volume}{18},
  \bibinfo{number}{9} (\bibinfo{year}{2025}), \bibinfo{pages}{3035--3048}.
\newblock
\urldef\tempurl%
\url{https://doi.org/10.14778/3746405.3746426}
\showDOI{\tempurl}


\bibitem[\protect\citeauthoryear{Shankar, Frye, Finn, Dhariya, Barrow, and
  Arik}{Shankar et~al\mbox{.}}{2026}]%
        {quail2026}
\bibfield{author}{\bibinfo{person}{Shreya Shankar}, \bibinfo{person}{Charles
  Frye}, \bibinfo{person}{Fergus Finn}, \bibinfo{person}{Arnav Dhariya},
  \bibinfo{person}{Joseph Barrow}, {and} \bibinfo{person}{Meryem Arik}.}
  \bibinfo{year}{2026}\natexlab{}.
\newblock \bibinfo{title}{Building an Ultra-High Throughput {AI-SQL} Engine}.
\newblock
  \bibinfo{howpublished}{\url{https://fsdatalab.github.io/blog/introducing-quail/}}.
\newblock
\newblock
\shownote{Full Stack Data Lab; accessed December 1, 2026.}


\bibitem[\protect\citeauthoryear{Sioulas, Chrysogelos, Karpathiotakis,
  Appuswamy, and Ailamaki}{Sioulas et~al\mbox{.}}{2019}]%
        {sioulas19-partitioned-radix-join}
\bibfield{author}{\bibinfo{person}{Panagiotis Sioulas},
  \bibinfo{person}{Periklis Chrysogelos}, \bibinfo{person}{Manos
  Karpathiotakis}, \bibinfo{person}{Raja Appuswamy}, {and}
  \bibinfo{person}{Anastasia Ailamaki}.} \bibinfo{year}{2019}\natexlab{}.
\newblock \showarticletitle{Hardware-Conscious Hash-Joins on {GPUs}}. In
  \bibinfo{booktitle}{\emph{2019 IEEE 35th International Conference on Data
  Engineering (ICDE)}}. \bibinfo{pages}{698--709}.
\newblock
\urldef\tempurl%
\url{https://doi.org/10.1109/ICDE.2019.00068}
\showDOI{\tempurl}


\bibitem[\protect\citeauthoryear{{Snowflake}}{{Snowflake}}{2026}]%
        {snowflakeAISQL}
\bibfield{author}{\bibinfo{person}{{Snowflake}}.}
  \bibinfo{year}{2026}\natexlab{}.
\newblock \bibinfo{title}{Snowflake Cortex {AI} Functions (including {LLM}
  functions)}.
\newblock
  \bibinfo{howpublished}{\url{https://docs.snowflake.com/en/user-guide/snowflake-cortex/aisql}}.
\newblock
\newblock
\shownote{Accessed 2026.}


\bibitem[\protect\citeauthoryear{{SQLite}}{{SQLite}}{2026}]%
        {sqlite}
\bibfield{author}{\bibinfo{person}{{SQLite}}.} \bibinfo{year}{2026}\natexlab{}.
\newblock \bibinfo{title}{{SQLite} Home Page}.
\newblock \bibinfo{howpublished}{\url{https://sqlite.org/}}.
\newblock
\newblock
\shownote{Accessed 2026.}


\bibitem[\protect\citeauthoryear{Thakur, Reimers, R{\"u}ckl{\'e}, Srivastava,
  and Gurevych}{Thakur et~al\mbox{.}}{2021}]%
        {thakur2021beir}
\bibfield{author}{\bibinfo{person}{Nandan Thakur}, \bibinfo{person}{Nils
  Reimers}, \bibinfo{person}{Andreas R{\"u}ckl{\'e}}, \bibinfo{person}{Abhishek
  Srivastava}, {and} \bibinfo{person}{Iryna Gurevych}.}
  \bibinfo{year}{2021}\natexlab{}.
\newblock \showarticletitle{{BEIR}: A Heterogeneous Benchmark for Zero-shot
  Evaluation of Information Retrieval Models}. In
  \bibinfo{booktitle}{\emph{Proceedings of the Neural Information Processing
  Systems Track on Datasets and Benchmarks}}, Vol.~\bibinfo{volume}{1}.
\newblock


\bibitem[\protect\citeauthoryear{{The libjpeg-turbo Project}}{{The
  libjpeg-turbo Project}}{2026}]%
        {libjpegturbo}
\bibfield{author}{\bibinfo{person}{{The libjpeg-turbo Project}}.}
  \bibinfo{year}{2026}\natexlab{}.
\newblock \bibinfo{title}{libjpeg-turbo}.
\newblock
  \bibinfo{howpublished}{\url{https://github.com/libjpeg-turbo/libjpeg-turbo/tree/3.1.4.1}}.
\newblock
\newblock
\shownote{Version 3.1.4.1, as bundled with Pillow 12.2.0; accessed 2026.}


\bibitem[\protect\citeauthoryear{{TorchVision maintainers and
  contributors}}{{TorchVision maintainers and contributors}}{2016}]%
        {torchvision2016}
\bibfield{author}{\bibinfo{person}{{TorchVision maintainers and
  contributors}}.} \bibinfo{year}{2016}\natexlab{}.
\newblock \bibinfo{title}{{TorchVision}: {PyTorch}'s Computer Vision Library}.
\newblock
  \bibinfo{howpublished}{\url{https://github.com/pytorch/vision/tree/v0.23.0}}.
\newblock
\newblock
\shownote{Version 0.23.0; accessed 2026.}


\bibitem[\protect\citeauthoryear{{Trino}}{{Trino}}{2026}]%
        {trinoAIFunctions}
\bibfield{author}{\bibinfo{person}{{Trino}}.} \bibinfo{year}{2026}\natexlab{}.
\newblock \bibinfo{title}{{AI} Functions}.
\newblock
  \bibinfo{howpublished}{\url{https://trino.io/docs/current/functions/ai.html}}.
\newblock
\newblock
\shownote{Accessed 2026.}


\bibitem[\protect\citeauthoryear{{typeform}}{{typeform}}{2023}]%
        {ckptmnli}
\bibfield{author}{\bibinfo{person}{{typeform}}.}
  \bibinfo{year}{2023}\natexlab{}.
\newblock \bibinfo{title}{{distilbert-base-uncased-mnli}}.
\newblock
  \bibinfo{howpublished}{\url{https://huggingface.co/typeform/distilbert-base-uncased-mnli/tree/cfa538a0fddbbd978fefe8966c1aeff7ad409c90}}.
\newblock
\newblock
\shownote{Hugging Face model, revision cfa538a.}


\bibitem[\protect\citeauthoryear{Urban and Binnig}{Urban and Binnig}{2024a}]%
        {caesura2024}
\bibfield{author}{\bibinfo{person}{Matthias Urban} {and}
  \bibinfo{person}{Carsten Binnig}.} \bibinfo{year}{2024}\natexlab{a}.
\newblock \showarticletitle{{CAESURA}: Language Models as Multi-Modal Query
  Planners}. In \bibinfo{booktitle}{\emph{14th Conference on Innovative Data
  Systems Research (CIDR)}}.
\newblock


\bibitem[\protect\citeauthoryear{Urban and Binnig}{Urban and Binnig}{2024b}]%
        {eleet2024}
\bibfield{author}{\bibinfo{person}{Matthias Urban} {and}
  \bibinfo{person}{Carsten Binnig}.} \bibinfo{year}{2024}\natexlab{b}.
\newblock \showarticletitle{{ELEET}: Efficient Learned Query Execution over
  Text and Tables}.
\newblock \bibinfo{journal}{\emph{Proc. VLDB Endow.}} \bibinfo{volume}{17},
  \bibinfo{number}{13} (\bibinfo{year}{2024}), \bibinfo{pages}{4867--4880}.
\newblock
\urldef\tempurl%
\url{https://doi.org/10.14778/3704965.3704989}
\showDOI{\tempurl}


\bibitem[\protect\citeauthoryear{Wang, Zhang, Yuan, Ma, Lee, Ding, and
  Zhang}{Wang et~al\mbox{.}}{2014}]%
        {wang2014concurrent}
\bibfield{author}{\bibinfo{person}{Kaibo Wang}, \bibinfo{person}{Kai Zhang},
  \bibinfo{person}{Yuan Yuan}, \bibinfo{person}{Siyuan Ma},
  \bibinfo{person}{Rubao Lee}, \bibinfo{person}{Xiaoning Ding}, {and}
  \bibinfo{person}{Xiaodong Zhang}.} \bibinfo{year}{2014}\natexlab{}.
\newblock \showarticletitle{Concurrent Analytical Query Processing with GPUs}.
\newblock \bibinfo{journal}{\emph{Proceedings of the VLDB Endowment}}
  \bibinfo{volume}{7}, \bibinfo{number}{11} (\bibinfo{year}{2014}),
  \bibinfo{pages}{1011--1022}.
\newblock
\urldef\tempurl%
\url{https://doi.org/10.14778/2732967.2732976}
\showDOI{\tempurl}


\bibitem[\protect\citeauthoryear{Wang, Yang, Huang, Jiao, Yang, Jiang,
  Majumder, and Wei}{Wang et~al\mbox{.}}{2022}]%
        {wang2022e5}
\bibfield{author}{\bibinfo{person}{Liang Wang}, \bibinfo{person}{Nan Yang},
  \bibinfo{person}{Xiaolong Huang}, \bibinfo{person}{Binxing Jiao},
  \bibinfo{person}{Linjun Yang}, \bibinfo{person}{Daxin Jiang},
  \bibinfo{person}{Rangan Majumder}, {and} \bibinfo{person}{Furu Wei}.}
  \bibinfo{year}{2022}\natexlab{}.
\newblock \showarticletitle{Text Embeddings by Weakly-Supervised Contrastive
  Pre-training}.
\newblock \bibinfo{journal}{\emph{arXiv preprint arXiv:2212.03533}}
  (\bibinfo{year}{2022}).
\newblock


\bibitem[\protect\citeauthoryear{Wang, Wei, Dong, Bao, Yang, and Zhou}{Wang
  et~al\mbox{.}}{2020}]%
        {wang2020minilm}
\bibfield{author}{\bibinfo{person}{Wenhui Wang}, \bibinfo{person}{Furu Wei},
  \bibinfo{person}{Li Dong}, \bibinfo{person}{Hangbo Bao}, \bibinfo{person}{Nan
  Yang}, {and} \bibinfo{person}{Ming Zhou}.} \bibinfo{year}{2020}\natexlab{}.
\newblock \showarticletitle{{MiniLM}: Deep Self-Attention Distillation for
  Task-Agnostic Compression of Pre-Trained Transformers}. In
  \bibinfo{booktitle}{\emph{Advances in Neural Information Processing
  Systems}}, Vol.~\bibinfo{volume}{33}. \bibinfo{publisher}{Curran Associates,
  Inc.}, \bibinfo{pages}{5776--5788}.
\newblock


\bibitem[\protect\citeauthoryear{Wang, Yan, Zhao, and Liu}{Wang
  et~al\mbox{.}}{2026}]%
        {jevdb2026}
\bibfield{author}{\bibinfo{person}{Zhengle Wang}, \bibinfo{person}{Hanxu Yan},
  \bibinfo{person}{Fuheng Zhao}, {and} \bibinfo{person}{Chunwei Liu}.}
  \bibinfo{year}{2026}\natexlab{}.
\newblock \bibinfo{title}{Prune First, Decide Fast: Scalable Semantic Query
  Processing with {JEVDB}}.
\newblock
\newblock
\showeprint[arxiv]{2610.02046}~[cs.DB]


\bibitem[\protect\citeauthoryear{Wendell, Peter, Pelaez, Xie, Vijeyakumaar,
  Liu, and Li}{Wendell et~al\mbox{.}}{2023}]%
        {databricks2023aifunctions}
\bibfield{author}{\bibinfo{person}{Patrick Wendell}, \bibinfo{person}{Eric
  Peter}, \bibinfo{person}{Nicolas Pelaez}, \bibinfo{person}{Jianwei Xie},
  \bibinfo{person}{Vinny Vijeyakumaar}, \bibinfo{person}{Linhong Liu}, {and}
  \bibinfo{person}{Shitao Li}.} \bibinfo{year}{2023}\natexlab{}.
\newblock \bibinfo{title}{Introducing {AI} Functions: Integrating Large
  Language Models with {Databricks SQL}}.
\newblock
  \bibinfo{howpublished}{\url{https://www.databricks.com/blog/2023/04/18/introducing-ai-functions-integrating-large-language-models-databricks-sql.html}}.
\newblock
\newblock
\shownote{Accessed 2026.}


\bibitem[\protect\citeauthoryear{Williams, Waterman, and Patterson}{Williams
  et~al\mbox{.}}{2009}]%
        {williams2009roofline}
\bibfield{author}{\bibinfo{person}{Samuel Williams}, \bibinfo{person}{Andrew
  Waterman}, {and} \bibinfo{person}{David Patterson}.}
  \bibinfo{year}{2009}\natexlab{}.
\newblock \showarticletitle{Roofline: An Insightful Visual Performance Model
  for Multicore Architectures}.
\newblock \bibinfo{journal}{\emph{Commun. ACM}} \bibinfo{volume}{52},
  \bibinfo{number}{4} (\bibinfo{year}{2009}), \bibinfo{pages}{65--76}.
\newblock
\urldef\tempurl%
\url{https://doi.org/10.1145/1498765.1498785}
\showDOI{\tempurl}


\bibitem[\protect\citeauthoryear{Wolf, Debut, Sanh, Chaumond, Delangue, Moi,
  Cistac, Rault, Louf, Funtowicz, Davison, Shleifer, von Platen, Ma, Jernite,
  Plu, Xu, Le~Scao, Gugger, Drame, Lhoest, and Rush}{Wolf
  et~al\mbox{.}}{2020}]%
        {wolf2020transformers}
\bibfield{author}{\bibinfo{person}{Thomas Wolf}, \bibinfo{person}{Lysandre
  Debut}, \bibinfo{person}{Victor Sanh}, \bibinfo{person}{Julien Chaumond},
  \bibinfo{person}{Clement Delangue}, \bibinfo{person}{Anthony Moi},
  \bibinfo{person}{Pierric Cistac}, \bibinfo{person}{Tim Rault},
  \bibinfo{person}{R{\'e}mi Louf}, \bibinfo{person}{Morgan Funtowicz},
  \bibinfo{person}{Joe Davison}, \bibinfo{person}{Sam Shleifer},
  \bibinfo{person}{Patrick von Platen}, \bibinfo{person}{Clara Ma},
  \bibinfo{person}{Yacine Jernite}, \bibinfo{person}{Julien Plu},
  \bibinfo{person}{Canwen Xu}, \bibinfo{person}{Teven Le~Scao},
  \bibinfo{person}{Sylvain Gugger}, \bibinfo{person}{Mariama Drame},
  \bibinfo{person}{Quentin Lhoest}, {and} \bibinfo{person}{Alexander~M. Rush}.}
  \bibinfo{year}{2020}\natexlab{}.
\newblock \showarticletitle{Transformers: State-of-the-Art Natural Language
  Processing}. In \bibinfo{booktitle}{\emph{Proceedings of the 2020 Conference
  on Empirical Methods in Natural Language Processing: System Demonstrations}}.
  \bibinfo{pages}{38--45}.
\newblock
\newblock
\shownote{Version used: transformers 4.57.6 with tokenizers 0.22.2.}


\bibitem[\protect\citeauthoryear{Wu, Cui, Curino, Interlandi, and Sen}{Wu
  et~al\mbox{.}}{2025a}]%
        {wu2026terabyte}
\bibfield{author}{\bibinfo{person}{Bowen Wu}, \bibinfo{person}{Wei Cui},
  \bibinfo{person}{Carlo Curino}, \bibinfo{person}{Matteo Interlandi}, {and}
  \bibinfo{person}{Rathijit Sen}.} \bibinfo{year}{2025}\natexlab{a}.
\newblock \showarticletitle{Terabyte-Scale Analytics in the Blink of an Eye}.
\newblock \bibinfo{journal}{\emph{Proceedings of the VLDB Endowment}}
  \bibinfo{volume}{19}, \bibinfo{number}{2} (\bibinfo{year}{2025}),
  \bibinfo{pages}{141--155}.
\newblock
\urldef\tempurl%
\url{https://doi.org/10.14778/3773749.3773754}
\showDOI{\tempurl}


\bibitem[\protect\citeauthoryear{Wu, Kabi{\'c}, Hepkema, Mageirakos, Kozyrakis,
  and Alonso}{Wu et~al\mbox{.}}{2026}]%
        {wu2026eiger}
\bibfield{author}{\bibinfo{person}{Bowen Wu}, \bibinfo{person}{Marko
  Kabi{\'c}}, \bibinfo{person}{Sven Hepkema}, \bibinfo{person}{Vasilis
  Mageirakos}, \bibinfo{person}{Christos Kozyrakis}, {and}
  \bibinfo{person}{Gustavo Alonso}.} \bibinfo{year}{2026}\natexlab{}.
\newblock \showarticletitle{Eiger: An Efficient Library for {GPU}-based Data
  Analytics}.
\newblock \bibinfo{journal}{\emph{arXiv preprint arXiv:2607.04489}}
  (\bibinfo{year}{2026}).
\newblock


\bibitem[\protect\citeauthoryear{Wu, Koutsoukos, and Alonso}{Wu
  et~al\mbox{.}}{2025b}]%
        {wu25-gpu-joins-groupby}
\bibfield{author}{\bibinfo{person}{Bowen Wu}, \bibinfo{person}{Dimitrios
  Koutsoukos}, {and} \bibinfo{person}{Gustavo Alonso}.}
  \bibinfo{year}{2025}\natexlab{b}.
\newblock \showarticletitle{Efficiently Processing Joins and Grouped
  Aggregations on {GPUs}}.
\newblock \bibinfo{journal}{\emph{Proc. ACM Manag. Data}} \bibinfo{volume}{3},
  \bibinfo{number}{1}, Article \bibinfo{articleno}{39} (\bibinfo{date}{Feb.}
  \bibinfo{year}{2025}), \bibinfo{numpages}{27}~pages.
\newblock
\urldef\tempurl%
\url{https://doi.org/10.1145/3709689}
\showDOI{\tempurl}


\bibitem[\protect\citeauthoryear{Wu, Seetharaman, Kumar, and Bello}{Wu
  et~al\mbox{.}}{2022}]%
        {wu2022wav2clip}
\bibfield{author}{\bibinfo{person}{Ho-Hsiang Wu}, \bibinfo{person}{Prem
  Seetharaman}, \bibinfo{person}{Kundan Kumar}, {and}
  \bibinfo{person}{Juan~Pablo Bello}.} \bibinfo{year}{2022}\natexlab{}.
\newblock \showarticletitle{Wav2CLIP: Learning Robust Audio Representations
  from CLIP}. In \bibinfo{booktitle}{\emph{IEEE International Conference on
  Acoustics, Speech and Signal Processing (ICASSP)}}.
  \bibinfo{pages}{4563--4567}.
\newblock
\urldef\tempurl%
\url{https://doi.org/10.1109/ICASSP43922.2022.9747669}
\showDOI{\tempurl}


\bibitem[\protect\citeauthoryear{Wu, Chen, Zhang, Hui, Berg-Kirkpatrick, and
  Dubnov}{Wu et~al\mbox{.}}{2023}]%
        {wu2023clap}
\bibfield{author}{\bibinfo{person}{Yusong Wu}, \bibinfo{person}{Ke Chen},
  \bibinfo{person}{Tianyu Zhang}, \bibinfo{person}{Yuchen Hui},
  \bibinfo{person}{Taylor Berg-Kirkpatrick}, {and} \bibinfo{person}{Shlomo
  Dubnov}.} \bibinfo{year}{2023}\natexlab{}.
\newblock \showarticletitle{Large-Scale Contrastive Language-Audio Pretraining
  with Feature Fusion and Keyword-to-Caption Augmentation}. In
  \bibinfo{booktitle}{\emph{IEEE International Conference on Acoustics, Speech
  and Signal Processing (ICASSP)}}. \bibinfo{pages}{1--5}.
\newblock
\urldef\tempurl%
\url{https://doi.org/10.1109/ICASSP49357.2023.10095969}
\showDOI{\tempurl}


\bibitem[\protect\citeauthoryear{Wu, Schuster, Chen, Le, Norouzi, Macherey,
  Krikun, Cao, Gao, Macherey, Klingner, Shah, Johnson, Liu, Kaiser, Gouws,
  Kato, Kudo, Kazawa, Stevens, Kurian, Patil, Wang, Young, Smith, Riesa,
  Rudnick, Vinyals, Corrado, Hughes, and Dean}{Wu et~al\mbox{.}}{2016}]%
        {wu2016wordpiece}
\bibfield{author}{\bibinfo{person}{Yonghui Wu}, \bibinfo{person}{Mike
  Schuster}, \bibinfo{person}{Zhifeng Chen}, \bibinfo{person}{Quoc~V. Le},
  \bibinfo{person}{Mohammad Norouzi}, \bibinfo{person}{Wolfgang Macherey},
  \bibinfo{person}{Maxim Krikun}, \bibinfo{person}{Yuan Cao},
  \bibinfo{person}{Qin Gao}, \bibinfo{person}{Klaus Macherey},
  \bibinfo{person}{Jeff Klingner}, \bibinfo{person}{Apurva Shah},
  \bibinfo{person}{Melvin Johnson}, \bibinfo{person}{Xiaobing Liu},
  \bibinfo{person}{{\L}ukasz Kaiser}, \bibinfo{person}{Stephan Gouws},
  \bibinfo{person}{Yoshikiyo Kato}, \bibinfo{person}{Taku Kudo},
  \bibinfo{person}{Hideto Kazawa}, \bibinfo{person}{Keith Stevens},
  \bibinfo{person}{George Kurian}, \bibinfo{person}{Nishant Patil},
  \bibinfo{person}{Wei Wang}, \bibinfo{person}{Cliff Young},
  \bibinfo{person}{Jason Smith}, \bibinfo{person}{Jason Riesa},
  \bibinfo{person}{Alex Rudnick}, \bibinfo{person}{Oriol Vinyals},
  \bibinfo{person}{Greg Corrado}, \bibinfo{person}{Macduff Hughes}, {and}
  \bibinfo{person}{Jeffrey Dean}.} \bibinfo{year}{2016}\natexlab{}.
\newblock \showarticletitle{Google's Neural Machine Translation System:
  Bridging the Gap between Human and Machine Translation}.
\newblock \bibinfo{journal}{\emph{arXiv preprint arXiv:1609.08144}}
  (\bibinfo{year}{2016}).
\newblock


\bibitem[\protect\citeauthoryear{Xu, Guo, He, Hu, He, Bai, Chen, Wang, Fan,
  Dang, Zhang, Wang, Chu, and Lin}{Xu et~al\mbox{.}}{2025}]%
        {qwen25omni}
\bibfield{author}{\bibinfo{person}{Jin Xu}, \bibinfo{person}{Zhifang Guo},
  \bibinfo{person}{Jinzheng He}, \bibinfo{person}{Hangrui Hu},
  \bibinfo{person}{Ting He}, \bibinfo{person}{Shuai Bai},
  \bibinfo{person}{Keqin Chen}, \bibinfo{person}{Jialin Wang},
  \bibinfo{person}{Yang Fan}, \bibinfo{person}{Kai Dang}, \bibinfo{person}{Bin
  Zhang}, \bibinfo{person}{Xiong Wang}, \bibinfo{person}{Yunfei Chu}, {and}
  \bibinfo{person}{Junyang Lin}.} \bibinfo{year}{2025}\natexlab{}.
\newblock \bibinfo{title}{Qwen2.5-Omni Technical Report}.
\newblock
\newblock
\urldef\tempurl%
\url{https://doi.org/10.48550/arXiv.2503.20215}
\showDOI{\tempurl}
\showeprint[arxiv]{2503.20215}~[cs.CL]


\bibitem[\protect\citeauthoryear{Yasser, Dorbani, and Mhedhbi}{Yasser
  et~al\mbox{.}}{2026}]%
        {ffx2026}
\bibfield{author}{\bibinfo{person}{Sunny Yasser}, \bibinfo{person}{Anas
  Dorbani}, {and} \bibinfo{person}{Amine Mhedhbi}.}
  \bibinfo{year}{2026}\natexlab{}.
\newblock \showarticletitle{Factorized and Vectorized Execution: Optimizing
  Analytical and Semantic Queries over Relations}.
\newblock \bibinfo{journal}{\emph{Proc. ACM Manag. Data}} \bibinfo{volume}{4},
  \bibinfo{number}{3}, Article \bibinfo{articleno}{178} (\bibinfo{date}{June}
  \bibinfo{year}{2026}), \bibinfo{numpages}{26}~pages.
\newblock
\urldef\tempurl%
\url{https://doi.org/10.1145/3802055}
\showDOI{\tempurl}


\bibitem[\protect\citeauthoryear{Yeo, Shen, Cui, Interlandi, Sen, Ding, Chen,
  and Rhu}{Yeo et~al\mbox{.}}{2026}]%
        {yeo2026zipflow}
\bibfield{author}{\bibinfo{person}{Gwangoo Yeo}, \bibinfo{person}{Zhiyang
  Shen}, \bibinfo{person}{Wei Cui}, \bibinfo{person}{Matteo Interlandi},
  \bibinfo{person}{Rathijit Sen}, \bibinfo{person}{Bailu Ding},
  \bibinfo{person}{Qi Chen}, {and} \bibinfo{person}{Minsoo Rhu}.}
  \bibinfo{year}{2026}\natexlab{}.
\newblock \showarticletitle{ZipFlow: A Compiler-Based Framework to Unleash
  Compressed Data Movement for Modern GPUs}.
\newblock \bibinfo{journal}{\emph{Proceedings of the VLDB Endowment}}
  \bibinfo{volume}{19}, \bibinfo{number}{12} (\bibinfo{year}{2026}),
  \bibinfo{pages}{3888--3901}.
\newblock
\urldef\tempurl%
\url{https://doi.org/10.14778/3827998.3828003}
\showDOI{\tempurl}


\bibitem[\protect\citeauthoryear{Yogatama, Gong, and Yu}{Yogatama
  et~al\mbox{.}}{2024}]%
        {Yogatama25-lancelot}
\bibfield{author}{\bibinfo{person}{Bobbi Yogatama}, \bibinfo{person}{Weiwei
  Gong}, {and} \bibinfo{person}{Xiangyao Yu}.} \bibinfo{year}{2024}\natexlab{}.
\newblock \showarticletitle{Scaling your Hybrid {CPU}-{GPU} {DBMS} to Multiple
  {GPUs}}.
\newblock \bibinfo{journal}{\emph{Proc. VLDB Endow.}} \bibinfo{volume}{17},
  \bibinfo{number}{13} (\bibinfo{year}{2024}), \bibinfo{pages}{4709--4722}.
\newblock
\urldef\tempurl%
\url{https://doi.org/10.14778/3704965.3704977}
\showDOI{\tempurl}


\bibitem[\protect\citeauthoryear{Yogatama, Yang, Kristensen, Sarda, Kim,
  Cockcroft, Teng, Patterson, Kimball, McKinney, Gong, and Yu}{Yogatama
  et~al\mbox{.}}{2026}]%
        {yogatama2026sirius}
\bibfield{author}{\bibinfo{person}{Bobbi Yogatama}, \bibinfo{person}{Yifei
  Yang}, \bibinfo{person}{Kevin Kristensen}, \bibinfo{person}{Devesh Sarda},
  \bibinfo{person}{Abigale Kim}, \bibinfo{person}{Adrian Cockcroft},
  \bibinfo{person}{Yu Teng}, \bibinfo{person}{Joshua Patterson},
  \bibinfo{person}{Gregory Kimball}, \bibinfo{person}{Wes McKinney},
  \bibinfo{person}{Weiwei Gong}, {and} \bibinfo{person}{Xiangyao Yu}.}
  \bibinfo{year}{2026}\natexlab{}.
\newblock \showarticletitle{Rethinking Analytical Processing in the GPU Era}.
  In \bibinfo{booktitle}{\emph{16th Conference on Innovative Data Systems
  Research (CIDR)}}.
\newblock


\bibitem[\protect\citeauthoryear{Yogatama, Gong, and Yu}{Yogatama
  et~al\mbox{.}}{2022}]%
        {Yogatama22-mordred}
\bibfield{author}{\bibinfo{person}{Bobbi~W. Yogatama}, \bibinfo{person}{Weiwei
  Gong}, {and} \bibinfo{person}{Xiangyao Yu}.} \bibinfo{year}{2022}\natexlab{}.
\newblock \showarticletitle{Orchestrating data placement and query execution in
  heterogeneous {CPU}-{GPU} {DBMS}}.
\newblock \bibinfo{journal}{\emph{Proc. VLDB Endow.}} \bibinfo{volume}{15},
  \bibinfo{number}{11} (\bibinfo{year}{2022}), \bibinfo{pages}{2491--2503}.
\newblock
\urldef\tempurl%
\url{https://doi.org/10.14778/3551793.3551809}
\showDOI{\tempurl}


\bibitem[\protect\citeauthoryear{Yu, Jeong, Kim, Kim, and Chun}{Yu
  et~al\mbox{.}}{2022}]%
        {yu2022orca}
\bibfield{author}{\bibinfo{person}{Gyeong-In Yu}, \bibinfo{person}{Joo~Seong
  Jeong}, \bibinfo{person}{Geon-Woo Kim}, \bibinfo{person}{Soojeong Kim}, {and}
  \bibinfo{person}{Byung-Gon Chun}.} \bibinfo{year}{2022}\natexlab{}.
\newblock \showarticletitle{Orca: A Distributed Serving System for
  {Transformer-Based} Generative Models}. In \bibinfo{booktitle}{\emph{16th
  USENIX Symposium on Operating Systems Design and Implementation (OSDI '22)}}.
  \bibinfo{publisher}{USENIX Association}, \bibinfo{pages}{521--538}.
\newblock


\bibitem[\protect\citeauthoryear{Yuan, Iyer, Ma, and Talati}{Yuan
  et~al\mbox{.}}{2024}]%
        {yuan25-vortex}
\bibfield{author}{\bibinfo{person}{Yichao Yuan}, \bibinfo{person}{Advait Iyer},
  \bibinfo{person}{Lin Ma}, {and} \bibinfo{person}{Nishil Talati}.}
  \bibinfo{year}{2024}\natexlab{}.
\newblock \showarticletitle{{Vortex}: Overcoming Memory Capacity Limitations in
  {GPU}-Accelerated Large-Scale Data Analytics}.
\newblock \bibinfo{journal}{\emph{Proc. VLDB Endow.}} \bibinfo{volume}{18},
  \bibinfo{number}{4} (\bibinfo{date}{Dec.} \bibinfo{year}{2024}),
  \bibinfo{pages}{1250--1263}.
\newblock
\urldef\tempurl%
\url{https://doi.org/10.14778/3717755.3717780}
\showDOI{\tempurl}


\bibitem[\protect\citeauthoryear{Yuan, Lee, and Zhang}{Yuan
  et~al\mbox{.}}{2013}]%
        {yuan2013yinyang}
\bibfield{author}{\bibinfo{person}{Yuan Yuan}, \bibinfo{person}{Rubao Lee},
  {and} \bibinfo{person}{Xiaodong Zhang}.} \bibinfo{year}{2013}\natexlab{}.
\newblock \showarticletitle{The Yin and Yang of Processing Data Warehousing
  Queries on GPU Devices}.
\newblock \bibinfo{journal}{\emph{Proceedings of the VLDB Endowment}}
  \bibinfo{volume}{6}, \bibinfo{number}{10} (\bibinfo{year}{2013}),
  \bibinfo{pages}{817--828}.
\newblock
\urldef\tempurl%
\url{https://doi.org/10.14778/2536206.2536210}
\showDOI{\tempurl}


\bibitem[\protect\citeauthoryear{Zellers, Holtzman, Bisk, Farhadi, and
  Choi}{Zellers et~al\mbox{.}}{2019}]%
        {zellers2019hellaswag}
\bibfield{author}{\bibinfo{person}{Rowan Zellers}, \bibinfo{person}{Ari
  Holtzman}, \bibinfo{person}{Yonatan Bisk}, \bibinfo{person}{Ali Farhadi},
  {and} \bibinfo{person}{Yejin Choi}.} \bibinfo{year}{2019}\natexlab{}.
\newblock \showarticletitle{{HellaSwag}: Can a Machine Really Finish Your
  Sentence?}. In \bibinfo{booktitle}{\emph{Proceedings of the 57th Annual
  Meeting of the {A}ssociation for {C}omputational {L}inguistics}}.
  \bibinfo{publisher}{Association for Computational Linguistics},
  \bibinfo{pages}{4791--4800}.
\newblock
\urldef\tempurl%
\url{https://doi.org/10.18653/v1/P19-1472}
\showDOI{\tempurl}


\bibitem[\protect\citeauthoryear{Zhang, Xu, Usuyama, Xu, Bagga, Tinn, Preston,
  Rao, Wei, Valluri, Wong, Tupini, Wang, Mazzola, Shukla, Liden, Gao, Crabtree,
  Piening, Bifulco, Lungren, Naumann, Wang, and Poon}{Zhang
  et~al\mbox{.}}{2025}]%
        {zhang2023biomedclip}
\bibfield{author}{\bibinfo{person}{Sheng Zhang}, \bibinfo{person}{Yanbo Xu},
  \bibinfo{person}{Naoto Usuyama}, \bibinfo{person}{Hanwen Xu},
  \bibinfo{person}{Jaspreet Bagga}, \bibinfo{person}{Robert Tinn},
  \bibinfo{person}{Sam Preston}, \bibinfo{person}{Rajesh Rao},
  \bibinfo{person}{Mu Wei}, \bibinfo{person}{Naveen Valluri},
  \bibinfo{person}{Cliff Wong}, \bibinfo{person}{Andrea Tupini},
  \bibinfo{person}{Yu Wang}, \bibinfo{person}{Matt Mazzola},
  \bibinfo{person}{Swadheen Shukla}, \bibinfo{person}{Lars Liden},
  \bibinfo{person}{Jianfeng Gao}, \bibinfo{person}{Angela Crabtree},
  \bibinfo{person}{Brian Piening}, \bibinfo{person}{Carlo Bifulco},
  \bibinfo{person}{Matthew~P. Lungren}, \bibinfo{person}{Tristan Naumann},
  \bibinfo{person}{Sheng Wang}, {and} \bibinfo{person}{Hoifung Poon}.}
  \bibinfo{year}{2025}\natexlab{}.
\newblock \showarticletitle{A Multimodal Biomedical Foundation Model Trained
  from Fifteen Million Image--Text Pairs}.
\newblock \bibinfo{journal}{\emph{NEJM AI}} \bibinfo{volume}{2},
  \bibinfo{number}{1} (\bibinfo{year}{2025}).
\newblock
\urldef\tempurl%
\url{https://doi.org/10.1056/AIoa2400640}
\showDOI{\tempurl}


\bibitem[\protect\citeauthoryear{Zheng, Yin, Xie, Sun, Huang, Yu, Cao,
  Kozyrakis, Stoica, Gonzalez, Barrett, and Sheng}{Zheng et~al\mbox{.}}{2024}]%
        {zheng2024sglang}
\bibfield{author}{\bibinfo{person}{Lianmin Zheng}, \bibinfo{person}{Liangsheng
  Yin}, \bibinfo{person}{Zhiqiang Xie}, \bibinfo{person}{Chuyue Sun},
  \bibinfo{person}{Jeff Huang}, \bibinfo{person}{Cody~Hao Yu},
  \bibinfo{person}{Shiyi Cao}, \bibinfo{person}{Christos Kozyrakis},
  \bibinfo{person}{Ion Stoica}, \bibinfo{person}{Joseph~E. Gonzalez},
  \bibinfo{person}{Clark Barrett}, {and} \bibinfo{person}{Ying Sheng}.}
  \bibinfo{year}{2024}\natexlab{}.
\newblock \showarticletitle{{SGLang}: Efficient Execution of Structured
  Language Model Programs}. In \bibinfo{booktitle}{\emph{Advances in Neural
  Information Processing Systems}}, Vol.~\bibinfo{volume}{37}.
  \bibinfo{publisher}{Curran Associates, Inc.}, \bibinfo{pages}{62557--62583}.
\newblock
\urldef\tempurl%
\url{https://doi.org/10.52202/079017-2000}
\showDOI{\tempurl}


\end{thebibliography}

\clearpage
\nobalance
\appendix
\section{End-to-end Case Studies}
\label{sec:casestudies}
We show how a plan combines blocking and proxy substitution end-to-end using three
workloads.

\emph{Entity-matching join (\textup{\texttt{cortex/abtbuy}}).} Joining $1{,}081$ Abt products
to $1{,}092$ Buy listings on an \texttt{AI\_FILTER} same-product predicate is a
$1.18$M-pair cross product. MiniLM candidate generation on the GPU (cosine top-$k$,
$k{=}10$) blocks it to $10{,}810$ pairs, a ${\sim}109\times$ cut in model
calls, after which ELECTRA reranks at $23{,}310$~semantic ops/s versus $457$/$562$ for
omni/phi4, a $41\times$ edge over the faster MLLM on the same candidates.

\emph{Multimodal filter over three modalities (\textup{\texttt{cars/Q6}}).} The query finds cars
whose complaint, image, and audio disagree about damage. It runs one \texttt{AI\_FILTER} per
modality (a damaged-car sound, a damaged car in the image, a complaint describing a fire),
$790$ semantic ops in all, joins the three results back to each car, and keeps the cars that
at least one modality flags and at least one does not. Routing each modality to its own
proxy (CLAP, CLIP, NLI) runs the query at $1{,}756$~semantic ops/s versus $12.2$/$15.3$ for
omni/phi4, $115\times$ over the faster MLLM, because each inference on the served model runs the
full MLLM, where the proxy path runs three small proxies on the GPU.%
\looseness=-1

\emph{Cross-modal text-to-image join (\textup{\texttt{mmqa/q7}}).} Joining a $925$-row text table to a
$923$-image table on a natural-language predicate is an $853{,}775$-pair product. The
same blocking operator, with only the embedder swapped to CLIP's shared space, cuts
it to $9{,}250$ candidates ($92\times$). The proxy reranks at $8{,}307$~semantic ops/s versus
$99$/$390$ for omni/phi4, $21\times$ over the faster MLLM.

\section{Proxy Model Checkpoints}
\label{sec:proxyckpt}
Table~\ref{tab:proxies} lists the model and the exact public checkpoint of every model proxy in Figure~\ref{fig:selrules}. \sysname uses each without further training.

\begin{table}[h]
  \centering
  \footnotesize
  \setlength{\tabcolsep}{2pt}\renewcommand{\arraystretch}{1.1}
  \caption{Public checkpoints of proxy models.}
  \label{tab:proxies}
  \begin{tabular}{|p{1.75cm}|>{\raggedright\arraybackslash}p{6.15cm}|}
    \hline
    \textbf{Proxy} & \textbf{Model (checkpoint)}\\
    \hline
    MiniLM & sentence-embedding model (\texttt{all-\allowbreak{}MiniLM-\allowbreak{}L6-\allowbreak{}v2})~\cite{reimers2019sbert, wang2020minilm, ckptminilm}\\
    \hline
    SST-5 & five-class star-rating BERT~\cite{devlin2019bert} (\texttt{bert\_sst5\_padding0model})~\cite{ckptstar}, whose score is its most likely class\\
    \hline
    DistilBERT & binary sentiment classifier (\texttt{distilbert-\allowbreak{}base-\allowbreak{}uncased-\allowbreak{}finetuned-\allowbreak{}sst-2-\allowbreak{}english})~\cite{sanh2019distilbert, ckptsst2}\\
    \hline
    QA & extractive QA model (\texttt{deberta-\allowbreak{}v3-\allowbreak{}large-\allowbreak{}squad2})~\cite{he2023debertav3, ckptqa}\\
    \hline
    cross-encoder & ranking cross-encoder (\texttt{ms-\allowbreak{}marco-\allowbreak{}MiniLM-\allowbreak{}L6-\allowbreak{}v2})~\cite{wang2020minilm, ckptmsmarco}\\
    \hline
    RoBERTa & emotion classifier (\texttt{roberta-\allowbreak{}base-\allowbreak{}go\_emotions})~\cite{liu2019roberta, ckptgoemotions}\\
    \hline
    ELECTRA & paraphrase cross-encoder (\texttt{electra-\allowbreak{}base-\allowbreak{}qqp})~\cite{clark2020electra, ckptmrpc}\\
    \hline
    NLI & NLI cross-encoder (\texttt{nli-\allowbreak{}deberta-\allowbreak{}v3-\allowbreak{}small})~\cite{he2023debertav3, ckptnli}\\
    \hline
    MNLI & entailment model (\texttt{distilbert-\allowbreak{}base-\allowbreak{}uncased-\allowbreak{}mnli})~\cite{sanh2019distilbert, ckptmnli}\\
    \hline
    CLIP & image-text model (\texttt{clip-\allowbreak{}vit-\allowbreak{}base-\allowbreak{}patch32})~\cite{radford2021clip, ckptclip}\\
    \hline
    BiomedCLIP & biomedical image-text model (\texttt{BiomedCLIP-\allowbreak{}PubMedBERT\_256-\allowbreak{}vit\_base\_patch16\_224})~\cite{zhang2023biomedclip, ckptbiomedclip}\\
    \hline
    CLAP & audio-text model (\texttt{clap-\allowbreak{}htsat-\allowbreak{}unfused})~\cite{wu2023clap, ckptclap}\\
    \hline
    Wav2CLIP & audio model (\texttt{Wav2CLIP.pt})~\cite{wu2022wav2clip, ckptwav2clip} and CLIP's text encoder (\texttt{clip-\allowbreak{}vit-\allowbreak{}base-\allowbreak{}patch32})~\cite{radford2021clip, ckptclip}\\
    \hline
  \end{tabular}
\end{table}

\section{Model Sizes and GPU Memory}
\label{sec:modelmem}
Table~\ref{tab:modelmem} lists, for every proxy and both MLLMs, the number of parameters of its public checkpoint (Table~\ref{tab:proxies} and~\cite{ckptqwenomni, ckptphi4mm}), the size of its weights in fp16 at two bytes per parameter, and the GPU memory it occupies once loaded. For a proxy, this is the increase in allocated GPU memory when it is loaded. vLLM loads both MLLMs with its default settings, and for them the table gives the model memory as reported by vLLM when loading. By default, vLLM does not load the full model of either MLLM.

\begin{table}[h]
  \centering
  \footnotesize
  \setlength{\tabcolsep}{3pt}\renewcommand{\arraystretch}{1.1}
  \caption{Model sizes and GPU memory.}
  \label{tab:modelmem}
  \begin{tabular}{|l|r|r|r|}
    \hline
    \textbf{Model} & \textbf{Parameters} & \textbf{fp16 weights (GiB)} & \textbf{Measured (GiB)}\\
    \hline
    BiomedCLIP & 195.9M & 0.365 & 0.368\\
    CLAP & 153.5M & 0.286 & 0.292\\
    CLIP & 151.3M & 0.282 & 0.282\\
    cross-encoder & 22.7M & 0.042 & 0.043\\
    DistilBERT & 67.0M & 0.125 & 0.136\\
    ELECTRA & 109.5M & 0.204 & 0.206\\
    MiniLM & 22.7M & 0.042 & 0.043\\
    MNLI & 67.0M & 0.125 & 0.127\\
    NLI & 141.9M & 0.264 & 0.267\\
    QA & 434.0M & 0.808 & 0.809\\
    RoBERTa & 124.7M & 0.232 & 0.233\\
    SST-5 & 109.5M & 0.204 & 0.205\\
    Wav2CLIP & 163.5M & 0.305 & 0.307\\
    \hline
    All $13$ proxies & 1{,}763.1M & 3.284 & 3.318\\
    \hline
    omni & 10.73B & 19.99 & 16.79\\
    phi4 & 5.57B & 10.38 & 8.83\\
    \hline
  \end{tabular}
\end{table}

\section{Per-Workload Input Sizes and Semantic-Operation Counts}
\label{sec:appendix-workloads}
Table~\ref{tab:appendix-workloads} lists, for each workload, the processed input size of every source table
and its number of semantic operations (Section~\ref{sec:overview}), summed across the query's
operators. Where a downstream operator runs only on the rows that a semantic filter passes (\texttt{cars/Q5}, \texttt{invoice\_ocr/Q3}, \texttt{medical/Q5}, \texttt{mmqa/q2b}), the count depends on the model's filter decisions and is listed per model. For \texttt{cortex/sst2}, SST-2's train and validation splits are timed and its validation split is scored. SemBench \texttt{animals} and \texttt{cars} use scale factor $2{,}000$.
\texttt{medical} uses SemBench's published data ($11{,}112$ patients). \texttt{mmqa} uses
SemBench's published tables for its text queries and scale factor $925$ for its image joins,
the largest SemBench's generator produces from the released images. \texttt{invoice\_ocr}
uses the first $200$ invoices of the augmented invoices dataset~\cite{hfinvoices}. We exclude
as unprocessable one truncated \texttt{animals} image ($1{,}999$ of $2{,}000$) and two
\texttt{mmqa} images the phi4 server cannot serve ($923$ of $925$). The BEIR workloads'
first-stage candidates are the top $500$ per query by MiniLM embedding similarity
(Section~\ref{sec:results}).
\clearpage
\onecolumn
\begin{xltabular}{\textwidth}{@{}l l >{\raggedright\arraybackslash}X r@{}}
\caption{Per-workload input sizes and semantic-operation counts for all $85$ workloads.}\\
\label{tab:appendix-workloads}\\
\toprule
\textbf{Workload} & \textbf{Modality} & \textbf{Input rows} & \textbf{Semantic ops}\\
\midrule
\endfirsthead
\toprule
\textbf{Workload} & \textbf{Modality} & \textbf{Input rows} & \textbf{Semantic ops}\\
\midrule
\endhead
\bottomrule
\endfoot
\texttt{amazon\_polarity} & text & 400{,}000 & 400{,}000\\
\texttt{animals/Q1} & image & 1{,}999 & 1{,}999\\
\texttt{animals/Q10} & image & 1{,}999 & 1{,}999\\
\texttt{animals/Q3} & image & 1{,}999 & 1{,}999\\
\texttt{animals/Q4} & audio & 650 & 650\\
\texttt{animals/Q5} & image+audio & \texttt{ImageData}~1{,}999; \texttt{AudioData}~650 & 2{,}649\\
\texttt{animals/Q6} & image+audio & \texttt{ImageData}~1{,}999; \texttt{AudioData}~650 & 2{,}649\\
\texttt{animals/Q7} & image & 1{,}999 & 3{,}998\\
\texttt{animals/Q8} & image+audio & \texttt{ImageData}~1{,}999; \texttt{AudioData}~650 & 5{,}298\\
\texttt{animals/Q9} & image+audio & \texttt{ImageData}~1{,}999; \texttt{AudioData}~650 & 2{,}649\\
\texttt{bbc\_business} & text & 1{,}000 & 1{,}000\\
\texttt{bbc\_entertainment} & text & 1{,}000 & 1{,}000\\
\texttt{bbc\_politics} & text & 1{,}000 & 1{,}000\\
\texttt{bbc\_sport} & text & 1{,}000 & 1{,}000\\
\texttt{bbc\_tech} & text & 1{,}000 & 1{,}000\\
\texttt{cars/Q1} & text & 1{,}999 & 1{,}999\\
\texttt{cars/Q10} & text & \texttt{cars}~2{,}000; \texttt{complaints}~1{,}999 & 1{,}999\\
\texttt{cars/Q2} & audio & \texttt{cars}~2{,}000; \texttt{audio\_mm}~14 & 2\\
\texttt{cars/Q3} & image & \texttt{cars}~2{,}000; \texttt{car\_mm}~385 & 118\\
\texttt{cars/Q4} & text & \texttt{cars}~2{,}000; \texttt{complaints}~1{,}999 & 1{,}999\\
\texttt{cars/Q5} & image+audio & \texttt{cars}~2{,}000; \texttt{audio\_mm}~14; \texttt{car\_mm}~385 & omni~3\\
 & & & phi4~2\\
 & & & proxy~2\\
\texttt{cars/Q6} & image+audio+text & \texttt{cars}~2{,}000; \texttt{car\_mm}~385; \texttt{audio\_mm}~14; \texttt{complaints}~1{,}999 & 790\\
\texttt{cars/Q7} & image+audio+text & \texttt{cars}~2{,}000; \texttt{audio\_mm}~14; \texttt{complaints}~1{,}999; \texttt{car\_mm}~385 & 2{,}398\\
\texttt{cars/Q8} & image & \texttt{cars}~2{,}000; \texttt{car\_mm}~385 & 385\\
\texttt{cars/Q9} & image+audio & \texttt{cars}~2{,}000; \texttt{car\_mm}~385; \texttt{audio\_mm}~14 & 7\\
\texttt{clinical/Q1} & text & 30{,}000 & 30{,}000\\
\texttt{cortex/abtbuy} & text & \texttt{Abt}~1{,}081; \texttt{Buy}~1{,}092 & 10{,}810\\
\texttt{cortex/ag\_news} & text & \texttt{ag\_news}~7{,}600; \texttt{categories}~4 & 30{,}400\\
\texttt{cortex/boolq} & text & 3{,}270 & 3{,}270\\
\texttt{cortex/quora} & text & 404{,}290 & 404{,}290\\
\texttt{cortex/sst2} & text & 68{,}221 timed; 872 scored & 68{,}221 timed; 872 scored\\
\texttt{emotion\_anger} & text & 2{,}000 & 2{,}000\\
\texttt{emotion\_fear} & text & 2{,}000 & 2{,}000\\
\texttt{emotion\_joy} & text & 2{,}000 & 2{,}000\\
\texttt{emotion\_love} & text & 2{,}000 & 2{,}000\\
\texttt{emotion\_sadness} & text & 2{,}000 & 2{,}000\\
\texttt{emotion\_surprise} & text & 2{,}000 & 2{,}000\\
\texttt{fever} & text & 16{,}039 & 16{,}039\\
\texttt{fiqa} & text & \texttt{candidates}~324{,}000; \texttt{queries}~648; \texttt{documents}~43{,}883 & 324{,}000\\
\texttt{hellaswag} & text & \texttt{candidates}~100{,}000; \texttt{queries}~200; \texttt{documents}~800 & 100{,}000\\
\texttt{imdb} & text & 25{,}000 & 25{,}000\\
\texttt{invoice\_ocr/Q1} & image & 200 & 200\\
\texttt{invoice\_ocr/Q2} & image & 200 & 200\\
\texttt{invoice\_ocr/Q3} & image+text & 200 & omni~396\\
 & & & phi4~400\\
\texttt{medical/Q1} & text & \texttt{patients}~11{,}112; \texttt{symptoms\_texts}~1{,}200 & 1{,}200\\
\texttt{medical/Q10} & text & \texttt{patients}~11{,}112; \texttt{symptoms\_texts}~1{,}200 & 1{,}200\\
\texttt{medical/Q11} & image+text & \texttt{patients}~11{,}112; \texttt{symptoms\_texts}~1{,}200; \texttt{x\_ray\_mm}~6{,}715 & 286\\
\texttt{medical/Q2} & audio & \texttt{patients}~11{,}112; \texttt{audio\_mm}~336 & 231\\
\texttt{medical/Q3} & image & \texttt{patients}~11{,}112; \texttt{x\_ray\_mm}~6{,}715 & 1{,}710\\
\texttt{medical/Q4} & text & \texttt{patients}~11{,}112; \texttt{symptoms\_texts}~1{,}200 & 1{,}200\\
\texttt{medical/Q5} & image+audio & \texttt{patients}~11{,}112; \texttt{audio\_mm}~336; \texttt{x\_ray\_mm}~6{,}715 & omni~6\\
 & & & phi4~6\\
 & & & proxy~11\\
\texttt{medical/Q6} & image+audio+text & \texttt{patients}~11{,}112; \texttt{audio\_mm}~336; \texttt{symptoms\_texts}~1{,}200; \texttt{x\_ray\_mm}~6{,}715 & 611\\
\texttt{medical/Q7} & image+audio+text & \texttt{patients}~11{,}112; \texttt{audio\_mm}~336; \texttt{symptoms\_texts}~1{,}200; \texttt{x\_ray\_mm}~6{,}715; \texttt{skin\_cancer\_mm}~3{,}297 & 11{,}548\\
\texttt{medical/Q7\_filter} & image+audio+text & \texttt{patients}~11{,}112; \texttt{audio\_mm}~336; \texttt{symptoms\_texts}~1{,}200; \texttt{x\_ray\_mm}~6{,}715; \texttt{skin\_cancer\_mm}~3{,}297 & 11{,}548\\
\texttt{medical/Q8} & image & \texttt{patients}~11{,}112; \texttt{skin\_cancer\_mm}~3{,}297 & 844\\
\texttt{medical/Q9} & image & \texttt{patients}~11{,}112; \texttt{skin\_cancer\_mm}~3{,}297; \texttt{x\_ray\_mm}~6{,}715 & 1{,}559\\
\texttt{mmqa/q1} & text & \texttt{ben\_piazza\_text\_data}~200; \texttt{ben\_piazza}~20 & 200\\
\texttt{mmqa/q2a} & image+text & \texttt{ap\_warrior}~13; \texttt{images}~923 & 130\\
\texttt{mmqa/q2b} & image+text & \texttt{ap\_warrior}~13; \texttt{images}~923 & omni~132\\
 & & & phi4~130\\
 & & & proxy~180\\
\texttt{mmqa/q3a} & text & 200 & 200\\
\texttt{mmqa/q3b} & text & 200 & 200\\
\texttt{mmqa/q3c} & text & 200 & 200\\
\texttt{mmqa/q3d} & text & 200 & 200\\
\texttt{mmqa/q3e} & text & 200 & 200\\
\texttt{mmqa/q3f} & text & 200 & 200\\
\texttt{mmqa/q3g} & text & 200 & 200\\
\texttt{mmqa/q4} & text & 200 & 24\\
\texttt{mmqa/q6a} & text & 200 & 200\\
\texttt{mmqa/q6b} & text & 200 & 200\\
\texttt{mmqa/q6c} & text & 200 & 200\\
\texttt{mmqa/q7} & image+text & \texttt{tampa\_international\_airport}~925; \texttt{images}~923 & 9{,}250\\
\texttt{movie/Q1} & text & 2{,}000 & 2{,}000\\
\texttt{movie/Q10} & text & 2{,}000 & 2{,}000\\
\texttt{movie/Q2} & text & 2{,}000 & 120\\
\texttt{movie/Q3} & text & 2{,}000 & 120\\
\texttt{movie/Q4} & text & 2{,}000 & 120\\
\texttt{movie/Q5} & text & 2{,}000 & 65{,}024\\
\texttt{movie/Q6} & text & 2{,}000 & 65{,}024\\
\texttt{movie/Q7} & text & 2{,}000 & 65{,}024\\
\texttt{movie/Q8} & text & 2{,}000 & 120\\
\texttt{movie/Q9} & text & 2{,}000 & 256\\
\texttt{scidocs} & text & \texttt{candidates}~500{,}000; \texttt{queries}~1{,}000; \texttt{documents}~25{,}477 & 500{,}000\\
\texttt{scifact} & text & \texttt{candidates}~150{,}000; \texttt{queries}~300; \texttt{documents}~5{,}176 & 150{,}000\\
\texttt{toxic\_conversations} & text & 50{,}000 & 50{,}000\\
\texttt{trec-covid} & text & \texttt{candidates}~25{,}000; \texttt{queries}~50; \texttt{documents}~14{,}697 & 25{,}000\\
\end{xltabular}

\end{document}